\pdfoutput=1
\documentclass{article}

\usepackage{iclr2027_conference,times}
\usepackage{amsmath,amssymb,amsthm}
\usepackage{array}
\usepackage{booktabs}
\usepackage{enumitem}
\usepackage{etoolbox}
\usepackage{float}
\usepackage{graphicx}
\usepackage{microtype}
\usepackage{xcolor}
\usepackage{xspace}
\usepackage{hyperref}
\usepackage{url}
\usepackage{listings}
\definecolor{algkw}{RGB}{0,0,205}
\definecolor{algdef}{RGB}{175,0,0}
\definecolor{algarg}{RGB}{0,128,110}
\definecolor{algcom}{RGB}{130,130,130}
\lstdefinestyle{cadencealg}{
  language=Python,
  basicstyle=\fontencoding{T1}\fontfamily{lmtt}\selectfont\footnotesize,
  columns=fullflexible, keepspaces=true, showstringspaces=false,
  deletekeywords={def}, morekeywords={min,max,set,sum,len,dict,None,True,False},
  keywordstyle=\color{algkw}, morekeywords=[2]{def}, keywordstyle=[2]\color{algdef},
  emphstyle=\color{algarg}, commentstyle=\color{algcom},
  numbers=left, numberstyle=\fontencoding{T1}\fontfamily{lmtt}\selectfont\tiny,
  numbersep=5pt, xleftmargin=1.4em, aboveskip=2pt, belowskip=0pt, frame=none,
  extendedchars=true, inputencoding=utf8,
  literate={ε}{{$\varepsilon$}}1 {∞}{{$\infty$}}1 {δ}{{$\delta$}}1,
}
\hypersetup{
  colorlinks=true,
  linkcolor=blue!55!black,
  citecolor=blue!55!black,
  urlcolor=blue!55!black
}

\title{Cadence: Regulating the Speculation\\ Externality in LLM Serving}

\author{Swapnil Gandhi \\ Stanford University
\And Christos Kozyrakis \\ Stanford University \& NVIDIA}
\hypersetup{pdftitle={Cadence: Regulating the Speculation Externality in LLM Serving},
  pdfauthor={Swapnil Gandhi, Christos Kozyrakis}}

\newcommand{\system}{\textup{\textsc{Cadence}}\xspace}
\newcommand{\figscale}{1.0}
\newcommand{\algvar}[1]{{\fontencoding{T1}\fontfamily{lmtt}\selectfont #1}}
\floatstyle{ruled}
\newfloat{algorithm}{t}{loa}
\floatname{algorithm}{Algorithm}

\floatstyle{plain}

\iclrfinalcopy

\begin{document}

\maketitle
\lhead{Preprint}

\begin{abstract}
Speculative decoding (SD) speeds up LLM inference: a small model drafts several tokens, which the target model
verifies in one pass. Speculating for mean throughput hides a cost: every request in a batch waits through the same
decode step, so one request's draft tokens can lengthen the step for all, while only requests whose draft tokens are
accepted are repaid. We call this shared cost the speculation externality: the step's latency beyond one
autoregressive (AR) step, which generates one token per request. Acceptance varies across requests and over time, and
requests with too few accepted draft tokens regress, running slower than under AR decoding. In one step with 112
requests, SGLang's default SD (SGL-SD) raises throughput 13\% over AR decoding while 26\% of requests regress. We
introduce \system, a per-step controller that caps each request's delay, the time it loses compared with AR steps.
Every step generates at least one token per request, so the most a step can add to any request's delay is its
latency beyond one AR step, known before drafting. The caps therefore reduce to one allowed step latency, set by the request
closest to its cap. Within this limit, an all-or-none floor makes every speculative step verify each request's first
draft token whenever there is headroom for one per request. \system then fills the rest of each possible step within
this limit with the draft tokens expected to add the most utility, using one offline acceptance curve, the same for every request,
and runs the one that an operator's utility scores highest. On Qwen3-32B under high load (33.8 requests/s on
average), \system raises throughput 1.30$\times$ over AR decoding and 1.26$\times$ over SGL-SD while cutting the
regression rate, the share of requests that regress, from SGL-SD's 31.4\% to 0.53\%.
\end{abstract}

\section{Introduction}
\label{sec:introduction}

Speculative decoding (SD)~\citep{leviathan2023fast,chen2023accelerating} speeds up large language model (LLM)
inference without sacrificing model quality. A small model, the \emph{drafter}, proposes a few tokens ahead, and the
target model checks these \emph{draft tokens} in one verification pass. The target model keeps the draft tokens that
rejection sampling accepts, then samples one more token, the \emph{bonus token}. For a request served alone, this
speedup is almost free: the GPU has spare compute, so verifying several draft tokens in one pass takes about as long
as producing one token.

The difficulty begins when this private speedup is realized inside a shared server. Under continuous
batching~\citep{yu2022orca}, every request in the batch advances in the same decode step, and an \emph{autoregressive
(AR) step} gives each request exactly one token. A speculative step instead has a \emph{draft phase}, in which every
request drafts to the step's \emph{draft depth}, and a \emph{verification phase}, in which the target model verifies
the batch's draft tokens in one pass. Once a large batch has used up the GPU's spare compute, each draft token the
step verifies can lengthen the verification phase for every request. A request whose draft tokens are accepted
generates several tokens in one step. A request whose draft tokens are all rejected receives only the single token an
AR step would have given it, yet waits through both phases. We call the step's latency beyond one AR step the
\emph{speculation externality}: every request bears it, whether or not its own draft tokens are accepted.
\textbf{The cost of speculation is socialized, but the benefit of acceptance is privatized.}

Throughput masks this cost, because it counts tokens, not who generates them. A request gains only if its accepted
draft tokens repay the step's extra latency. Otherwise it \emph{regresses}: it runs slower than it would under
\emph{AR decoding}, with the drafter off. In Section~\ref{sec:externality}, we show that in large batches, verifying
every draft token can speed up some requests while regressing others. In one step with 112 requests, SGLang's default
SD (SGL-SD), which drafts three tokens per request and verifies all three, raises throughput 13\% over AR decoding
while 26\% of the requests regress (Section~\ref{sec:incidence}). A paired experiment in Section~\ref{sec:runtime}
shows this cost directly: verifying more draft tokens for one request can slow a \emph{bystander}, another request in
the same batch whose own verification does not change.

Simple remedies do not resolve this tension. Turning SD off gives up every gain. A fixed limit on the tokens each step
verifies helps only when it is tuned to the serving runtime, the request mix and the batch size, and the batch size
moves with load. Even the allocation of draft tokens that maximizes throughput makes the requests whose draft tokens
are least likely to be accepted wait through both phases. Adaptive allocation rules choose which draft tokens each
step verifies, but they rank draft tokens for throughput or for deadlines. D-cut~\citep{liu2026dcut} and
DSpark~\citep{cheng2026dspark} rank them by the drafter's confidence, and AdaServe~\citep{li2025adaserve} sets a
per-step budget of verified tokens from hardware profiling and fills it first with the draft tokens of the requests
furthest behind their deadlines. None of them bounds the time each request in the batch loses to speculation
(Section~\ref{sec:eval-rules}). What is needed is a per-step controller that bounds this loss for every request while
keeping as much of SD's gain as the bound allows: before each step, it should speculate when the whole batch can
afford a longer step and hold back when some request cannot.

We measure this loss as a request's \emph{delay}, the time it loses compared with AR steps. Bounding each request's
delay seems to require what no server knows in advance: which draft tokens will be accepted. Before drafting, a
controller must decide how many draft tokens each request will verify, but it learns which of them were rejected only
after verification.

Our central observation is that one property of SD removes this need. \textbf{Every step generates at least one token
per request, so the most delay a step can add to any request is known before it runs: its latency beyond one AR
step.} A per-step controller can therefore cap each request's delay. The \emph{delay cap} is the time AR steps would
have taken to generate the request's tokens so far, multiplied by a \emph{delay tolerance}, plus a fixed \emph{arrival
allowance}. Because a step adds the same worst-case delay to every request in the batch, the caps reduce to one
\emph{allowed step latency}, set by the request with the least \emph{slack}, the room under its cap. A step's
\emph{overshoot} is how far its measured latency runs past the latency profiled for it offline. Whichever draft tokens
are accepted, a step within the allowed step latency leaves no request more than the step's overshoot past its cap.

We introduce \system, a per-step controller that regulates speculation within the allowed step latency. Before
drafting, \system computes the allowed step latency (Figure~\ref{fig:overview}a) and considers only \emph{verification
budgets}, each a draft depth paired with a number of draft tokens to verify, whose profiled latency is within it.
Whenever one of these budgets has headroom for one draft token per request, \system first makes sure that no request
waits through a speculative step with nothing to verify: an all-or-none \emph{floor} makes the step verify either no
draft token or every request's first. It then fills the rest of each budget with the draft tokens expected to add the
most utility, using one offline \emph{acceptance curve}, the same for every request, and runs the budget that an
operator's utility, such as throughput, scores highest (Figure~\ref{fig:overview}b). After the step, it adds to each
request's delay the step's measured latency minus the time AR steps would need for the tokens the request generated
(Figure~\ref{fig:overview}c). The further the request with the least slack stays below its cap, the longer the
allowed step latency and the more budgets fit within this limit. As that request nears its cap, the limit shrinks, and
when no speculative budget fits within it, \system runs the AR step.

Every request's bound rests on this fallback. An AR step generates one token per request, so it adds at most its
overshoot to each request's delay, while each request's cap grows by the delay tolerance times the AR step's profiled
latency. An AR step that overshoots by less than this amount therefore moves every request away from its cap. If no
step overshoots by more than this amount at the batch size of the step after it, the AR step always fits within the
allowed step latency, and every request stays at most one step's overshoot past its cap
(Proposition~\ref{prop:cap}). Under overlap scheduling, where the engine launches each step before it reads the
previous step's accepted tokens, the same condition shifted by one step keeps every request at most two steps'
overshoot past its cap (Proposition~\ref{prop:overlap}).

We make the following contributions:
\begin{itemize}[leftmargin=*,nosep]
\item We characterize the speculation externality (Section~\ref{sec:externality}). We split a speculative step's
latency beyond one AR step into the time the draft phase adds and the time the verification phase adds, and show
that a request gains only if it generates more tokens in the step than the step lasts in AR steps. Speculation can
therefore raise throughput while regressing many requests, as SGL-SD does in the step above
(Section~\ref{sec:incidence}).
\item We show that because every step generates at least one token per request, the delay caps reduce to one allowed
step latency known before drafting. Under a bound on how far each step overshoots its profiled latency, this limit
keeps every request at most one step's overshoot past its cap, or two steps' overshoot under overlap scheduling,
whichever draft tokens are accepted (Section~\ref{sec:bound}).
\item We design \system, which runs the verification budget with the highest utility among those within the allowed
step latency. An all-or-none floor makes every speculative step verify each request's first draft token whenever a
budget has headroom for one per request (Section~\ref{sec:controller}).
\item We evaluate \system serving Qwen3-32B with its EAGLE-3 drafter~\citep{li2025eagle3} on one H200, in a 600~s
run whose middle 200~s are high load. Requests then arrive at a mean of 33.8 per second, with bursts at twice this
rate. This mean is the rate at which requests complete when a full batch of 112 requests of mean output length
decodes with AR steps. Under this high load, \system raises throughput 1.30$\times$ over AR decoding and
1.26$\times$ over SGL-SD. It cuts the \emph{regression rate}, the share of requests that regress, from 31.4\% under
SGL-SD to 0.53\%, cuts the worst slowdown, a run's largest ratio of a request's decoding time to the time AR decoding
would take to generate its tokens at the batch sizes it saw, averaged over ten runs, from 2.08 to 1.21, and puts no
request over its delay cap (Section~\ref{sec:evaluation}).
\end{itemize}

\section{Characterizing the Speculation Externality}
\label{sec:motivation}
\label{sec:externality}

SD applies to every request and raises throughput, but its effectiveness, how
many draft tokens the target model accepts, varies across requests and over
time. Because requests share each step, this variation becomes a disparity, and
in a large batch some requests regress.

\subsection{SD raises throughput}
\label{sec:lengths}
\label{sec:runtime}
\label{sec:g2r}
\label{sec:price}

\begin{figure}[t]
\centering
\scalebox{\figscale}{\includegraphics{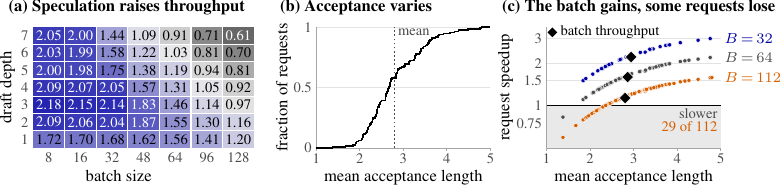}}
\caption{\textbf{SD raises throughput, but in a large batch some requests regress.}
\mbox{Qwen3-32B} with EAGLE-3 on one H200 in SGLang, acceptance left to the model.
Speedup is per-step decoding speed over AR decoding, prefill excluded.
(a)~Speedup when every request verifies its whole draft, by draft depth and batch
size, on prompts of about 740 tokens with 64 output tokens. Gray entries are
slower than AR decoding. (b)~Mean acceptance lengths at draft depth~7 of 112 chat,
code, math and summarization requests. (c)~Their speedups under SGL-SD (depth
three, all three draft tokens verified), with the first 32 requests at batch 32,
the first 64 at batch 64 and all 112 at batch 112. Diamonds mark batch throughput,
and requests in the shaded region regress.}
\label{fig:latency-batch}
\end{figure}

For Figure~\ref{fig:latency-batch} and for our evaluation, we serve Qwen3-32B
with its EAGLE-3 drafter~\citep{li2025eagle3} on one H200 GPU in
SGLang~\citep{zheng2024sglang}. With bfloat16 (BF16) weights and at most 112
requests in a batch, this is the \emph{main configuration} of our evaluation
(Section~\ref{sec:eval-setup}). We use \emph{greedy chain drafting} in the
figure and in the evaluation: the drafter proposes a single chain of draft
tokens, and each draft token is the drafter's likeliest next token after the
ones before it.

A speculative step has a \emph{draft phase}, in which every request drafts to
the step's \emph{draft depth}, and a \emph{verification phase}, in which the
target model verifies the batch's draft tokens in one pass.
Figure~\ref{fig:latency-batch}a compares SD's \emph{decoding speed}, output
tokens over decoding time, with that of AR decoding, which runs no drafter, when
every request verifies its whole draft. SD raises throughput at every batch size
in the panel, if the draft depth suits the load. At batch 32, the gain is 1.4 to
2.1$\times$, depending on the draft depth. As the batch grows, the gain shrinks
and the best draft depth falls from three to one. At batch 64, SD at draft depth
seven is slower than AR decoding.

The gain depends on how long each step takes. A decode step advances all $B$
requests in the batch at once. After every step, even an AR step, the drafter
runs a \emph{catch-up pass} (draft-extend in SGLang) over every verified token,
accepted or not. The pass updates the drafter's cache and yields the next step's
first draft token, so we count it in the draft phase.
We write the draft depth as $\ell_{\max}$, which is at most 7 draft tokens in our
implementation. Request $r$'s \emph{speculation length} $\ell_r\le\ell_{\max}$
is the number of its draft tokens that the step verifies. Before the step runs,
a scheduler chooses every request's speculation length, and together these form
the step's \emph{allocation}. The verification pass also covers each request's
last generated token, so the pass verifies
$K=\sum_{r=1}^{B}(1+\ell_r)=B+\sum_{r=1}^{B}\ell_r$ tokens, the step's
\emph{verification batch size}. The \emph{step latency} $L(B,\ell_{\max},K)$
spans the whole step, catch-up pass included. An AR step drafts nothing, so its
verification pass covers only the $B$ last generated tokens, and its step
latency is $L_{\mathrm{AR}}(B)=L(B,0,B)$. A runtime's step latencies, measured
offline over batch sizes, draft depths and values of $K$, form its
\emph{latency profile}.

Every request waits through the whole step, and both the draft phase and the
verification phase lengthen it. The draft phase chains small drafter passes, so
its \emph{drafting latency} grows with the draft depth. The target model's pass
sets the \emph{verification latency}. For a request served alone, SD's speedup
is almost free: the GPU has spare compute, so verifying several draft tokens in
one pass takes about as long as producing one token. Once a large batch has used
up this spare compute~\citep{williams2009roofline}, the verification latency
grows with $K$ on average. It can also rise abruptly where $K$ crosses a
kernel's tile boundary, and we call such a rise a \emph{latency cliff}.

A paired experiment shows this cost directly: verifying more draft tokens for
one request can slow a \emph{bystander}, another request in the same batch whose
own verification does not change. We run 48 requests on the H200 in BF16 in
deterministic-inference mode, whose batch-invariant matrix multiplication puts a
latency cliff just past each multiple of 128 in $K$ (in the default mode, which
our evaluation uses, the latency profile instead has a \emph{knee} near 163
verified tokens, past which each added verified token lengthens the step).
Every request drafts to depth seven, so only $K$ differs. With 11 requests
verifying all seven draft tokens and the other 37 none, $K$ is 125. When one
more request verifies its seven, $K$ rises to 132, past the cliff at 129, and a
bystander that verifies nothing in either case takes a median of 31.9~ms longer
to generate eight tokens. Two controls rule out other causes. With 23 verifying
requests instead of 11, the same addition moves $K$ from 209 to 216 without
crossing a cliff, and the bystander's time moves by under 1~ms. Padding every
verification pass to 384 tokens, the most the batch can verify, equalizes the
target model's work in the two original cases and closes the gap to under
1~ms. The extra time therefore comes from the larger verification pass.

\subsection{Effectiveness varies across requests and over time}
\label{sec:one-step}

The step is shared, but the gain is not: each request gains only from its own
accepted draft tokens. Request $r$ generates the draft tokens that rejection
sampling accepts and the \emph{bonus token} that the target model samples after
them, $A_r$ tokens in all, so $1\le A_r\le 1+\ell_r$. We call $A_r$ the
request's \emph{acceptance length}, and the acceptance lengths of all requests
form the step's \emph{verification outcome}, which is known only after the step.
A request's \emph{mean acceptance length} averages its acceptance length over
its steps.

Acceptance varies widely across requests. Figure~\ref{fig:latency-batch}b shows
the mean acceptance lengths of 112 requests drawn from the \emph{evaluation mix}
of chat, summarization, math and code prompts. At draft depth seven, with every
request verifying its whole draft, these lengths range from 1.38 to 4.80 tokens
per step, with a median of 2.67. Such spreads appear across datasets and
drafters, although the spread is narrow for learned drafters on some
datasets~\citep{liu2026illusion}. Acceptance also changes over time: in the same
study, EAGLE-3's mean acceptance length drifts as a long reasoning output
proceeds. The mean acceptance length of a batch therefore hides which requests
gain little, and at which steps.

\subsection{The throughput trap}
\label{sec:incidence}

In a large batch, SD can raise throughput while the requests whose draft tokens
are least likely to be accepted regress. Figure~\ref{fig:latency-batch}c shows
each request's speedup under SGL-SD, in which every request drafts three tokens
and verifies all three. In a batch of 32 requests, every request is faster than
under AR decoding. In a batch of 64, throughput is 1.59$\times$ that of AR
decoding, but one request regresses. In a batch of 112, throughput still rises
13\% over AR decoding, yet 29 of the 112 requests (26\%) regress, the slowest
running at 0.60$\times$ the speed AR decoding would give it. A request is faster
than under AR decoding only if it generates more tokens per step than the step
lasts, measured in steps of AR decoding. Under SGL-SD, the mean acceptance
length below which a request regresses rises with the batch size: 1.22 tokens
per step in a batch of 32 requests, 1.66 in a batch of 64 and 2.31 in a batch
of 112. We call judging speculation by the batch's mean throughput the
\emph{throughput trap}, as PACE~\citep{gandhi2026pacing} does for eager branch
admission in branch-parallel serving. Throughput counts tokens, not who generates
them.

We formalize the trap by comparing each step with the AR step, which gives every
request the one token that any step generates. The AR step still runs the
catch-up pass, so it is slower than a step of AR decoding: in a batch of 112
requests it takes 1.14$\times$ as long (Section~\ref{sec:eval-setup}). The
speculation externality is the step's latency beyond the AR step,
$L(B,\ell_{\max},K)-L_{\mathrm{AR}}(B)$, a cost every request in the step bears
whether or not its own draft tokens are accepted. Like the branch externality of
PACE~\citep{gandhi2026pacing}, it is measured against a step that advances every
request by one token. The draft depth sets the drafting part of this cost. Each
additional verified token adds almost nothing within a \emph{flat stretch}, a
range of $K$ between two latency cliffs, but the token that crosses a cliff adds
the cliff's whole height.

Counted in AR steps, the step lasts
$\theta=L(B,\ell_{\max},K)/L_{\mathrm{AR}}(B)$, its \emph{relative step
latency}. Generating $A_r$ tokens would take $A_r$ AR steps, so request $r$
gains if and only if it meets the \emph{break-even condition}
\begin{equation}
  A_r \;>\; \theta ,
  \label{eq:breakeven}
\end{equation}
that is, if its accepted draft tokens outnumber the AR steps that drafting and
verifying add to the step. Otherwise the request loses time in the step.

The cost of speculation is socialized, but the benefit of acceptance is
privatized. Neither turning SD off nor a fixed limit on verified tokens resolves
this tension, since such a limit must be tuned to the serving runtime, the
request mix and the batch size, and the batch size moves with load
(Figure~\ref{fig:latency-batch}a).

Even the throughput-maximizing allocation falls into the trap. At batch 112, it
drafts to depth one and verifies 110 draft tokens for 112 requests. Throughput
rises 33\% over AR decoding, but the two requests given no draft token regress,
running at 0.74$\times$ the speed of AR decoding.

Adaptive allocation rules choose which draft tokens each step verifies, but they
rank them for throughput, by the drafter's confidence, as D-cut~\citep{liu2026dcut}
and DSpark~\citep{cheng2026dspark} do, or for deadlines, as
AdaServe~\citep{li2025adaserve} does. None of them bounds the time each request
in the batch loses to speculation (Section~\ref{sec:eval-rules}). Avoiding the
trap takes a per-step controller that bounds this loss for every request while
keeping as much of SD's gain as the bound allows. It makes two decisions before
drafting. How long may the step be, given each request's delay so far? Whose
draft tokens should fill it?

\section{\system: Regulating Speculation per Step}
\label{sec:controller}

\begin{figure}[t]
\centering
\scalebox{\figscale}{\includegraphics{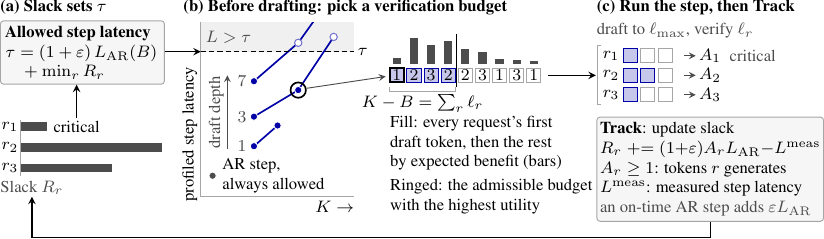}}
\caption{\textbf{Once per step, before drafting, \system sets the draft depth and
every speculation length.} (a)~The critical request, the capped request with
the least slack, sets the allowed step latency $\tau$, drawn here at pace
$\rho=1$, which lets one step spend all of that slack
(Section~\ref{sec:bound}). (b)~Each dot is a candidate verification
budget, a draft depth with a value of $K$, placed at its profiled step latency.
In each admissible budget (one within $\tau$), \system gives every request its
first draft token if any admissible budget has headroom for one draft token per
request. It then fills the rest of the budget by expected benefit and picks the
budget with the highest utility. (c)~After the step, \algvar{Track}
updates every request's slack from the tokens it generated and the step's
measured latency.}
\label{fig:overview}
\end{figure}

Once per step, \system makes the two decisions of Section~\ref{sec:incidence}
(Figure~\ref{fig:overview}). We first describe the step (Section~\ref{sec:decide}),
then derive the allowed step latency from delay caps (Section~\ref{sec:bound}),
show how \system fills the step under a utility that the operator chooses
(Section~\ref{sec:utility}), explain why per-step regulation works
(Section~\ref{sec:works}) and state its guarantees (Appendix~\ref{app:proofs}),
with a worked example (Appendix~\ref{app:example}).

\subsection{The step and its two decisions}
\label{sec:decide}

\system picks each step's draft depth: 0 for an AR step, or one of its
\emph{registered depths}, the draft depths it can use for a speculative step
(1, 3 and 7 in our runs, Appendix~\ref{app:impl}). Each request's first draft
token comes from the previous step's catch-up pass (Section~\ref{sec:runtime}),
so a step runs one drafter pass for each draft token after the first. The step then
verifies and ends with its own catch-up pass. Every request drafts to the step's
draft depth, but request $r$ verifies only its first $\ell_r$ draft tokens. Under
greedy chain drafting, a deeper draft leaves those $\ell_r$ draft tokens
unchanged, so the drafter passes beyond them only make the request wait.

The step latency depends on the allocation only through the draft depth and $K$.
A \emph{verification budget}, a draft depth with a value of $K$, therefore fixes
the step latency, which \system reads from the latency profile before the step
runs. Choosing a budget and dividing its draft tokens among requests sets the
step's \emph{plan}: its draft depth and every request's speculation length, with
the profiled latency these determine (\algvar{Plan} in
Algorithm~\ref{alg:regulator}). \system settles the plan, and with it both
decisions, before drafting: once the drafter has run to the step's draft depth,
the step has spent its drafting latency and can no longer be an AR step.

\subsection{Slack and the allowed step latency}
\label{sec:tracking}
\label{sec:bound}

To decide how long a step may be, \system tracks each request's delay. Each
step has a profiled latency $L=L(B,\ell_{\max},K)$, read from the latency profile
before it runs, and a measured latency $L^{\mathrm{meas}}$, timed as it runs.
After a step generates $A_r$ tokens for request $r$, \system updates the request's
delay $H_r$, the total time it has lost relative to AR steps, and its
\emph{AR time} $T^{\mathrm{AR}}_r$, the time AR steps would take to generate the
same tokens at the profiled AR latency $L_{\mathrm{AR}}(B)$:
\begin{equation}
  H_r \leftarrow H_r + L^{\mathrm{meas}} - A_r\,L_{\mathrm{AR}}(B),
  \qquad
  T^{\mathrm{AR}}_r \leftarrow T^{\mathrm{AR}}_r + A_r\,L_{\mathrm{AR}}(B).
  \label{eq:account}
\end{equation}
The \emph{delay cap} limits a request's delay to a \emph{delay tolerance}
$\varepsilon\ge 0$ times its AR time, plus a fixed \emph{arrival allowance}
$\beta\ge 0$ in milliseconds:
\begin{equation}
  H_r \;\le\; \varepsilon\,T^{\mathrm{AR}}_r + \beta
  \qquad\text{for every capped request } r.
  \label{eq:harm}
\end{equation}
Equivalently, a capped request's measured decoding time $T_r=T^{\mathrm{AR}}_r+H_r$
is at most $(1+\varepsilon)\,T^{\mathrm{AR}}_r+\beta$. A request that carries no
cap is \emph{best effort}. A capped request's \emph{slack}
$R_r=\varepsilon\,T^{\mathrm{AR}}_r+\beta-H_r$ is the delay it may still incur
before it reaches its cap, and starts at $\beta$ (\algvar{Admit} in
Algorithm~\ref{alg:regulator}).

Slack turns the cap into a limit on the next step. Under the accounting of
Equation~\eqref{eq:account}, which we call the \emph{delay ledger}, each
step \emph{charges} its measured latency to every request's slack and
\emph{credits} the slack $(1+\varepsilon)\,L_{\mathrm{AR}}(B)$ for each token
the request generates. Every step generates at least one token per
request, so it changes request $r$'s slack by at least
$(1+\varepsilon)\,L_{\mathrm{AR}}(B)-L^{\mathrm{meas}}$, whichever draft tokens
are accepted. Measured latency is known only after the step, so \system
considers only \emph{admissible} verification budgets, those whose profiled
latency is within the allowed step latency
\begin{equation}
  \tau \;=\; (1+\varepsilon)\,L_{\mathrm{AR}}(B) +
  \begin{cases}
    \rho\,\min_{q} R_q & \text{if } \min_{q} R_q\ge 0,\\
    \min_{q} R_q & \text{otherwise,}
  \end{cases}
  \label{eq:allowed}
\end{equation}
with the minimum over capped requests, so $\tau$ is unbounded when no request in
the batch is capped. The capped request with the least slack, the
\emph{critical request}, thus sets $\tau$. A step may last $1+\varepsilon$ times
the AR step's profiled latency, plus the \emph{pace} $\rho\in(0,1]$ times the
least slack, or plus the whole least slack when it is negative, since $\rho$
times a negative slack would loosen the limit. The AR step is always allowed.

When the utility favors long steps, $\rho=1$ lets one step spend all of the
critical request's slack, which can force AR steps after it. An AR step earns
back only $\varepsilon\,L_{\mathrm{AR}}(B)$ of slack, its credit for one token
less its profiled latency. So if that request then generates only one token, a
budget of relative step latency $\theta$ becomes admissible again only after at
least $\lceil(\theta-1-\varepsilon)/\varepsilon\rceil$ AR steps, and at
$\varepsilon=0$ not until the request leaves. A smaller $\rho$, as
PACE~\citep{gandhi2026pacing} uses for its slack fraction in branch-parallel
serving, prevents this and holds back a fraction $1-\rho$ of slack as a reserve.
The pace changes which plans are admissible, never how they rank. Our runs fix
$\rho=0.8$ unless stated otherwise, and Appendix~\ref{app:pace} gives an option
that adapts it online.

The reserve guards against a step's \emph{overshoot}
$o=\max(0,L^{\mathrm{meas}}-L)$, how much its measured latency exceeded its
profiled latency. A step within $\tau$ leaves request $r$'s slack at least
$(1-\rho)\max(R_r,0)$ minus the step's overshoot (Lemma~\ref{lem:pace}),
so a request whose reserve $(1-\rho)R_r$ is at least that overshoot keeps
nonnegative slack.
If no step overshoots by more than $\varepsilon\,L_{\mathrm{AR}}(B)$ at the
batch size $B$ of the step after it, $\tau$ therefore never falls below the AR
step's profiled latency. Under this condition, induction over steps from the
starting slack $\beta$ shows that every capped request's measured decoding time
stays within its cap up to one step's overshoot, whatever the verification
outcomes and arrivals (Proposition~\ref{prop:cap}). In the main
configuration, an AR step with a full batch of 112 requests takes 32.9~ms, so
$\varepsilon\,L_{\mathrm{AR}}(B)$ is 8.2~ms at $\varepsilon=0.25$.

Our evaluation uses \emph{overlap scheduling}, in which the engine launches a step
before it reads the previous step's acceptance. \system then charges the
previous step as one generated token per request at its profiled latency and
credits that step's accepted tokens one step later. Every capped request stays
within its cap up to two steps' overshoot when no step overshoots by more than
$\varepsilon\,L_{\mathrm{AR}}(B)$ at the batch size of the step two after it
(Proposition~\ref{prop:overlap}). The cap bounds each request's delay against
profiled AR steps at the batch sizes the request saw, not against AR decoding
(Section~\ref{sec:incidence}).

\begin{algorithm}[t]
\caption{\system Per-Step Controller}
\label{alg:regulator}
\vspace{1pt}\noindent{\footnotesize\textbf{Inputs.} \algvar{requests}
with slack $R_r$; registered
\algvar{depths}~$\ge 1$; latency profile \algvar{step\_latency}; \algvar{utility}
(objective $W$, margin $\delta$); \algvar{tolerance}~$\varepsilon$;
\algvar{allowance}~$\beta$; pace $\rho$; shared acceptance \algvar{curve}.\par}\vspace{1pt}
\begin{lstlisting}[style=cadencealg, emph={requests,step_latency,depths,utility,tolerance,allowance,rho,curve}]
def CadenceStep(requests, step_latency, depths, utility, tolerance, rho, curve):
    B = len(requests)
    ar_latency = step_latency(B, 0, B)                   # AR: one token each
    least = min(r.slack for r in requests if r.capped)   # critical request
    spend = rho * least if least > 0 else least          # rho on positive slack
    allowed = (1 + tolerance) * ar_latency + spend       # allowed step latency
    best = Plan(0, [0] * B, ar_latency)                  # always allowed
    for depth in depths:                                 # registered, >= 1
        ranked = Rank(requests, depth, utility, curve)   # floor, shared curve
        for K in CandidateK(step_latency, B, depth):     # captured, flat ends
            latency = step_latency(B, depth, K)          # fixed by depth and K
            if latency > allowed: continue               # not admissible
            lengths = Fill(ranked, K - B, latency)       # by rank, fill to K
            plan = Plan(depth, lengths, latency)
            if utility.better(plan, best): best = plan   # expected utility
    return best                                          # run it, then Track
def Track(requests, accepted, measured, ar_latency, tolerance):
    for r in requests:                                   # after verification
        r.slack += (1 + tolerance) * accepted[r] * ar_latency - measured
def Admit(request, allowance):                           # on joining the batch
    request.slack = allowance                            # start at the allowance
\end{lstlisting}
\end{algorithm}

\subsection{Choosing whose tokens fill the step}
\label{sec:utility}
\label{sec:rule}

For the second decision, the operator supplies a utility $u_r$ of each request's
decoding speed and a \emph{batch objective} $W$. The default \emph{throughput
utility} takes $u_r$ as the speed and $W$ as the sum of the $u_r$.
\emph{Priority weights} $w_r$ scale each request's utility, and
Appendix~\ref{app:utilities} gives utilities clipped at a deadline and other
batch objectives.

Suppose first that each request's \emph{survival} $s_{r,j}$, the probability
that its first $j$ draft tokens are all accepted ($s_{r,0}=1$), were known.
Survival gives the \emph{expected acceptance length}
$a_r(\ell)=\sum_{j=0}^{\ell}s_{r,j}$ and, with a \emph{margin} $\delta$, the
\emph{expected decoding speed} $p_r=\nobreak a_r(\ell_r)/(L+\delta)$. The margin
covers timing variation and work on the host (the CPU) and never enters the
cap. A draft token's \emph{expected benefit}, the expected utility it adds at a
budget's fixed latency, is proportional to $s_{r,j}$ under the throughput
utility and to $w_r s_{r,j}$ with priority weights.

\system fills each admissible budget with the draft tokens of highest expected
benefit (\algvar{Rank}), ties going to the request with less slack, but an
all-or-none floor comes first. While some admissible budget has headroom for one
draft token per request, a step verifies either no draft token or every
request's first draft token, starting with the critical request's. No request
then waits through a speculative step with nothing to verify. A request with no
draft token generates one token per step, so it loses slack in every step whose
relative step latency $\theta$ exceeds $1+\varepsilon$, and once critical it
lowers $\tau$ for the whole batch. Verifying its first draft token stops this
loss in expectation once $\theta\le(1+\varepsilon)(1+s_{r,1})$. A floor for the
critical request alone would act only after slack was lost and would never reach
best-effort requests, which have no cap, so the floor holds every request's
first draft token. Under priority weights the floor keeps its order but not its
all-or-none rule, so a budget may give draft tokens to higher-weight requests
only. Since survival never rises with $j$, each request's utility is concave in
its speculation length, and a standard exchange argument shows that this fill
maximizes the summed throughput or priority utility within each budget, among
allocations that contain the floor (Proposition~\ref{prop:fill}). \system picks
the budget that \algvar{utility.better} scores highest under $W$ at its
profiled latency, ties going to the smaller $K$ and then the smaller draft
depth.

Survival is unknown before verification, so \system reads it from one offline
acceptance curve, the same for every request, whose survival at the $j$-th draft
token comes from the upper concave hull of the curve and so never rises with
$j$. Every request then has the same survival at each draft token, so under the
throughput utility the fill gives every request its first draft token, then its
second, and so on.

\algvar{CandidateK} in Algorithm~\ref{alg:regulator}
(Appendix~\ref{app:helpers}) lists the \emph{candidate budgets}, the values of
$K$ to try at each draft depth. Every allocation of a budget runs at the same
profiled latency, whichever requests its draft tokens come from, so either all
of them are within $\tau$ or none is. Among the values of $K$ for which the
engine holds a captured CUDA graph (Section~\ref{sec:eval-setup}),
\algvar{CandidateK} keeps the largest $K$ of each flat stretch of the profile,
since verifying more never lowers expected acceptance. Where the profile instead
grows steadily with $K$, every profiled $K$ forms a stretch of its own. With 112
requests at depth seven, this leaves 20 candidate budgets, against 57 without
the restriction to captured graphs. The plan \system picks is therefore optimal
among these candidate budgets, not over every $K$. \algvar{Fill} allocates draft
tokens until each budget verifies exactly its $K$ tokens, so the step runs at
the profiled latency checked against $\tau$, even where a larger $K$ is profiled
as faster than a smaller one. Under the throughput and priority utilities the
ranking does not depend on the step latency, so \system sorts the batch's draft
tokens once per step: with 112 requests and depths one, three and seven, one
sort of 784 draft tokens, seven per request, and at most $3\times784$
evaluations of candidate budgets.

\subsection{Why per-step regulation works}
\label{sec:works}

Replanning every step closes a feedback loop: \algvar{Track} feeds realized
acceptance back into slack. Speculation that pays off earns slack and can raise
the next $\tau$. Speculation that does not pay off drains slack and can lower
the next $\tau$, so \system reduces the draft depth or $K$, whichever costs the
utility least, down to AR steps. These rebuild slack when
$\varepsilon\,L_{\mathrm{AR}}(B)$ exceeds their overshoot, but with
$\varepsilon=0$ a request at its cap can hold the batch to AR steps until it
leaves. A request can become critical if the utility passes over it, if it has
just joined the batch or if its draft tokens are always rejected, and the cap
bounds such a request's delay, not whether it receives speculation. The
acceptance curve, unlike realized acceptance, never enters $\tau$, so a poor
curve can waste speculation but cannot break a cap.

\textbf{Deployment.} \system reads only the latency profile, one offline
acceptance curve, each step's measured latency and each request's generated
tokens, never model internals, so any chain drafter fits. A request's key-value
(KV) cache and drafter state stay on one decode instance, so each instance runs
its own controller (Appendix~\ref{app:multi}).

\textbf{Setting the knobs.} At saturation (Section~\ref{sec:eval-setup})
and $\varepsilon\ge0.05$, the cap costs at most 0.22\% of throughput compared
with no cap (Table~\ref{tab:eps-sweep}), but $1+\varepsilon$ must exceed
the ratio of measured to profiled step latency (Table~\ref{tab:bias}).
Priority weights trade throughput for deadlines
(Section~\ref{sec:eval-rules}).

\section{Evaluation}
\label{sec:evaluation}

The central question of this section is whether \system escapes the throughput trap of Section~\ref{sec:incidence}, keeping the throughput of the best SD policy while putting no request over its delay cap. We follow every policy through one 600~s run whose load moves from low to high to moderate, which we call the \emph{trace} (Section~\ref{sec:eval-loads}). We then compare \system with the adaptive allocation rules of D-cut, DSpark and AdaServe (Section~\ref{sec:eval-rules}) and remove its components one at a time (Section~\ref{sec:eval-ablation}). Appendix~\ref{app:profile-accuracy} measures the accuracy of its latency profile, Appendices~\ref{app:overhead} and~\ref{app:impl-cost} measure its costs, and Appendix~\ref{app:experiments} repeats the comparison on seven more configurations and under other settings and gives the full tables behind the results we summarize here. Appendices~\ref{app:evaluation} and~\ref{app:rules} give each baseline's configuration and each allocation rule in full.

\subsection{Experimental setup}
\label{sec:eval-setup}

As in Section~\ref{sec:externality}, we serve Qwen3-32B in BF16 with its EAGLE-3 drafter~\citep{li2025eagle3} on one H200 (141~GB) in SGLang~\citep{zheng2024sglang}, with thinking mode off and no tensor parallelism, and compare \system with four baselines. A full batch of 112 requests holds about 23~GB of KV cache, so no request is preempted.

\textbf{Engine.} Every policy runs on SGLang with \system's engine changes (Appendix~\ref{app:impl}), with BF16 weights and KV cache, CUDA graphs, overlap scheduling and greedy decoding, and with deterministic-inference mode off. At most 112 requests run in a batch, waiting requests join it in arrival order, and the policies differ only in which draft tokens each step verifies.

\textbf{Arrivals.} Arrivals follow a pattern derived from the Azure LLM Inference Trace 2023~\citep{patel2024splitwise}, which alternates bursts and quiet periods of 8~s and 10~s on average. We state rates in multiples of $\lambda=33.8$ requests/s, the \emph{capacity of AR steps}: the rate at which requests complete when a full batch of 112 requests decodes with AR steps of 32.9~ms and requests average 100.6 output tokens. Bursts arrive at ten times the quiet rate, and low, moderate, near-capacity and high load average $0.3\lambda$, $0.6\lambda$, $0.9\lambda$ and $\lambda$ (Table~\ref{tab:loads} in Appendix~\ref{app:evaluation}), so high load has bursts at $2\lambda$ (67.7 requests/s). The trace replays the pattern for 600~s in three phases of 200~s, low, high and moderate load, and a request belongs to the phase in which it arrives. A \emph{steady-load run} holds one load for 100~s, and a steady-load run at \emph{saturation} holds the rates of high load.

\textbf{Workload.} The evaluation mix draws each request with equal probability from chat (ShareGPT), summarization (CNN/DailyMail), math (GSM8K) or code editing (InstructCoder). Prompts average about 700 tokens, and 90\% of them are at most 1,169 tokens long (1,780 for chat, Table~\ref{tab:setup-lengths}). A request takes its acceptance from its dataset, and within a request acceptance drifts as the output proceeds. At draft depth seven, a request's mean acceptance length averages 2.78 on the trace, and at saturation it varies across requests with a coefficient of variation of 0.24. Every request draws its output length from one lognormal distribution, with a median of 84 tokens and a mean of 100.6, clipped to between 16 and 1,024, so output length is unrelated to acceptance. Some runs add a \emph{slow class}, a share of requests whose mean acceptance length at draft depth seven is 1.39. In steady-load runs with a slow class, the other requests come from a \emph{narrow workload}, whose coefficient of variation is 0.10. Unless stated otherwise, the slow-class runs, the ablations and Appendix~\ref{app:experiments} use steady-load runs at saturation in the main configuration.

\textbf{Runs and seeds.} Each configuration runs ten seeds. A seed fixes the arrival times and every request's dataset, prompt, output length and class, so all policies serve the same requests, and we pair runs by seed when we report a ratio. A steady-load run measures after a 10~s warm-up. Intervals are 95\% $t$-intervals over seeds.

\textbf{Baselines.} We compare \system with four baselines, all run in SGLang (SGL). SGL-AR is AR decoding, with the drafter off. SGL-SD, SGLang's default, drafts to depth three and verifies all three draft tokens of every request, and SGL-SD-D7 drafts to depth seven and verifies all seven. In a batch of $B$ requests, SGL-SD thus verifies $4B$ tokens per step and SGL-SD-D7 $8B$. SGL-SD-C320 also drafts to depth seven but verifies at most 320 tokens per step, counting each request's last generated token. It verifies every request's first draft token, then every request's second, and so on, up to this limit. Of nine limits from 144 to 448 verified tokens per step, 320 gave the highest throughput at saturation: 224 and 256 came within 0.2\% of it, and 144 and 448 gave 19\% and 11\% less (Table~\ref{tab:setup-caps}). \system uses the throughput utility, one offline acceptance curve shared by every request, delay tolerance $\varepsilon=0.25$, arrival allowance $\beta=40$~ms and pace $\rho=0.8$. Each step, \system either runs an AR step or drafts to depth 1, 3 or 7.

\textbf{Tolerance and deadline.} The delay tolerance $\varepsilon=0.25$ lets a capped request take at most 25\% longer than AR steps would take for the same tokens at the same batch sizes, plus the arrival allowance $\beta=40$~ms. An AR step verifies no draft token but still runs the drafter's catch-up pass, and at a batch of 112 requests it takes 32.9~ms. A capped request in such batches therefore averages at most 41.1~ms per token plus $\beta$ over its output length, well under the per-token targets of 100 to 200~ms that DistServe~\citep{zhong2024distserve} sets for chat, code and summarization. An SGL-AR step takes 28.8~ms, so an AR step takes 1.14 times as long, and against AR decoding the cap lets a request take up to 1.43 times as long, or 1.26 times at $\varepsilon=0.1$, not counting $\beta$. The allowance $\beta$, about 1.2 AR steps, is the slack each request starts with, so it can join speculative steps before its own steps have earned any.

In \emph{classed traffic}, 25\% of requests are \emph{tight}: they are capped at $\varepsilon=0.25$ and scored against a 20~ms deadline, the one AdaServe's rule runs with, on their time per output token (TPOT), measured from \emph{admission}, when a request leaves the queue and joins the running batch. The rest are best effort, with neither a cap nor a deadline. The deadline lies between the step latency of AR decoding with one request, 19.0~ms, and with 112 requests, 28.8~ms, so with a full batch, meeting it takes speculation.

\textbf{Metrics.} \emph{Throughput} is the output tokens generated in steps that start with requests waiting in the queue, divided by the summed measured latency of those steps, and we report it relative to SGL-AR. Under the high load of the trace, throughput averages all ten seeds, and at saturation nine of them, leaving out the one seed in which some policy has requests waiting at the start of fewer than 5\% of its steps. A request's \emph{TPOT} is its time to departure divided by its output length. We measure it from admission, which leaves out the request's wait in the queue and is the clock of the 20~ms deadline. Each table states whether its TPOT runs from admission or from the request's \emph{arrival}, which includes that wait. Throughput and TPOT count only the time of decode steps (Appendix~\ref{app:prefill} adds co-located prefill). A request's \emph{slowdown} is its decoding time divided by the time AR decoding would take to generate its tokens at the batch sizes it saw, and the \emph{worst slowdown} is the largest slowdown in a run, averaged over runs. A request regresses when its slowdown exceeds one. The regression rate is the share of requests that regress. \emph{Regression-free throughput} targets the externality we study: it is throughput counting only the tokens of requests that do not regress. Whereas slowdown compares a request with AR decoding, the cap compares it with AR steps. A request is \emph{over the cap} if its measured delay at departure breaks Equation~\eqref{eq:harm}, that is, if its measured decoding time at departure exceeds $(1+\varepsilon)$ times its AR time plus $\beta$, where its AR time is the time AR steps would take to generate its tokens at the profiled AR latency and the batch sizes it saw. Policies without a cap are judged against the cap at $\varepsilon=0.25$. Being over the cap is a different event from regressing.

\begin{figure}[t]
\centering
\includegraphics[width=\textwidth]{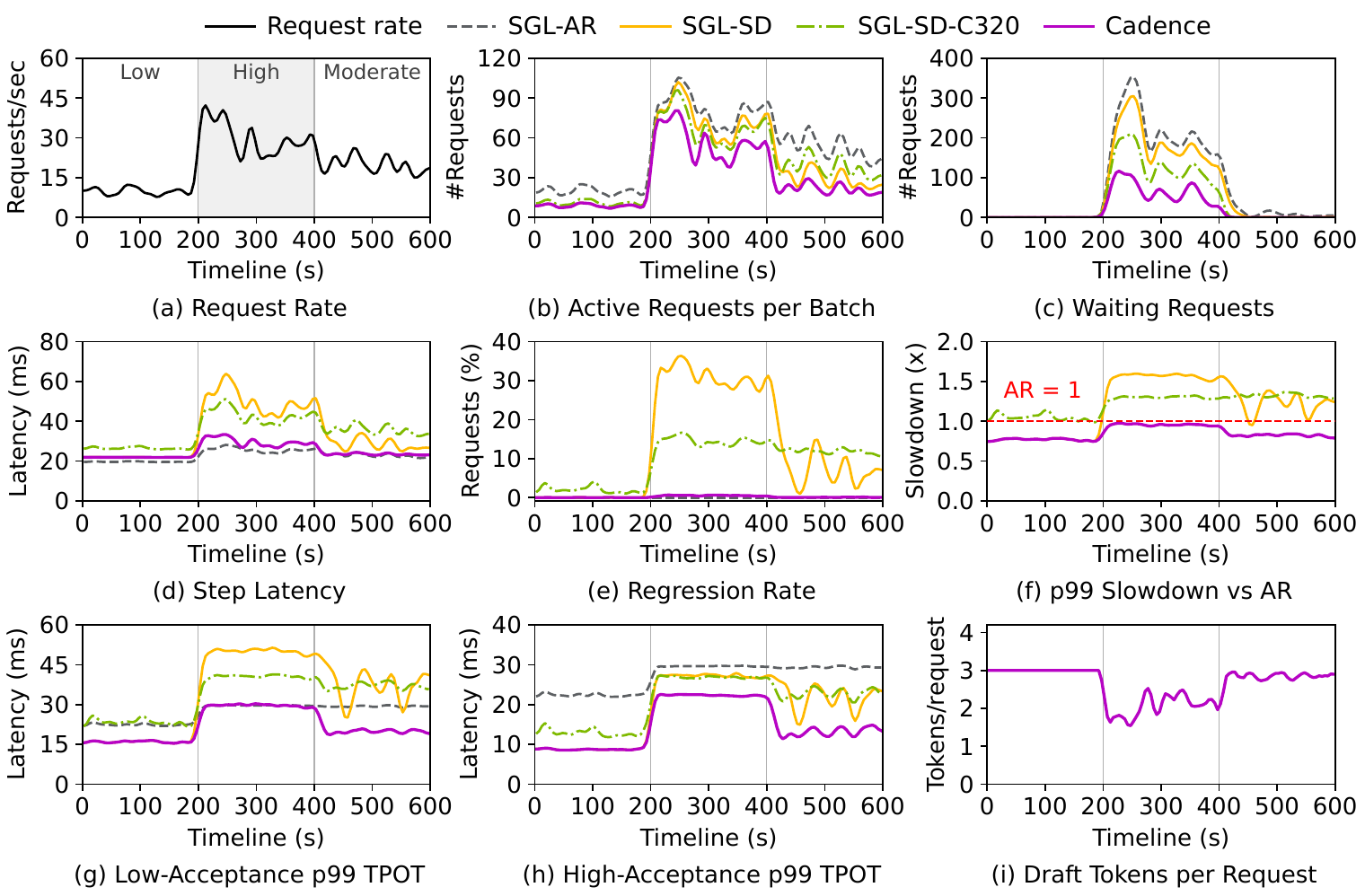}
\caption{\textbf{As the load changes, \system drains the queue as fast as any policy and regresses almost no request.} The trace (Section~\ref{sec:eval-setup}): 200~s each of low, high and moderate load. Panels (a) to (d) and (i) show means over ten seeds. The per-request panels (e) to (h) pool the requests of all ten seeds that depart in each 5~s bin. Low and high acceptance are the quarters of requests with the lowest and highest mean acceptance lengths at draft depth seven. SGL-SD-D7 is not drawn: under high load its queue averages 919 requests. Panel (i), the draft tokens each request verifies per step, draws only \system.}
\label{fig:eval}
\end{figure}

\subsection{Escaping the throughput trap}
\label{sec:eval-loads}

Figure~\ref{fig:eval} follows the policies through the trace. The throughput trap can arise in a large batch (Section~\ref{sec:incidence}), so high load, whose bursts fill the batch, is the main test.

\textbf{Low load (0 to 200~s).} Every policy serves requests as fast as they arrive, and no queue forms.
\system, like SGL-SD, drafts three tokens per request and verifies four: each request's last generated token and its three draft tokens (Figure~\ref{fig:eval}i). Both policies regress 0.02\% of requests.

\textbf{High load (200 to 400~s).} Bursts at twice the capacity of AR steps
(67.7 requests/s) fill the batch. Although many requests fail the break-even
condition~\eqref{eq:breakeven}, SGL-SD keeps verifying three draft
tokens per request, so its steps average 39.5~ms, against 27.9~ms
for \system (Table~\ref{tab:trace-phases} in Appendix~\ref{app:eval-main}). SGL-SD reaches 1.03$\times$ SGL-AR's
throughput and regresses 31.4\% of requests, against a 13\% throughput gain and a 26\% regression rate
in one step at batch 112 (Figure~\ref{fig:latency-batch}c). The 99th-percentile (p99) slowdown is 1.57 for SGL-SD and 0.96 for \system (Figure~\ref{fig:eval}f).
The quarter of requests with the lowest mean acceptance length at draft depth seven loses time under SGL-SD: its p99 TPOT is 50.4~ms,
against 29.8~ms under \system and 29.1~ms under SGL-AR (Figure~\ref{fig:eval}g).

\system instead speculates less. It drafts about 2.3 tokens per request per step. With a full batch, it verifies 224 tokens per step, each request's last generated token and one draft token, against 448 for SGL-SD, and it runs no AR step at any load. \system reaches 1.30$\times$
SGL-AR's throughput, 1.26$\times$ SGL-SD's, 2.08$\times$ \mbox{SGL-SD-D7}'s and 1.14$\times$
SGL-SD-C320's. Its queue averages 65.8 requests, compared with 183.6 for
SGL-SD and 214.6 for SGL-AR (Figure~\ref{fig:eval}c). \system regresses 0.53\% of requests, against 14.7\% under SGL-SD-C320 (Figure~\ref{fig:eval}e). The highest-acceptance quarter gains under \system too: its p99 TPOT is 22.3~ms, against 27.3~ms under SGL-SD (Figure~\ref{fig:eval}h).

\textbf{Moderate load (400 to 600~s).} Bursts arrive at 1.2 times the capacity of AR
steps (40.6 requests/s). They outpace SGL-AR and SGL-SD, whose queues average 19.0 and 9.6 requests,
but not \system, whose queue averages 0.9 requests.
SGL-SD still regresses 7.8\% of requests (p99 slowdown 1.31), against 0.08\% under \system. The lowest-acceptance quarter's p99 TPOT is now 21.5~ms under \system, below SGL-AR's 29.0~ms.

\textbf{Summary.} Under high load, \system raises regression-free throughput 1.29$\times$ over SGL-AR (Table~\ref{tab:trace-phases}). Against SGL-SD, it raises throughput 1.26$\times$ and regression-free throughput 1.80$\times$. Paired by seed over the ten runs, SGL-AR's throughput and regression-free throughput lie 22.96\% and 22.60\% below \system's, and SGL-SD's 20.94\% and 44.45\% below, each with a 95\% interval within 1.8 percentage points (Table~\ref{tab:appx-rules-trace}b in Appendix~\ref{app:rules}). \system cuts the regression rate from 31.4\% to 0.53\%, the share of requests over the cap from 2.25\% to 0, and the worst slowdown, averaged over the ten runs, from 2.08 to 1.21. The lead holds under \emph{goodput}, which counts only the tokens of requests whose TPOT from admission meets a fixed target: at 25, 30, 40 and 50~ms, \system's goodput is 2.50, 1.65, 1.30 and 1.27$\times$ SGL-SD's and 1.65, 1.23, 1.14 and 1.14$\times$ SGL-SD-C320's. It also holds when TPOT runs from arrival, counting the wait in the queue, and, at 1.29$\times$ over SGL-SD, when only the tokens of requests that end within the delay cap count (Appendix~\ref{app:goodput}).

\textbf{Steady-load runs.} Table~\ref{tab:eval-full} in Appendix~\ref{app:eval-main} repeats the comparison in steady-load runs, with 95\% intervals over runs and TPOT measured from arrival, so it includes queueing. Its figures at saturation, such as the 29.0\% of requests that SGL-SD regresses and the 0.4\% that \system regresses, come from these runs, not from the trace. At saturation, SGL-SD, SGL-SD-D7 and SGL-SD-C320 put 2.0, 56.0 and 0.2\% of requests over the cap, while under \system no request exceeds its cap in any run, after any step, not only at departure.

\textbf{Whom the cap protects.} The per-step depth choice earns the gains (Section~\ref{sec:eval-ablation}), and at $\varepsilon=0.25$ the allowed step latency changes no step's plan, on the trace or at saturation (Appendix~\ref{app:slo}). The cap instead bounds each request's delay, whatever the acceptance, under the conditions of Propositions~\ref{prop:cap} and~\ref{prop:overlap}, which limit how far a step may overshoot its profiled latency. Host stalls, pauses on the CPU host that delay a step past its profiled latency, break these conditions on 0.18\% of \system's steps on the trace (Appendix~\ref{app:profile-accuracy}). To stress the cap, we add a 10\% slow class (Section~\ref{sec:eval-setup}) to steady-load runs at saturation (Table~\ref{tab:eval-slow} in Appendix~\ref{app:eval-main}). SGL-SD then puts 7.6\% of all requests and 76.8\% of the slow class over the cap at $\varepsilon=0.25$, and 84.7\% of the slow class at $\varepsilon=0.1$. \system puts no request over the cap at either tolerance, while reaching 1.24$\times$ SGL-AR's throughput.

\begin{table}[t]
\centering
\footnotesize
\setlength{\abovecaptionskip}{6pt}\setlength{\belowcaptionskip}{4pt}
\caption{\textbf{Adaptive allocation rules do not bound each request's delay.} Each rule runs on \system's drafter, latency profile and engine without a cap, and we judge its requests against the cap after the run. At full depth 7, a rule drafts seven tokens per request every step, as published. With \system's depth choice, it picks each step's depth from 1, 3 and 7 under its own objective. Ratios are relative to \system, in (b) with equal weights. (a)~Columns 2 to 4 come from the trace under high load, and columns 5 and 6 from the 10\% slow class at saturation (Table~\ref{tab:eval-slow}). The indented row ranks draft tokens by each request's true survival, which no drafter observes. (b)~Classed traffic at saturation, with TPOT from admission (Section~\ref{sec:eval-setup}). An AdaServe budget counts each request's last generated token. The last row gives tight requests a priority weight of 4.}
\label{tab:eval-rules}
\setlength{\tabcolsep}{2.2pt}
\par\vspace{1pt}(a)~Trace and slow class\par\vspace{3pt}
\begin{tabular}{@{}lccccc@{}}
\toprule
 & throughput & regression-free & regressed & \multicolumn{2}{c}{slow class over the cap (\%)} \\
\cmidrule(lr){5-6}
policy & / \textsc{Cadence} & thr.\ / \textsc{Cadence} & (\%) & $\varepsilon=0.25$ & $\varepsilon=0.1$ \\
\midrule
SGL-SD & 0.79$\times$ & 0.56$\times$ & 31.4 & 76.8 & 84.7 \\
D-cut rule, full depth 7 & 0.89$\times$ & 0.83$\times$ & 8.7 & 1.2 & 35.0 \\
DSpark rule, full depth 7 & 0.91$\times$ & 0.82$\times$ & 10.7 & 13.4 & 57.3 \\
D-cut rule + \textsc{Cadence}'s depth choice & 1.00$\times$ & 1.00$\times$ & 0.53 & 0 & 0.03 \\
DSpark rule + \textsc{Cadence}'s depth choice & 1.01$\times$ & 1.01$\times$ & 0.75 & 0 & 0 \\
\quad ranked by true survival & 1.00$\times$ & 0.97$\times$ & 3.5 & 0 & 40.4 \\
\textsc{Cadence} & 1.00$\times$ & 1.00$\times$ & 0.53 & 0 & 0 \\
\bottomrule
\end{tabular}

\vspace{6pt}
\par\vspace{1pt}(b)~Classed traffic\par\vspace{3pt}
\begin{tabular}{@{}lccc@{}}
\toprule
 & tight requests & throughput & best-effort requests \\
policy & meeting 20~ms (\%) & / \textsc{Cadence} & regressed (\%) \\
\midrule
AdaServe rule, budget 448 & 19.9 & 0.79$\times$ & 31.3 \\
AdaServe rule, budget 320 & 36.7 & 1.00$\times$ & 0.81 \\
AdaServe rule, budget 224 & 41.3 & 1.00$\times$ & 0.40 \\
AdaServe rule, budget 162 & 72.2 & 0.94$\times$ & 5.4 \\
\textsc{Cadence}, equal weights & 42.2 & 1.00$\times$ & 0.37 \\
\textsc{Cadence}, priority weight 4 & 83.7 & 0.94$\times$ & 19.7 \\
\bottomrule
\end{tabular}
\end{table}

\subsection{Adaptive allocation rules}
\label{sec:eval-rules}

Adaptive allocation rules choose which draft tokens each step verifies. To test whether this choice also bounds each request's delay, we run the rules of D-cut~\citep{liu2026dcut}, DSpark~\citep{cheng2026dspark} and AdaServe~\citep{li2025adaserve} on \system's EAGLE-3 drafter, latency profile, engine, workloads and metrics, since no released DSpark drafter targets Qwen3-32B. Each rule runs without a cap, and we judge its requests against the cap after the run (Table~\ref{tab:eval-rules}). D-cut's and DSpark's rules rank the batch's draft tokens by the drafter's confidence and pick the budget with the most expected generated tokens per unit of step latency: D-cut among four fractions of the \emph{full draft}, in which every request verifies all its draft tokens, and DSpark among all budgets. Neither reads a deadline or a request's delay. Both were designed for drafters that emit a whole block of draft tokens in about one drafter pass, and as published they draft the whole block every step, which on EAGLE-3 is a chain of seven draft tokens that costs 5.5~ms more per step than depth one at a batch of 112 requests. At this full depth 7, the two rules reach 0.89$\times$ and 0.91$\times$ \system's throughput under the trace's high load and, in the slow-class runs of Section~\ref{sec:eval-loads}, put 35.0\% and 57.3\% of the slow class over the cap at $\varepsilon=0.1$ (Table~\ref{tab:eval-rules}a).

With \system's depth choice instead, each rule picks every step's draft depth from \system's depths 1, 3 and 7 by its own objective, expected generated tokens per unit of step latency, so the comparison isolates the allocation rule. Both rules then match \system's throughput: D-cut's rule stays within 0.10\% of it, and DSpark's rule leads it by 0.85\% on the trace and by 1.84\% and 1.92\% in the slow-class runs at $\varepsilon=0.25$ and 0.1 (Table~\ref{tab:eval-rules}a for the trace, and Table~\ref{tab:appx-rules-trace}c and~d in Appendix~\ref{app:rules} for the slow-class runs).

The depth choice sets throughput, but the order in which a rule ranks draft tokens decides which requests lose time. With the depth choice, both rules keep the slow class within the cap at $\varepsilon=0.25$ and $\varepsilon=0.1$, except 0.03\% of it under D-cut's rule at $\varepsilon=0.1$, yet neither rule reads each request's delay or bounds it. Ranking by each request's true survival $s_{r,j}$ (Section~\ref{sec:utility}), which no drafter observes, does not supply this bound either. Survival stays with a request from step to step, so in every step this ranking puts last the same requests, those least likely to have their draft tokens accepted. Under the trace's high load, it lowers the p99 TPOT of the highest-acceptance quarter of requests by 0.5~ms (21.73 against 22.27~ms under \system) but raises that of the lowest-acceptance quarter by 8.8~ms (38.6 against 29.8~ms, Table~\ref{tab:appx-rules-trace}a). In the slow-class runs, it puts 40.4\% of the slow class over the cap at $\varepsilon=0.1$. \system, which reads no confidence signal, puts no request of the slow class over the cap at either tolerance.

AdaServe's rule serves deadlines first. Table~\ref{tab:eval-rules}b compares it with \system on classed traffic at saturation (Section~\ref{sec:eval-setup}). Under a fixed budget of verified tokens per step, the rule first gives draft tokens to the tight requests furthest behind their deadlines and then fills the rest of the budget by the drafter's confidence. We run it at budgets of 162, 224, 320 and 448 verified tokens, the smallest at the knee of the latency profile (Section~\ref{sec:runtime}). With equal weights, \system meets the deadline for 42.2\% of tight requests. At budgets 224 and 320, which match \system's throughput, a full-batch step drafts to depth one as \system does, yet the rule meets the deadline for fewer tight requests, 41.3\% and 36.7\%, and regresses more best-effort requests. At budget 448 it drafts to depth three, as SGL-SD does: 19.9\% of tight requests meet the deadline, and 2.4\% end over the cap they carry under \system (Appendix~\ref{app:rules}). The rule meets the deadline for 72.2\% only at budget 162, at 0.94$\times$ \system's throughput. DSpark's rule with \system's depth choice reads no deadline, yet it meets the deadline for 47.4\% of tight requests at 1.01$\times$ \system's throughput (Table~\ref{tab:appx-rules-classed}).

Priority weights let \system trade throughput for deadlines too. At the same 0.94$\times$ throughput, \system with a priority weight $w_r=4$ on tight requests meets the deadline for 83.7\% of them by withholding draft tokens from best-effort requests, which carry no cap. The best-effort requests absorb the delay: 19.7\% of them regress, against 5.4\% under AdaServe's rule at budget 162. Some rules thus lead \system, in throughput by under 2\% or in the share of tight requests that meet a deadline, but none bounds a request's delay. \system's bound (Propositions~\ref{prop:cap} and~\ref{prop:overlap}) needs no confidence signal, and every run here uses overlap scheduling, so the two-overshoot bound applies.

\subsection{Ablations}
\label{sec:eval-ablation}

The comparisons above credit the per-step depth choice with \system's throughput and the cap with its bound on each request's delay. To isolate each component, we remove one at a time and compare each variant with \system on the same ten seeds (Table~\ref{tab:ablations} in Appendix~\ref{app:ablations}). W1 is the evaluation mix at saturation with $\varepsilon=0.25$, and its low-acceptance group is the lowest-acceptance quarter. W2 is the trace under high load with $\varepsilon=0.25$, in which a 10\% minority has the slow class's mean acceptance length of 1.39 and the other requests have theirs raised to 4.50. W3 adds the 10\% slow class to steady-load runs at saturation with $\varepsilon=0.1$ (the other requests from the narrow workload).

Fixing the draft depth at one or three still lets \system choose an AR step and $K$ in each step. Without the budget choice, each depth verifies at most 256 tokens per step, counting each request's last generated token, the best such limit on W1. Without the cap, $\varepsilon=\infty$. Without the floor, the fill may skip requests despite headroom. The pace row sets $\rho=1$ instead of 0.8. The profiled-ledger row charges each step's profiled latency rather than its measured latency in Equation~\eqref{eq:account}.

The per-step choice of draft depth earns \system's throughput. Fixing the draft depth at three costs 12.6\% of throughput on the evaluation mix at saturation and raises the regression rate by 6.9 percentage points. Fixing it at one matches \system at a full batch but costs latency: median TPOT in the trace's low-load phase rises from 8.6 to 11.0~ms. Only the per-step choice gets both.

The depth choice also makes the cap nearly free. At $\varepsilon=0.25$, $\tau$ changes no step's plan on W1 or W2. On W3 it changes the plan on 0.6\% of steps, and the cap costs 0.08\% of throughput. When the depth cannot adapt, the cap does the work. With the depth fixed at three and no cap, 64.7\% of W3's slow class and 27.2\% of W2's minority end over the cap, the latest 3.5 and 1.6~s past it. Restoring the cap makes $\tau$ change the plan on 15.6, 18.2 and 43.9\% of steps on W1, W2 and W3, and turns 13.2\% of W3's steps into AR steps, at a throughput cost. It leaves 0.122\% of W3's slow class and 0.125\% of W2's minority over the cap, after steps that overshoot their profiled latency. With an AR step of 32.9~ms at a batch of 112, one overshoot's bound $\varepsilon\,L_{\mathrm{AR}}(B)$ is 8.2~ms at $\varepsilon=0.25$ and 3.3~ms at $\varepsilon=0.1$. W3's latest request ends 0.3~ms past its cap, within one such overshoot. W2's ends 12.9~ms past, within the two that Proposition~\ref{prop:overlap} allows under overlap scheduling if its condition held on that request's steps.

The other components matter less on these workloads. Choosing $K$ per step, rather than capping each depth at 256 verified tokens, adds 0.6\% of throughput on W3 and lowers the slow class's regression rate by 2.5 percentage points. Without the floor, the step logs match \system's bit for bit on every seed, so the case the floor rules out never arose. Setting the pace to $\rho=1$ moves throughput by under 0.01\%, and charging the delay ledger at profiled latency moves it by under 0.03\%.

\textbf{Overhead.} \system's per-step decision runs on the host within the step, and the profile includes it. On the main configuration it takes 0.4~ms at the median and 1.2~ms at p99, 1.2\% and 3.6\% of the 32.9~ms AR step at a full batch of 112 requests (Appendix~\ref{app:overhead}).

\section{Related Work}
\label{sec:related}

Like \system, several systems profile step latency offline or choose how much to speculate at each step, but they tune speculation for throughput or for deadlines. D-cut~\citep{liu2026dcut} and DSpark~\citep{cheng2026dspark} target drafters that emit a whole block of draft tokens in about one drafter pass, and both rank the batch's draft tokens by the drafter's confidence. D-cut jointly chooses how many tokens to verify and which prefix of each request's draft they cover, using a profile of whole-step latency measured at startup. DSpark pairs a block drafter with a verification scheduler that handles step costs that rise unevenly rather than smoothly as the batch verifies more tokens. ECHO~\citep{hu2026echo} treats the batch as one draft tree under a fixed budget of verified tokens for the whole batch. BanditSpec~\citep{hou2025banditspec} treats each speculation length as a bandit arm and, in its serving experiment, picks one length per step for the whole batch, while Nightjar~\citep{li2025nightjar} sets one batch-wide speculation length per step from the batch size alone. Deadline-aware systems instead tie speculation to latency targets. AdaServe~\citep{li2025adaserve} sets a budget of verified tokens per step by profiling the hardware, treats a step's latency as constant within that budget and fills it deadline-first, starting with the requests furthest behind their per-token deadlines. AdaSpec~\citep{huang2025adaspec} tests each step's time against a per-token latency target, and WISP's batch scheduler for drafters on edge devices~\citep{li2026wisp} tests each batch's estimated completion time against the deadline of every request in it. In branch-parallel serving, PACE~\citep{gandhi2026pacing} admits branches when the batch's deadline slack absorbs the estimated extra latency. None of these methods bounds the delay that speculation imposes on the requests in the batch. \system instead asks how much the batch may speculate, given the delay each request has already absorbed, and answers before drafting, from the slack each request has left under its cap, without reading the drafter's confidence. Appendix~\ref{app:related} discusses these methods further.

\section{Conclusion and Limitations}
\label{sec:conclusion}

\system treats speculative decoding in a shared batch as an externality to
regulate, because one request's draft tokens can lengthen every request's step. Before each step, it turns the requests' delay caps into one allowed step latency, and an all-or-none floor gives every request its first draft token in a speculative step whenever that latency allows. Under high load on the trace of Section~\ref{sec:eval-loads}, \system raises throughput 1.30$\times$ over SGL-AR and 1.26$\times$ over SGL-SD, cuts the regression rate from SGL-SD's 31.4\% to 0.53\% and puts no request over its cap. Its regression-free throughput, which counts only the tokens of requests that do not regress, is 1.29$\times$ SGL-AR's and 1.80$\times$ SGL-SD's. Its gains depend on how widely acceptance varies across requests. At saturation, its throughput is 1.25$\times$ SGL-SD's on a workload whose mean acceptance length varies little across requests, and 1.48$\times$ when half of that workload's requests instead have a mean acceptance length of 1.39 at draft depth seven (Appendix~\ref{app:spread}).

We evaluate greedy chain drafting, and our main evaluation uses one model on one GPU. Appendix~\ref{app:generality} adds seven more configurations with other models, GPUs and precisions, and those that span several GPUs use tensor parallelism. The latency profile does not model how step latency changes with context length, and we evaluate neither long contexts nor expert parallelism (Appendices~\ref{app:context} and~\ref{app:multi}). The bound on each request's delay is guaranteed only when no step overshoots its profiled latency by more than $\varepsilon\,L_{\mathrm{AR}}(B)$ at the batch size of the step after it, or of the step two after it under overlap scheduling (Propositions~\ref{prop:cap} and~\ref{prop:overlap}). Under these conditions, a request's measured delay exceeds its cap by at most one step's overshoot, or two under overlap scheduling. With a full batch of 112 requests at $\varepsilon=0.25$, $\varepsilon\,L_{\mathrm{AR}}(B)$ is 8.2~ms. At this tolerance, host stalls break these conditions on 0.18\% of \system's steps on the trace. Even so, the results suggest that speculation need not trade the
slowest requests for throughput: a per-step controller can raise throughput
while bounding the delay each request bears.

\label{end:body}

\bibliographystyle{iclr2027_conference}
\bibliography{references}

\appendix
\AtBeginEnvironment{table}{\setlength{\abovecaptionskip}{6pt}\setlength{\belowcaptionskip}{4pt}}
\newcommand{\axKVperTok}{256~KiB\xspace}
\newcommand{\axKVbatchGB}{23~GB\xspace}
\newcommand{\axKVbatchTok}{about 90k\xspace}
\newcommand{\axLoffOne}{19.0~ms\xspace}
\newcommand{\axLoff}{28.8~ms\xspace}
\newcommand{\axLAR}{32.9~ms\xspace}
\newcommand{\axLambda}{33.8 requests/s\xspace}
\newcommand{\axDeadlineGap}{48.8 points\xspace}
\newcommand{\axFiveX}{95~ms\xspace}
\newcommand{\axGridBatches}{1, 8, 16, 32, 48, 64, 96, 112, 128\xspace}
\newcommand{\axGridKstep}{8 tokens\xspace}
\newcommand{\axGridReps}{20 timed steps after 5 warm-up steps\xspace}
\newcommand{\axGridPoints}{714\xspace}
\newcommand{\axGridMinutes}{16.0 minutes\xspace}
\newcommand{\axFPCadSlow}{4.0\%\xspace}
\newcommand{\axQMoESD}{2.19\xspace}
\newcommand{\axQMoEDsev}{4.5\%\xspace}
\newcommand{\axQMoEKnee}{1,246\xspace}
\newcommand{\axDSCad}{1.67\xspace}
\newcommand{\axDSKnee}{1,271\xspace}
\newcommand{\axDSDsev}{43.1\%\xspace}
\newcommand{\axMavSD}{1.53\xspace}
\newcommand{\axMavSDslow}{2.2\%\xspace}
\newcommand{\axMavCadSlow}{2.1\%\xspace}
\newcommand{\axMavDsev}{14.7\%\xspace}
\newcommand{\axMavPremium}{1.51\xspace}
\newcommand{\axMainPremium}{1.14\xspace}
\newcommand{\axMavPnn}{8.2\%\xspace}
\newcommand{\axMavLAR}{19.5\xspace}
\newcommand{\axDSmedian}{0.7\xspace}
\newcommand{\axMainKnee}{163\xspace}
\newcommand{\axMapeAll}{1.9\%\xspace}
\newcommand{\axOverMedian}{0.05\xspace}
\newcommand{\axOverPnnCad}{1.2\xspace}
\newcommand{\axOverMax}{20.5\xspace}
\newcommand{\axOverShare}{0.18\%\xspace}
\newcommand{\axTrLightDsev}{2.9\%\xspace}
\newcommand{\axTrLightCap}{2.0\%\xspace}
\newcommand{\axTrModDsev}{93.2\%\xspace}
\newcommand{\axTrModCad}{0.08\%\xspace}
\newcommand{\axDSpnn}{1.6\xspace}
\newcommand{\axBsixfourCad}{1.75\xspace}
\newcommand{\axBsixfourSDslow}{2.4\%\xspace}
\newcommand{\axBmaxSDslow}{40.4\%\xspace}
\newcommand{\axBmaxCadSlow}{1.4\%\xspace}
\newcommand{\axBsmall}{2.07\xspace}
\newcommand{\axBtwoDsev}{5.7\%\xspace}
\newcommand{\axEpsZeroSlowLo}{0.5\%\xspace}
\newcommand{\axEpsZeroSlowHi}{2.9\%\xspace}
\newcommand{\axEpsZeroTlo}{0.88\xspace}
\newcommand{\axEpsZeroThi}{0.93\xspace}
\newcommand{\axEpsZeroMaxOver}{82\%\xspace}
\newcommand{\axEpsZeroFastLo}{1.26\xspace}
\newcommand{\axEpsZeroFastHi}{1.29\xspace}
\newcommand{\axSpreadNarrow}{1.25\xspace}
\newcommand{\axSpreadHalf}{1.48\xspace}
\newcommand{\axBiasRequests}{28,171\xspace}
\newcommand{\axBiasQuarterT}{1.30\xspace}
\newcommand{\axBiasCredit}{0.99\xspace}
\newcommand{\axBiasPace}{0.012\xspace}
\newcommand{\axBiasTrueMax}{76~ms\xspace}
\newcommand{\axPrefillSix}{71~ms\xspace}
\newcommand{\axPrefillCap}{10.3\xspace}
\newcommand{\axPrefillShare}{73\%\xspace}
\newcommand{\axPrefillCad}{1.04\xspace}
\newcommand{\axPrefillSD}{1.01\xspace}
\newcommand{\axPrefillDsev}{0.87\xspace}
\newcommand{\axPrefillARpf}{24.6\xspace}
\newcommand{\axPrefillCadpf}{21.5\xspace}
\newcommand{\axPrefillDsevpf}{41.4\xspace}
\newcommand{\axPrefillARlight}{100\xspace}
\newcommand{\axPrefillCadlight}{105\xspace}
\newcommand{\axGenSDgain}{2 to 4\%\xspace}
\newcommand{\axGenSDslow}{27.0 to 30.9\%\xspace}
 \newcommand{\axxAccGainZero}{1.26\xspace}
\newcommand{\axxAccGainMax}{1.59\xspace}
\newcommand{\axxAccSlowGapZero}{30.8\xspace}
\newcommand{\axxAccOverZero}{2.3\%\xspace}
\newcommand{\axxAccOverMax}{71.8\%\xspace}
\newcommand{\axxAccOrdZero}{31.4\%\xspace}
\newcommand{\axxAccOrdMax}{38.1\%\xspace}
\newcommand{\axxAccOrdCadLo}{0.5\xspace}
\newcommand{\axxAccOrdCadHi}{0.7\%\xspace}
\newcommand{\axxModQueueZero}{9.6\xspace}
\newcommand{\axxModQueueMax}{949\xspace}
\newcommand{\axxQualGainHigh}{1.01\xspace}
\newcommand{\axxQualGainLow}{1.67\xspace}
\newcommand{\axxARtpotHigh}{29.1\xspace}
\newcommand{\axxMoeLen}{1,279\xspace}
\newcommand{\axxMoeLenMean}{790\xspace}
\newcommand{\axxMoeKneeLo}{417\xspace}
\newcommand{\axxMoeKneeHi}{2,724\xspace}
\newcommand{\axxMoeOnsetLo}{1.25\xspace}
\newcommand{\axxMoeOnsetHi}{2.6\xspace}
\newcommand{\axxGptSmall}{19.4\%\xspace}
\newcommand{\axxDSSmall}{10.6\%\xspace}
\newcommand{\axxMavSmallLo}{10.5\xspace}
\newcommand{\axxMavSmallHi}{15.6\%\xspace}
\newcommand{\axxTouchGpt}{95\xspace}
\newcommand{\axxTouchMav}{382\xspace}
\newcommand{\axxDSFirst}{336\xspace}
\newcommand{\axxDSTen}{768\xspace}
\newcommand{\axxDSCap}{469\xspace}
\newcommand{\axxQBFTen}{800\xspace}
\newcommand{\axxQBFCap}{193\xspace}
\newcommand{\axxMoeLenRatio}{1.6\xspace}
\newcommand{\axxPastGainLo}{3\xspace}
\newcommand{\axxPastGainHi}{4\%\xspace}
\newcommand{\axxGptCapSlow}{76.4\%\xspace}
\newcommand{\axxMavARlo}{9.7\xspace}
\newcommand{\axxMavARhi}{101\xspace}
\newcommand{\axxMavCadTok}{86\xspace}
\newcommand{\axxMoeARstepLo}{1.55\xspace}
\newcommand{\axxMoeARstepHi}{1.81\xspace}
 \newtheorem{applemma}{Lemma}[section]
\newtheorem{appprop}[applemma]{Proposition}
\clearpage

\section{The Controller in Detail}
\label{app:algorithm}

This section gives the detail behind the controller of
Section~\ref{sec:controller}. After fixing notation, we describe the helpers of
Algorithm~\ref{alg:regulator} (Appendix~\ref{app:helpers}) and the pace, with an
optional price on slack that adapts it online (Appendix~\ref{app:pace}). We
then give the proofs behind the delay cap (Appendix~\ref{app:proofs}), the
utility functions (Appendix~\ref{app:utilities}), a worked example
(Appendix~\ref{app:example}) and serving with several decode instances
(Appendix~\ref{app:multi}).

\paragraph{Notation.}
We write $\mathcal{G}$ for \system's registered depths and $J$ for the largest.
In our runs $\mathcal{G}=\{1,3,7\}$, and each depth has its own runtime state
and CUDA graphs in SGLang (Appendix~\ref{app:impl}). A verification budget
(Section~\ref{sec:decide}) pairs a depth $\ell_{\max}$ in $\mathcal{G}$ with a
verification batch size $K$, where $B\le K\le B(1+\ell_{\max})$. We write
$\bar s_j$ for the shared acceptance curve's survival at the $j$-th draft token
(Section~\ref{sec:utility}). It comes from the upper concave hull of the
curve's expected acceptance lengths, the smallest concave function that lies on
or above them, so $\bar s_j$ never increases with $j$. The curve both ranks
draft tokens and scores plans.

\subsection{Helpers of Algorithm~\ref*{alg:regulator}}
\label{app:helpers}

With this notation, we describe each helper of Algorithm~\ref{alg:regulator} and
then the cost of the search.

\paragraph{\algvar{CandidateK}.}
This helper lists the values of $K$ worth trying at depth $\ell_{\max}$, the
candidate budgets of Section~\ref{sec:utility}. It first smooths out dips that
lie within the profile's noise. It then forms the lower envelope of the step
latency from the right, which for each $K$ is the lowest profiled latency at
$K$ or at any larger $K$ up to the full draft,
$\underline{L}(K)=\min_{K\le K'\le B(1+\ell_{\max})}L(B,\ell_{\max},K')$.
\algvar{CandidateK} returns the right end, the largest $K$, of each flat stretch
of $\underline{L}$. The full draft at that depth, $K=B(1+\ell_{\max})$, always
ends the last stretch. The right end of a flat stretch is at least as good as
every other $K$ in the stretch. Its step runs no longer, so an allocation that
gains draft tokens until it reaches the right end stays within $\tau$.
Verifying more draft tokens never lowers any request's expected acceptance
length, and every utility is nondecreasing in expected decoding speed
(Appendix~\ref{app:utilities}), so the added draft tokens never lower the
allocation's score. Under CUDA graphs the engine verifies only at token tiers,
$b(1+\ell_{\max})$ tokens for each batch size $b$ at which SGLang has captured a
graph (Appendix~\ref{app:impl}), so \algvar{CandidateK} takes the right ends of
flat stretches among those values of $K$ and the full draft. When SGLang has
captured no graph at the step's batch size, the full draft is padded up to the
next larger tier, as SGLang itself does.

\paragraph{\algvar{Rank}.}
This helper orders the draft tokens $(r,j)$, where $(r,j)$ is request $r$'s
$j$-th draft token and $j\le\ell_{\max}$. The floor, which holds the first draft
token of every request, capped or best effort, comes first. It starts with the
first draft token of the critical request and then the first draft tokens of
the other capped requests whose slack is below the arrival allowance,
$R_r<\beta$. The remaining first draft tokens, and after them the deeper draft
tokens, follow in decreasing order of weight times key. The key is the shared
curve's survival $\bar s_j$. The weight is one under the throughput utility,
$w_r$ with priority weights, and $w_r d_r$ under a utility clipped at a
per-token deadline $d_r$ (Appendix~\ref{app:utilities}). Ties go to the request
with less slack, then to the smaller $j$. Under the throughput utility, every
request's $j$-th draft token has the same key, so the tie rule orders the
requests. Because the key never increases with $j$, a fill in rank order gives
each request a prefix of its draft, its first $\ell_r$ draft tokens, and
verification accepts draft tokens only as such a prefix.

The floor protects requests to which the utility would give no draft token. To
see why such a request needs it, assume that every step runs at exactly its
profiled latency. A request with speculation length zero generates one token, so
it loses slack in every step whose relative step latency $\theta$ exceeds
$1+\varepsilon$. If the same request instead verifies its first draft token in
every speculative step, it generates at least $1+s_{r,1}$ tokens in expectation
in each such step. Its expected slack change per step is then at least
$[(1+\varepsilon)(1+s_{r,1})-\theta]\,L_{\mathrm{AR}}(B)$, so it stops losing
slack in expectation once $\theta\le(1+\varepsilon)(1+s_{r,1})$. A floor for the
critical request alone, or for the capped requests whose slack is below $\beta$,
would act only after a request had lost slack. Such a floor could also leave a
best-effort request, which has no cap and so never becomes critical, without a
draft token.

A budget \emph{covers} a request when it gives the request at least one draft
token. A budget with $K-B<B$ has fewer draft tokens than requests, so it cannot
cover every request: the fill takes the floor's first $K-B$ draft tokens and
leaves some request without one. The floor's all-or-none rule allows such a
budget only when no speculative budget with $K-B\ge B$ has a profiled latency
within $\tau$. Under priority weights the floor keeps its order but not this
rule, so a budget may cover only the higher-weight requests. The floor never
removes the AR step, so the check against $\tau$ and the proofs of
Appendix~\ref{app:proofs} are unchanged.

\paragraph{\algvar{Fill}.}
This helper places $K-B$ draft tokens in rank order. Under the throughput and
priority utilities every draft token has positive expected benefit, and
\algvar{Fill} simply takes the first $K-B$. Under a utility clipped at a
deadline, a request's draft tokens add nothing once its expected decoding
speed, computed from the shared curve at the budget's step latency, reaches
$1/d_r$. \algvar{Fill} receives that step latency for this check and skips
such draft tokens, except those of the floor. If the draft tokens with positive
expected benefit run out before $K$, \algvar{Fill} adds the skipped ones, still
in rank order, until the allocation reaches exactly $K$ verified tokens. The
fill always reaches $K$, because every request drafts $\ell_{\max}$ tokens,
$B\ell_{\max}$ in all, and $K\le B(1+\ell_{\max})$. Filling to exactly $K$
matters because the profile can dip, with a larger $K$ profiled as faster than
a smaller one, so a fill that stopped short of $K$ could run longer than the
latency checked against $\tau$.

\paragraph{Plans and scores.}
Each filled budget becomes a \algvar{Plan}, and the AR step is the \algvar{Plan}
with depth zero and no draft tokens. When \algvar{utility.better} compares two
plans by $W$, each request's expected decoding speed $p_r$ uses the shared
curve's survival $\bar s_j$. With the price on slack (Appendix~\ref{app:pace}),
the score also subtracts the price of the slack the plan spends.

Once a plan is chosen, the step drafts to the planned depth even if every
request's speculation length is smaller, because a smaller depth is a different
verification budget. The runtime times each step over the same span as the
profile: the drafter passes, verification, the catch-up pass and the host's
decision (Appendix~\ref{app:profiling}). This is the measured latency that
\algvar{Track} charges to slack. When every request in the batch is best
effort, $\tau$ is unbounded (Section~\ref{sec:bound}), so every candidate budget
is within it, and \algvar{Rank}'s floor has no critical request to put first but
still covers every request.

\paragraph{Cost of the search.}
Under the throughput and priority utilities the ranking does not depend on the
step latency, so \system sorts the $BJ$ draft tokens of the largest depth only
once per step. With that sort and, at each depth, one running sum of survival
over the draft tokens in rank order, the search costs
$O(BJ\log(BJ)+|\mathcal{G}|\,BJ)$ operations. Under a utility clipped at a
deadline, or under the deadline utility, which counts only whether a request's
expected decoding speed reaches $1/d_r$ (Appendix~\ref{app:utilities}), the
fill instead depends on the step latency, so the search costs
$O(|\mathcal{G}|\,|\mathcal{K}|\,BJ)$, with $\mathcal{K}$ the candidate values
of $K$. The search runs on the host in every step, AR steps included, so every
profiled step latency, $L_{\mathrm{AR}}(B)$ among them, includes its time. In
the main configuration, the host's decision takes 0.4~ms at the median and
1.2~ms at the 99th percentile. These are 1.2\% and 3.6\% of an AR step with a
full batch of 112 requests, which takes 32.9~ms (Appendix~\ref{app:overhead}).

\subsection{The pace and the price on slack}
\label{app:pace}

The helpers above choose the best plan within $\tau$, and the pace $\rho$ enters
$\tau$ itself. By default the pace is fixed (Section~\ref{sec:bound}). With
$\rho=1$, one step can spend all of the critical request's slack. If that
request then generates one token, the next $\tau$ is at most
$(1+\varepsilon)\,L_{\mathrm{AR}}(B)$, so only budgets with relative step
latency $\theta\le1+\varepsilon$ are within it. Section~\ref{sec:bound} gives
how long a budget with larger $\theta$ then stays out of reach.

\paragraph{Adapting the pace with a price on slack.}
The pace can also adapt online, through a \emph{price on slack} $\mu\ge0$, a
penalty on each plan's score for the slack the plan spends. The price works with
any fixed $\rho$, and with $\rho=1$ it alone sets how fast steps spend slack.
Unlike the pace, it enters \algvar{utility.better}, which then scores each plan
within $\tau$ by
\[
  W-\mu\,W_{\mathrm{AR}}\,x,
  \qquad
  x=\frac{\bigl(L-(1+\varepsilon)\,L_{\mathrm{AR}}(B)\bigr)^{+}}{L+\delta}.
\]
Here $x$ is the largest share of the step's time that a capped request can lose
from its slack, with the step taken at its profiled latency. A request loses
this much when it generates only one token. The factor $W_{\mathrm{AR}}$, the AR
step's score, makes $\mu$ free of the units of $W$. The price needs a
single-number score with $W_{\mathrm{AR}}>0$, as under the throughput, priority
and clipped utilities. Under the sum of logarithms, $W=\sum_r\log u_r$, the AR
step's score can be negative, and the deadline utility ranks plans in two
stages, first by the weighted count of requests that keep up with their
deadlines and then by weighted expected decoding speed
(Appendix~\ref{app:utilities}). Neither the sum of logarithms nor the deadline
utility therefore uses the price.

The price starts at zero. After each step, let $R_{\mathrm{crit}}$ be the slack
now held by the request that was critical before the step. With a target slack
$\bar R>0$, an update rate $\eta>0$ and a ceiling $\mu_{\max}$, the price moves by
\[
  \mu\leftarrow\operatorname{clip}\!\bigl(\mu+\eta\,(\bar R-R_{\mathrm{crit}})/\bar R,\;0,\;\mu_{\max}\bigr),
\]
where $\operatorname{clip}(v,0,\mu_{\max})$ limits $v$ to $[0,\mu_{\max}]$. The
price rises while the critical request holds less slack than the target $\bar R$
and falls while it holds more. This rule is a dual update for the constraint
that the critical request keep at least $\bar R$ of slack on average. A high
price favors short steps, as a small $\rho$ does, and with $\mu=0$, \system
spends slack greedily within $\tau$. The update is skipped when no request is
capped, and when the critical request leaves during the step, since its slack
after the step is then undefined.

With the price, the right end of each flat stretch that \algvar{CandidateK}
returns still scores at least as high as every other $K$ in the stretch: it runs
no longer than any plan inside the stretch, and the share $x$ never falls as $L$
rises, so the price takes no more from its score. The price changes only which
plan within $\tau$ scores highest, never $\tau$, so the results proved next
(Appendix~\ref{app:proofs}) hold for every $\mu$.

\subsection{Proofs and properties}
\label{app:proofs}

This subsection proves the bound of Section~\ref{sec:bound} on how far a capped
request can exceed its delay cap, gives further properties of the controller
and closes by extending the bound to overlap scheduling, which our evaluation
uses. The proofs follow slack through \algvar{Track}'s update
(Algorithm~\ref{alg:regulator}, Equation~\eqref{eq:account}).
Lemma~\ref{lem:pace} bounds what one step within $\tau$ leaves of a capped
request's slack, and Proposition~\ref{prop:cap} carries this bound from step to
step on the \emph{measured clock}, that is, with every step counted at its
measured latency.

\begin{applemma}[Pace]
\label{lem:pace}
Consider a step whose profiled latency $L$ is within $\tau$, and let $o$ be its
overshoot. After the step, every capped request $r$ has slack
$R_r'\ge(1-\rho)\max(R_r,0)-o\ge-o$.
\end{applemma}

\begin{proof}
The step generates $A_r\ge1$ tokens for every capped request $r$, and the step's
measured latency is at most $\tau$ plus its overshoot $o$, since the step's
profiled latency is within $\tau$. By Equation~\eqref{eq:account}, request
$r$'s slack therefore becomes
\[
  R_r'=R_r+(1+\varepsilon)A_rL_{\mathrm{AR}}(B)-L^{\mathrm{meas}}
  \;\ge\;R_r+(1+\varepsilon)L_{\mathrm{AR}}(B)-\tau-o .
\]
If no capped request's slack is negative before the step, Equation~\eqref{eq:allowed} gives
$\tau=(1+\varepsilon)L_{\mathrm{AR}}(B)+\rho\min_qR_q$, and
$R_r'\ge R_r-\rho\min_qR_q-o\ge(1-\rho)\,R_r-o$. Otherwise
$\tau=(1+\varepsilon)L_{\mathrm{AR}}(B)+\min_qR_q$, and
$R_r'\ge R_r-\min_qR_q-o\ge-o$.
\end{proof}

\begin{appprop}[The cap on the measured clock]
\label{prop:cap}
Suppose that no step's overshoot exceeds $\varepsilon\,L_{\mathrm{AR}}(B)$ at
the batch size $B$ of the step after it. Then after every step, every capped
request's slack is at least minus that step's overshoot, and its measured
decoding time exceeds its cap $(1+\varepsilon)\,T^{\mathrm{AR}}_r+\beta$ by at
most the overshoot of the last step it ran. This holds whatever the
verification outcomes and arrivals, for any acceptance curve and any price on slack.
\end{appprop}

\begin{proof}
We argue by induction over steps. Suppose that before a step of batch size $B$ every
capped request has slack at least $-o'$, where $o'$ is the previous step's
overshoot, or zero before the first step. This also holds for a request
that joined the batch since the previous step, because \algvar{Admit} sets its
slack to $R_r=\beta\ge0$. The proposition's condition, applied to the previous
step, gives $o'\le\varepsilon\,L_{\mathrm{AR}}(B)$, so the least slack is at
least $-\varepsilon\,L_{\mathrm{AR}}(B)$, and Equation~\eqref{eq:allowed} then
gives $\tau\ge L_{\mathrm{AR}}(B)$. The AR step is then within $\tau$, and so
is every step \system runs, since \system runs either the AR step or a plan
within $\tau$.
Lemma~\ref{lem:pace} therefore gives slack at least $-o$ after the step, with $o$ its
overshoot, which completes the induction. For the second claim, the definitions of
Section~\ref{sec:bound} give a request's measured decoding time as
$T_r=T^{\mathrm{AR}}_r+H_r=(1+\varepsilon)\,T^{\mathrm{AR}}_r+\beta-R_r$.
This time exceeds the cap by $-R_r$, which
the first claim bounds by the overshoot of the last step the request ran. The
argument uses only realized acceptance lengths, the measured latencies of the
steps that ran, the profiled latencies checked against $\tau$, the profiled AR
latency that credits each generated token, and
the batch sizes that ran. It uses no estimate of
acceptance.
\end{proof}

Without the condition of Proposition~\ref{prop:cap}, the least slack can fall
below $-\varepsilon\,L_{\mathrm{AR}}(B)$, and then $\tau<L_{\mathrm{AR}}(B)$, so
not even the AR step is within $\tau$. A plan within $\tau$ still obeys
Lemma~\ref{lem:pace}. When \system chooses no plan within $\tau$, it runs the AR
step anyway, because Algorithm~\ref{alg:regulator} starts from it. This forced
AR step generates at least one token for every request and runs at most its
overshoot $o$ past its profiled latency $L_{\mathrm{AR}}(B)$, so it changes
every capped request's slack by at least $\varepsilon\,L_{\mathrm{AR}}(B)-o$.
Let $D$ be the largest amount by which any capped request's slack falls below
zero after a step, and $D'$ the same before it. The two cases, a plan within
the allowed step latency and a forced AR step, give
$D\le o+\max\bigl(0,\,D'-\varepsilon\,L_{\mathrm{AR}}(B)\bigr)$ after every
step. Each forced AR step thus repays $\varepsilon\,L_{\mathrm{AR}}(B)$ of
negative slack and adds its own overshoot. With $\varepsilon=0$ and $\beta=0$,
a request's delay is therefore at most the summed overshoot of the steps it
ran.

In the main configuration, the threshold $\varepsilon\,L_{\mathrm{AR}}(B)$ that
the condition of Proposition~\ref{prop:cap} sets for each step's overshoot is
largest at a full batch of 112 requests, where it is 8.2~ms for
$\varepsilon=0.25$ and 3.3~ms for $\varepsilon=0.1$
(Appendix~\ref{app:ablations}). The largest overshoots, about \axOverMax~ms,
come from \emph{host stalls}, pauses on the CPU host that delay a step past its
profiled latency (Appendix~\ref{app:profile-accuracy}). They break the
condition on \axOverShare of \system's steps at $\varepsilon=0.25$ on the
600~s trace of Section~\ref{sec:eval-loads}. At $\varepsilon=0$, where an AR
step earns no slack, a GPU that runs slower than its profile drains the
requests' slack for good (Appendix~\ref{app:slo}).

\begin{appprop}[Exactness of the fill]
\label{prop:fill}
Fix a candidate budget, and with it the step latency $L$. Under the throughput
and priority utilities with the sum,
$W=\sum_r w_r\,a_r(\ell_r)/(L+\delta)$ with $w_r=1$ for throughput, the floor's
$f$ draft tokens and the $K-B-f$ other draft tokens of largest
$w_r\bar s_j$ maximize the score under the shared curve over every allocation of
the budget that contains the floor.
\end{appprop}

\begin{proof}
Each term of $W$ is concave in its speculation length, since the gain from
request $r$'s $j$-th draft token, \mbox{$w_r\bar s_j/(L+\delta)$}, does not increase with $j$. The
standard exchange argument for separable concave allocation then gives the
claim. When $K-B<B$, the same holds with the floor's first $K-B$ draft tokens
in place of the floor.
\end{proof}

Algorithm~\ref{alg:regulator}'s scan over draft depths and candidate values
of $K$ therefore maximizes the score $W$ over the AR step and every allocation
within $\tau$ that contains the floor, among the
candidate budgets that \algvar{CandidateK} returns. Where step latency grows
steadily with $K$, the scan is not exhaustive between profiled points, since no
profile measures every integer $K$. The fill is not exact under the other
utilities and objectives of Appendix~\ref{app:utilities}. With a utility
clipped at a deadline, the draft token that brings a request's expected
decoding speed up to its deadline counts at its full benefit, though the
clipped utility gains only part of it. The deadline utility's threshold makes a
draft token's value depend on the request's other draft tokens. The minimum
objective does not split into one term per request, and the gains of the sum of
logarithms are not proportional to survival.

\paragraph{How much speculation the cap allows.}
Ignoring overshoot, the cap limits how often a request whose draft tokens are
always rejected can run in a speculative step. Such a request generates one token
per step, so it gains $\varepsilon\,L_{\mathrm{AR}}$ of slack at each AR step
and loses $(\theta-1-\varepsilon)\,L_{\mathrm{AR}}$ at each speculative step of
relative step latency $\theta$, the step's profiled latency over
$L_{\mathrm{AR}}$. In the long run, at most a fraction
$\varepsilon/(\theta-1)$ of steps can then be speculative, plus the extra
speculative steps that the request's starting slack $\beta$ covers. For
example, $\varepsilon=0.05$ and $\theta=1.25$ let one step in five be
speculative. The pace does not change this fraction, only how the speculative
steps are spread out.

The cap resembles the constraint of conservative
bandits~\citep{wu2016conservative,kazerouni2017conservative}, which keeps a
learner's cumulative reward above a fraction of what a known safe action would
earn. Here the safe action is the AR step, and each request has its own cap.
In those bandits the constraint holds with high probability, while the cap
holds on every step up to one step's overshoot under the condition of
Proposition~\ref{prop:cap}, or two steps' overshoot under overlap
scheduling and the condition of Proposition~\ref{prop:overlap}.

\paragraph{How speculation contracts.}
As slack shrinks, \system lowers the draft depth or $K$, whichever costs the
utility least (Section~\ref{sec:works}). Lowering the draft depth removes
drafting latency for every request and gives up only the acceptance of the
draft tokens beyond the new depth. Lowering $K$ removes verification latency:
almost none inside a flat stretch, but a latency cliff's whole height when $K$
drops back across the cliff. The floor decides what goes last. Of the budgets
that cover every request, the shortest one at \system's smallest draft depth
(depth one in our runs) is the last to go. Once its profiled latency exceeds
$\tau$, budgets with fewer draft tokens than requests, $K-B<B$, become
admissible (\algvar{Rank}, Appendix~\ref{app:helpers}), and their draft tokens
go first to the critical request.

\paragraph{The warm-drafter premium.}
The cap bounds a request's delay against profiled AR steps
at the batch sizes the request saw, not against AR decoding. The AR step still
runs the catch-up pass, which an EAGLE-3 drafter needs even after an AR step,
because it reads the target model's hidden states. The AR step's latency
$L_{\mathrm{AR}}(B)$ therefore exceeds the latency $L_{\mathrm{off}}(B)$ of AR
decoding with the drafter off. We call
$\omega=L_{\mathrm{AR}}/L_{\mathrm{off}}-1$ the \emph{warm-drafter premium}. It
is the same for every request, so it is the cost of keeping speculation
available, not part of the speculation externality. Against AR decoding, a
delay tolerance $\varepsilon$ becomes $\varepsilon+\omega+\varepsilon\omega$,
because each AR step lasts at most $1+\omega$ steps of AR decoding at the same
batch size, with $\omega$ taken at its largest over the batch sizes that ran.
In the main configuration, $1+\omega=\axMainPremium$ at a batch of 112
requests, so at $\varepsilon=0.25$ the cap allows a slowdown of up to 1.43
against AR decoding, not counting the arrival allowance $\beta$
(Section~\ref{sec:eval-setup}).

\paragraph{The output distribution.}
Rejection sampling generates tokens with the target model's distribution for any
speculation length chosen without inspecting the step's draft tokens. \system
chooses every speculation length before drafting, from slack, the latency profile, the
utility and the shared acceptance curve, none of which depends on the current
step's draft tokens. \system's choices therefore leave the output distribution
unchanged. Under greedy decoding, each generated token is the target model's
greedy choice in that step's verification pass. Kernels can round differently
for different verification batch shapes, so this is a statement about
distributions, not a claim that two runs give bit-identical outputs. With
deterministic inference on, an earlier eager implementation of \system's
packed verification (Appendix~\ref{app:impl}), without CUDA graphs or overlap
scheduling, gave identical outputs in all 656 comparisons.

\paragraph{Overlap scheduling.}
Proposition~\ref{prop:cap} assumes that the engine reads each step before it
plans the next. Under overlap scheduling (Appendix~\ref{app:impl}), the engine
instead launches step $t+1$ before it reads step $t$'s accepted tokens, so
\system plans each step without the outcome of the step before it. It plans
step $t+1$ from the slack after step $t-1$, charges step $t$ as one generated
token per request at its profiled latency, and credits step $t$'s accepted
tokens one step later.

\begin{appprop}[The cap under overlap scheduling]
\label{prop:overlap}
Suppose that the engine runs one step ahead: \system plans step $t+1$ while
step $t$ runs, and by then \algvar{Track} has applied every step before $t$.
Each request runs in every step from the step it joins until the engine reads
the step that generates its last token, so a request that finishes in step $t$
may also run step $t+1$. Every step generates at least one token for each request
in it that had not finished before it. Number the steps from one, and let $L_t$, $B_t$ and $o_t$ be the
profiled latency, batch size and overshoot of step $t$, with $o_t=0$ for
$t\le0$. Let $R^t_r$ be request $r$'s slack after step $t$, which is $\beta$
until $r$ runs. \system charges step $t$ as one generated token per request at
its profiled latency, so it plans step $t+1$ from the \emph{planning slack}
\[
  \hat R^{t+1}_r=
  \begin{cases}
    R^{t-1}_r+(1+\varepsilon)\,L_{\mathrm{AR}}(B_t)-L_t & \text{if $r$ runs in step $t$,}\\
    \beta & \text{if $r$ joins at step $t+1$,}
  \end{cases}
\]
and admits only budgets whose profiled latency is within $\hat\tau_{t+1}$, the
allowed step latency of Equation~\eqref{eq:allowed} for these planning slacks
at batch size $B_{t+1}$. Accepted tokens earn their credit one step later:
\algvar{Track} applies step $t$'s generated tokens and measured latency once
the engine reads them, so they enter $R^t_r$ and, through it, the plan of step
$t+2$. Suppose also that no step's overshoot exceeds
$\varepsilon\,L_{\mathrm{AR}}(B)$ at the batch size $B$ of the step two after
it, which is the condition of Proposition~\ref{prop:cap} shifted by one step.
Then after every step, every capped request in it that had not finished before
it has slack at least minus the summed overshoot of that step and the step
before it. A capped request's measured
decoding time, through the step that generates its last token, exceeds its cap
$(1+\varepsilon)\,T^{\mathrm{AR}}_r+\beta$ by at most the summed overshoot of
that step and the step before it. This holds whatever the verification
outcomes and arrivals, for any acceptance curve and any price on slack.
\end{appprop}

The proof follows that of Proposition~\ref{prop:cap}, with the slack from which
\system plans step $t+1$ in place of the slack after step $t$.

\begin{proof}
First, a request's slack after step $t$ falls short of its planning slack for
step $t+1$ by at most step $t$'s overshoot. Step $t$ generates $A_{r,t}\ge1$ tokens
for each request $r$ that runs in it and had not finished before it, and by the
definition of overshoot the step's measured latency $L^{\mathrm{meas}}_t$ is at
most $L_t+o_t$. Equation~\eqref{eq:account} and the definition of the
planning slack then give
\[
  R^t_r=R^{t-1}_r+(1+\varepsilon)\,A_{r,t}\,L_{\mathrm{AR}}(B_t)-L^{\mathrm{meas}}_t
  \;\ge\;\hat R^{t+1}_r-o_t .
\]
A request that joins at step $t+1$ has $R^t_r=\beta=\hat R^{t+1}_r$, so the
inequality holds for it too. Every request in step $t+1$ had not finished
before step $t$, since the engine read step $t-1$ before planning step $t+1$
and dropped every request that had finished by step $t-1$.
The inequality therefore holds for every request in step $t+1$.

The rest is an induction over steps. Suppose that before step $t+1$ every
capped request in it has $\hat R^{t+1}_r\ge-o_{t-1}$. This holds at the first
step, where every planning slack is $\beta\ge0$, and for a request that joins
later, because \algvar{Admit} sets its slack to $\beta\ge0$. The proposition's
condition, applied to step $t-1$, two steps before step $t+1$, gives
$o_{t-1}\le\varepsilon\,L_{\mathrm{AR}}(B_{t+1})$, so the least planning slack
is at least $-\varepsilon\,L_{\mathrm{AR}}(B_{t+1})$, and
Equation~\eqref{eq:allowed} then gives
$\hat\tau_{t+1}\ge L_{\mathrm{AR}}(B_{t+1})$. The AR step is then within
$\hat\tau_{t+1}$, and so is every step \system runs, since \system runs either
the AR step or a plan within $\hat\tau_{t+1}$:
$L_{t+1}\le\hat\tau_{t+1}$. For a capped request $r$ in step $t+1$, the
first inequality and $L_{t+1}\le\hat\tau_{t+1}$ give
\[
  \hat R^{t+2}_r=R^t_r+(1+\varepsilon)\,L_{\mathrm{AR}}(B_{t+1})-L_{t+1}
  \;\ge\;\hat R^{t+1}_r+(1+\varepsilon)\,L_{\mathrm{AR}}(B_{t+1})-\hat\tau_{t+1}-o_t .
\]
If no capped request in step $t+1$ has a negative planning slack, Equation~\eqref{eq:allowed}
gives $\hat\tau_{t+1}=(1+\varepsilon)\,L_{\mathrm{AR}}(B_{t+1})+\rho\min_q\hat R^{t+1}_q$,
and $\hat R^{t+2}_r\ge(1-\rho)\,\hat R^{t+1}_r-o_t\ge-o_t$. Otherwise
$\hat\tau_{t+1}=(1+\varepsilon)\,L_{\mathrm{AR}}(B_{t+1})+\min_q\hat R^{t+1}_q$,
and $\hat R^{t+2}_r\ge\hat R^{t+1}_r-\min_q\hat R^{t+1}_q-o_t\ge-o_t$. These
are the two cases in the proof of Lemma~\ref{lem:pace}, with planning slacks in
place of slacks and step $t+1$ charged at its profiled latency. The bound $o_t$
on how far $R^t_r$ falls short of $\hat R^{t+1}_r$ takes the place of the
step's overshoot.
A capped request in step $t+2$ either ran
step $t+1$, and then has $\hat R^{t+2}_r\ge-o_t$ by the two cases above, or
joins at step $t+2$ with planning slack $\beta\ge0$. This completes the
induction.

The first inequality, applied to step $t+1$, now gives
$R^{t+1}_r\ge\hat R^{t+2}_r-o_{t+1}\ge-(o_t+o_{t+1})$ for every capped request
$r$ in step $t+1$ that had not finished before it. A request that finished in
step $t$ generates nothing in step $t+1$, and the engine drops it before planning
step $t+2$, so its slack after step $t+1$ enters no plan. By the definitions of Section~\ref{sec:bound}, a request's
measured decoding time is
$T_r=(1+\varepsilon)\,T^{\mathrm{AR}}_r+\beta-R_r$, so after the step that
generates its last token, this time exceeds the cap by $-R_r$, which is at most
the summed overshoot of that step and the step before it. As in the proof of
Proposition~\ref{prop:cap}, the argument uses only realized acceptance lengths,
here those of the steps already read, with the measured and profiled latencies
and the batch sizes that ran. From step $t$, which is still running when \system plans step $t+1$, the
argument needs only the plan.
\end{proof}

The extra overshoot in this bound, compared with Proposition~\ref{prop:cap},
is the cost of planning each step before reading the previous one. When
\system plans step $t+1$, step $t$'s overshoot is not yet in the planning
slack, so step $t+1$ can spend slack that step $t$ already used. Step $t-1$'s
overshoot is in the planning slack, while step $t$'s tokens beyond the first
are not yet credited. For the AR step to stay within $\hat\tau_{t+1}$, the
$\varepsilon\,L_{\mathrm{AR}}(B_{t+1})$ of slack an AR step earns must then
cover step $t-1$'s overshoot. This is why the condition of
Proposition~\ref{prop:overlap} compares each overshoot with
$\varepsilon\,L_{\mathrm{AR}}(B)$ at the batch size of the step two after it.

When every step is read before the next is planned, \system plans each step
from the slack itself, and under the condition of Proposition~\ref{prop:cap}
the argument of that proposition gives one step's overshoot. Under the shifted
condition of Proposition~\ref{prop:overlap} alone, the bound of two steps'
overshoot still holds, and it holds too when the engine sometimes reads a
step before it plans the next. To show this, we keep defining the
planning slack by the formula of Proposition~\ref{prop:overlap} on every step,
and the induction hypothesis $\hat R^{t+1}_r\ge-o_{t-1}$ refers to that value
even when \system plans from the slack itself. Suppose step $t$ is read before
step $t+1$ is planned. Every capped request in step $t+1$ either ran step $t$
without finishing in it, with slack
$R^t_r\ge\hat R^{t+1}_r-o_t\ge-(o_{t-1}+o_t)$ by the
first inequality of the proof and the induction hypothesis, or joins at step
$t+1$ with slack $\beta\ge0$. Let $\tau_{t+1}$ be the allowed step latency of
Equation~\eqref{eq:allowed} for these slacks at batch size $B_{t+1}$. If step
$t+1$ is within $\tau_{t+1}$, the two cases in the proof of
Proposition~\ref{prop:overlap}, applied to these slacks, leave every planning
slack for step $t+2$,
$\hat R^{t+2}_r=R^t_r+(1+\varepsilon)\,L_{\mathrm{AR}}(B_{t+1})-L_{t+1}$, at
least zero. Otherwise step $t+1$ is the AR step, which
Algorithm~\ref{alg:regulator} runs when it chooses no plan within
$\tau_{t+1}$. Step $t+1$ can fall outside $\tau_{t+1}$ because $R^t_r$ already carries step $t$'s
overshoot, which the shifted condition bounds only at batch size $B_{t+2}$. The
AR step's profiled latency is $L_{\mathrm{AR}}(B_{t+1})$, so each planning
slack for step $t+2$ is $\hat R^{t+2}_r=R^t_r+\varepsilon\,L_{\mathrm{AR}}(B_{t+1})$. The
shifted condition, applied to step $t-1$, gives
$\varepsilon\,L_{\mathrm{AR}}(B_{t+1})\ge o_{t-1}$, so
$\hat R^{t+2}_r\ge-o_t$. Either way the induction continues.
 
\subsection{Utility functions}
\label{app:utilities}

The delay cap of Equation~\eqref{eq:harm} depends on neither the per-request
utility $u_r$ nor the batch objective $W$. Through the allowed step latency
$\tau$, the cap decides which plans are admissible, namely those whose profiled
latency is within $\tau$, and $W$ ranks the admissible ones. Following
performance-aware resource allocation~\citep{bhardwaj2023cilantro}, \system
also keeps what the operator values separate from the shared acceptance curve.
For a candidate plan, \system computes each request's expected decoding speed
$p_r=a_r(\ell_r)/\bigl(L(B,\ell_{\max},K)+\delta\bigr)$ from the curve's
survival, with the margin $\delta$ added to the step's profiled latency. The
operator decides what that speed is worth by choosing $u_r$, nondecreasing in
$p_r$, and $W$. This subsection describes these choices.

\paragraph{Throughput and priority weights.}
The throughput utility, $u_r=p_r$ with $W$ the sum, values every expected
generated token equally. Priority weights scale it, $u_r=w_rp_r$, so that the
draft tokens of a request with a larger weight rank higher. Within a candidate
budget, which fixes the step latency $L$, the expected benefit of request $r$'s
$j$-th draft token is $\bar s_j/(L+\delta)$
under the throughput utility and $w_r\bar s_j/(L+\delta)$ with priority
weights, where $\bar s_j$ is the shared curve's survival. Since $\bar s_j$
never increases with $j$, \algvar{Fill} is exact for both utilities given the
floor: no other allocation of the budget that contains the floor's draft tokens
scores higher under the shared curve (Proposition~\ref{prop:fill}).

\paragraph{Utilities clipped at a deadline.}
Both utilities keep rewarding a request as it speeds up. A request may instead
carry a per-token deadline $d_r$, the milliseconds it may take on average per
output token, as in deadline-aware speculative
scheduling~\citep{li2026wisp,li2025adaserve}. Such a
request \emph{keeps up} when its expected decoding speed reaches $1/d_r$ tokens
per millisecond. Following the target-clipped utilities of
\citet{bhardwaj2023cilantro}, its utility can rise with $p_r$ up to that
point and stay flat beyond, $u_r=w_r\min(p_rd_r,1)$. A draft token's expected
benefit is then $w_rd_r\bar s_j/(L+\delta)$ until the request keeps up, and
zero once it does. \algvar{Rank} therefore multiplies each draft
token's key $\bar s_j$ by $w_rd_r$, and \algvar{Fill} skips the request's draft
tokens, except those of the floor, once the request keeps up at the budget's
step latency.

\paragraph{The deadline utility.}
Where the clipped utility rises with expected decoding speed up to the
deadline, the deadline utility counts only whether a request keeps up. Each
request's utility is its weight $w_r$ when it keeps up, and zero otherwise:
\begin{equation}
  u_r \;=\; w_r\,\mathbf{1}\!\left[\,p_r \ge 1/d_r\,\right]
  \;=\; w_r\,\mathbf{1}\!\left[\,d_r\,a_r(\ell_r) \ge L(B,\ell_{\max},K)+\delta\,\right],
  \label{eq:keepup}
\end{equation}
with $W$ their sum. A request keeps up in a step only if it generates at least
$L(B,\ell_{\max},K)/d_r$ tokens, a condition of the same form as the break-even
condition of Section~\ref{sec:incidence}, with the deadline $d_r$ in place of
the AR step's latency. The threshold in Equation~\eqref{eq:keepup} makes a
draft token's value depend on the request's other draft tokens, so no fill in a
fixed order is exact for the deadline utility. \system instead fills each
budget in the order it uses for the clipped utility, and \algvar{utility.better}
ranks plans first by the weighted count of requests that keep up and, among
plans with equal counts, by weighted expected decoding speed.

\paragraph{Objectives.}
Each utility scores one request, and $W$ combines the scores across the batch. The \emph{sum}, $W=\sum_r u_r$, maximizes total utility and
favors requests that gain the most utility per verified draft token. The
\emph{minimum}, $W=\min_r u_r$, maximizes the utility of the worst-off request.
The \emph{sum of logarithms}, $W=\sum_r\log u_r$, lies between the two: raising
any request's utility by the same fraction adds the same amount to $W$. The
fill is exact only under the sum (Proposition~\ref{prop:fill}), but
\algvar{utility.better} scores each candidate budget by $W$ itself under every
objective.

\paragraph{Relation to other policies.}
The throughput utility with the sum gives throughput-maximizing allocation, the
objective of the allocation rules of Section~\ref{sec:related} that rank draft tokens
by the drafter's confidence. \system instead ranks them by the shared curve's
survival, which is the same for every request, so its fill under the throughput
utility is breadth first: every request's first draft token, then every
request's second, and so on. The fill departs from breadth first only where
priority weights or deadlines rank some requests above others. Full-draft speculation
runs with no delay cap and fixes its plan: every request verifies its whole
draft at the largest draft depth \system can choose, so that
$K=B(1+\ell_{\max})$. A fixed limit on verified tokens per step, such as 320 in
SGL-SD-C320 (Section~\ref{sec:eval-setup}), fixes $K$ instead of
choosing a budget in each step.

\begin{table}[!ht]
\centering
\footnotesize
\caption{Allocations chosen by different utilities on an illustrative batch.
Three requests, H, M and Lo, share a 33~ms per-token deadline. Drafting time is taken as
negligible, so a step of the three requests that verifies $K$ tokens takes
$L(3,K)=40+2(K-3)$~ms at any draft depth. The AR step, which verifies
three tokens, takes $L(3,3)=40$~ms. The margin is $\delta=0$. Expected
generated tokens per step, $a_r(\ell)$, at
speculation lengths 0 to 7 are $(1,1.9,2.7,3.4,4.0,4.5,4.9,5.2)$ for H,
$(1,1.8,2.3,2.6,2.75,2.8,2.825,2.85)$ for M and
$(1,1.3,1.45,1.52,1.55,1.57,1.58,1.59)$ for Lo. The column tokens/ms gives the batch's
expected generated tokens per millisecond of step latency, and the column on
deadline counts the requests whose expected decoding speed meets the deadline. The ratio $a_r(\ell_r)/\theta$,
with $\theta=L(3,K)/L(3,3)$ the relative step latency, is a request's decoding speed relative to AR
steps. A value below one means the request decodes more slowly than under
AR steps. The row within $\tau$ limits the step to the allowed step latency
$\tau$. In that row, Lo
is the critical request, with 6~ms of slack, and $\varepsilon=0.1$ and $\rho=1$, so
$\tau=50$~ms, that is, $1.1\times40$~ms plus 6~ms. The row deadline indicator
uses the deadline utility of Equation~\eqref{eq:keepup}.}
\label{tab:utilities}
{\setlength{\tabcolsep}{3.5pt}
\begin{tabular}{@{}lcccccccc@{}}
\toprule
utility, objective & $(\ell_{\mathrm{H}},\ell_{\mathrm{M}},\ell_{\mathrm{Lo}})$ & $K$ & $L$ (ms) & tokens/ms & on deadline & $a_{\mathrm{H}}/\theta$ & $a_{\mathrm{M}}/\theta$ & $a_{\mathrm{Lo}}/\theta$ \\
\midrule
Throughput, sum & $(7,3,1)$ & 14 & 62 & 0.1468 & 2 & 3.35 & 1.68 & 0.84 \\
Throughput, sum, within $\tau$ & $(3,1,1)$ & 8 & 50 & 0.1300 & 2 & 2.72 & 1.44 & 1.04 \\
Priority, $w_{\mathrm{Lo}}=4$, sum & $(5,2,2)$ & 12 & 58 & 0.1422 & 2 & 3.10 & 1.59 & 1.00 \\
Clipped at deadline, sum & $(1,1,3)$ & 8 & 50 & 0.1044 & 3 & 1.52 & 1.44 & 1.22 \\
Deadline indicator, sum & $(1,1,3)$ & 8 & 50 & 0.1044 & 3 & 1.52 & 1.44 & 1.22 \\
Clipped at deadline, minimum & $(1,1,3)$ & 8 & 50 & 0.1044 & 3 & 1.52 & 1.44 & 1.22 \\
Full draft, no regulation & $(7,7,7)$ & 24 & 82 & 0.1176 & 2 & 2.54 & 1.39 & 0.78 \\
\bottomrule
\end{tabular}}
\end{table}

\paragraph{An illustrative comparison.}
Table~\ref{tab:utilities} compares the utilities on one batch of three
requests, H, M and Lo, whose survival is taken as known rather than read from
the shared curve. When each request verifies all seven of its draft tokens, H
is expected to generate 5.2 tokens per step, M 2.85 and Lo 1.59. Every row but
the full draft is the exact optimum of its utility and objective. The row
within $\tau$ takes this optimum over the allocations within $\tau$ that give
every request its first draft token, and the other rows take it over all $8^3$
allocations, which give each of the three requests a speculation length from 0
to 7.

The full draft, in the last row, shows the speculation externality: H decodes
at 2.54 times its speed under AR steps and Lo at 0.78 times.
Throughput-maximizing allocation, in the first row, gives H seven of the 11
draft tokens the step verifies and still leaves Lo 16\% slower than under AR
steps. In the row within $\tau$, the step verifies $K=8$ tokens, five of them draft tokens. The
floor gives every request its first draft token, and the remaining two go to
H, whose second and third draft tokens have the highest expected benefit. The
resulting allocation, $(3,1,1)$, lets Lo decode 4\% faster than under AR
steps, at 11\% less throughput than the first row. Even if Lo's draft token is
rejected, Lo generates one token, and its slack after the step is
$6+1.1\times40-50=0$~ms, so Lo stays within its cap.

Priority weights and deadlines favor Lo through the utility itself. A priority
weight of four on Lo, in the third row, moves verification to Lo until Lo is no
slower than under AR steps, at a cost of 3.1\% of throughput against the first
row. The clipped utility, under the sum or the minimum, and the deadline
utility of Equation~\eqref{eq:keepup} all choose $(1,1,3)$, which lets every
request meet the deadline, at a larger cost in throughput: 0.1044 expected
generated tokens per millisecond against 0.1468 in the first row.

An objective that rewards generated tokens directs verification away from
requests that generate few tokens per draft token verified, such as Lo.
Whatever the objective, the delay cap bounds what such requests lose, up to
timing overshoot: a capped request's measured decoding time exceeds its cap by
at most one step's overshoot, or two steps' overshoot under overlap
scheduling. The bound holds when no step overshoots its profiled latency by more
than $\varepsilon\,L_{\mathrm{AR}}(B)$ at the batch size of the next step
(Proposition~\ref{prop:cap}), or, under overlap scheduling, at the batch size
of the step two after it (Proposition~\ref{prop:overlap}). In the main
configuration (Section~\ref{sec:eval-setup}), $\varepsilon\,L_{\mathrm{AR}}(B)$ is largest at
the full batch of 112 requests, where it is 8.2~ms at $\varepsilon=0.25$ and
3.3~ms at $\varepsilon=0.1$ (Appendix~\ref{app:ablations}).

\subsection{A worked example}
\label{app:example}

\begin{table}[!ht]
\centering
\footnotesize
\caption{The worked example: the candidate plans of one step with two
requests, A and B. Each speculative plan is named by $K$, the number of tokens
it verifies. The columns give each plan's draft tokens verified ($K-2$),
speculation lengths, profiled latency, and expected generated tokens under the
survival stated in the text ($\delta=0$), in total and per millisecond. The last
two columns say whether the plan is within $\tau$ at pace $\rho=1$
($\tau=30$~ms) and $\rho=0.5$ ($\tau=26$~ms).}
\label{tab:example}
\begin{tabular}{@{}lccccccc@{}}
\toprule
& draft & $(\ell_A,\ell_B)$ & $L$ & expected & tokens & \multicolumn{2}{c}{within $\tau$} \\
\cmidrule(lr){7-8}
plan & tokens & & (ms) & tokens & per ms & $\rho=1$ & $\rho=0.5$ \\
\midrule
AR step & 0 & (0, 0) & 20 & 2.00 & 0.100 & yes & yes \\
$K=4$ & 2 & (1, 1) & 24 & 3.44 & 0.143 & yes & yes \\
$K=7$ & 5 & (3, 2) & 29 & 4.83 & 0.167 & yes & no \\
$K=8$ & 6 & (3, 3) & 33 & 4.98 & 0.151 & no & no \\
\bottomrule
\end{tabular}
 \end{table}

This example follows Algorithm~\ref{alg:regulator} through one step. Two requests, A and B, share the step
with $\varepsilon=0.1$. B is the critical request, with 8~ms of slack, and A
has 30~ms of slack. Besides the AR step, which takes $L_{\mathrm{AR}}(2)=20$~ms,
\system can choose one draft depth, three. At depth three the profile is flat
at 24~ms for $K$ from 2 to 4 verified tokens and at 29~ms for $K$ from 5 to 7.
The full draft, $K=8$, in which both requests verify all three draft tokens,
takes 33~ms. \algvar{CandidateK} keeps the right end of each flat stretch and
the full draft, so it returns $K=4$, 7 and 8.

Each candidate budget is filled in rank order. Under the shared curve, both
requests would have the same survival, and the fill would be breadth first. To
show how \algvar{Rank} orders requests whose survival differs, the example
instead takes survival as known, as Table~\ref{tab:utilities} does. A's
survival at its first, second and third draft tokens is 0.92, 0.72 and 0.43,
and B's is 0.52, 0.24 and 0.15. \algvar{Rank} puts the floor first: B's first
draft token, because B is critical, then A's first. A's second and third draft
tokens follow, ahead of B's second and third, because their survival is
higher.

Table~\ref{tab:example} scores the AR step and each candidate budget filled in
this order, and its last two columns say which of them are within $\tau$ at
each pace. At $\rho=1$, $\tau=1.1\times20+8=30$~ms, so the budgets with $K=4$
and $K=7$, at 24 and 29~ms, are within $\tau$. The throughput utility picks
$K=7$, which has the most expected generated tokens per millisecond (0.167). If
B's first draft token is then rejected, B generates one token, and its slack after
the step is $8+1.1\times20-29=1$~ms, so B is still within its cap. At
$\rho=0.5$, $\tau=26$~ms, which is $1.1\times20$~ms plus half of B's 8~ms of
slack. Only the budget with $K=4$, at 24~ms, is then within $\tau$, and B keeps
at least $8+1.1\times20-24=6$~ms of slack whether or not its draft token is
accepted. These 6~ms exceed the lower bound of 4~ms that Lemma~\ref{lem:pace} gives,
$(1-\rho)$ times B's 8~ms of slack. Without the floor, both draft
tokens that the $K=4$ budget verifies would go to A, whose first two draft
tokens (survival 0.92 and 0.72) outrank B's first (0.52), and B would verify no
draft token.

\subsection{Several instances}
\label{app:multi}

A deployment may run several decode instances. A request's KV cache and
drafter state live on one of them, and every step of the request runs there
(Section~\ref{sec:works}). \system therefore runs one controller per instance,
on that instance's own latency profile, and no step spans instances. A router
that spreads requests across instances changes each instance's batch, and each
instance enforces the delay cap for the requests it serves. Under prefill-decode disaggregation, the controller runs on the decode
instance, whose steps it times. Under tensor parallelism, one instance spans
several GPUs and still runs one controller, as in the multi-GPU rows of
Tables~\ref{tab:generality} and~\ref{tab:moe-batch}. We do not evaluate
expert parallelism, which places a model's experts on different GPUs. Uneven
routing of tokens across those GPUs would show up in the latency profile,
which steers \system to the budgets that take the least time per generated
token, and in each step's measured latency, which \algvar{Track} subtracts
from every request's slack.

\section{The Latency Profile}
\label{app:profile}

The controller of Section~\ref{sec:controller} and
Appendix~\ref{app:algorithm} takes the latency profile as given. We describe
how we measure it (Appendix~\ref{app:profiling}), how closely it matches
measured step latency on the trace (Appendix~\ref{app:profile-accuracy}), and
how much context length, which the profile does not model, changes verification
latency and how it enters \system (Appendix~\ref{app:context}).

\subsection{Profiling}
\label{app:profiling}

\system reads step latency from the latency profile $L(B,\ell_{\max},K)$ of
Section~\ref{sec:runtime}, which we fit offline to SGLang step-latency
measurements with prompts of about 740 tokens and 64 output tokens. At each
profiled point, one combination of batch size, draft depth and $K$, we time
whole steps over the same span as the measured latency that \algvar{Track}
subtracts from each request's slack: the drafter passes, verification, the
catch-up pass and \system's per-step decision on the host.

In the main configuration, SGLang serves Qwen3-32B in BF16 with its EAGLE-3
drafter on one H200, with at most 112 requests per batch. The profile for this
configuration covers batches of \axGridBatches requests, draft depths 0, 1, 3
and 7, and $K$ at intervals of \axGridKstep up to $B(1+\ell_{\max})$, where
every request verifies its whole draft. Each point averages \axGridReps, and
measuring all \axGridPoints points takes \axGridMinutes on one H200. Between
profiled batch sizes, \system interpolates step latency linearly in $B$. From
these latencies, \algvar{CandidateK} lists the values of $K$ worth trying: it
smooths dips that lie within the profile's noise and then keeps the right end,
the largest $K$, of each flat stretch. Under CUDA graphs it reads the profile
only at the token tiers, $b(1+\ell_{\max})$ verified tokens for each batch size
$b$ at which SGLang has captured a CUDA graph (Appendix~\ref{app:helpers}).

\subsection{Accuracy of the profile}
\label{app:profile-accuracy}

\begin{table}[!ht]
\centering
\footnotesize
\caption{Profiled against measured step latency for each policy on the trace
of Section~\ref{sec:eval-loads}, the 600~s run with low, high, then moderate
load for 200~s each. The first four numeric columns give the mean absolute
percentage error (MAPE) of the profile in each phase of the trace and over the
whole trace. The next three give the median, 99th-percentile (p99) and largest
overshoot per step, a step's measured minus its profiled latency, or zero. The
last gives, at $\varepsilon=0.25$, the share of each policy's steps whose
overshoot exceeds $\varepsilon L_{\mathrm{AR}}(B)$ at the batch size $B$ of the
step after it. Such a step
breaks the condition of
Proposition~\ref{prop:cap}.}
\label{tab:profile-error}
\setlength{\tabcolsep}{4pt}
\begin{tabular}{@{}lcccccccc@{}}
\toprule
& \multicolumn{4}{c}{error of the profile (MAPE, \%)} & \multicolumn{3}{c}{overshoot per step (ms)} & steps over \\
\cmidrule(lr){2-5}\cmidrule(lr){6-8}
policy & low & high & moderate & all & median & p99 & max & $\varepsilon L_{\mathrm{AR}}(B)$ (\%) \\
\midrule
\system & 1.9 & 1.9 & 1.9 & 1.9 & 0.05 & 1.2 & 20.5 & 0.18 \\
SGL-SD & 1.9 & 1.9 & 1.9 & 1.9 & 0.05 & 2.1 & 20.5 & 0.18 \\
SGL-AR & 1.9 & 1.9 & 1.9 & 1.9 & 0.04 & 1.1 & 20.6 & 0.17 \\
\bottomrule
\end{tabular}
 \end{table}

\system checks each plan's profiled latency against $\tau$, but \algvar{Track}
subtracts each step's measured latency from every request's slack, so the
bounds of Propositions~\ref{prop:cap} and~\ref{prop:overlap} are guaranteed
only when no step overshoots its profiled latency by more than
$\varepsilon\,L_{\mathrm{AR}}(B)$ at the batch size $B$ of the step after it, or
two after it under overlap scheduling. Table~\ref{tab:profile-error} compares
the profile of Appendix~\ref{app:profiling} with the measured latency of every
step on the trace (Section~\ref{sec:eval-loads}). The profile's mean absolute
percentage error is \axMapeAll in every phase of the trace and under \system,
SGL-SD and SGL-AR.

These conditions concern every step's overshoot, not the average error. Under
its condition, Proposition~\ref{prop:cap} bounds how far a capped request's
measured decoding time can exceed its cap: by at most one step's overshoot. At
$\varepsilon=0.25$ the threshold $\varepsilon\,L_{\mathrm{AR}}(B)$ is at most
8.2~ms, its value at a full batch of 112 requests, where an AR step takes
\axLAR. Under \system, the median step
overshoots its profiled latency by \axOverMedian~ms and the p99 step by
\axOverPnnCad~ms. The largest overshoots, about \axOverMax~ms, come from host
stalls, pauses on the CPU host that delay a step past its profiled latency.
These stalls break the condition of Proposition~\ref{prop:cap} on \axOverShare
of \system's steps on the trace. The runs on the trace use overlap scheduling
(Section~\ref{sec:eval-setup}). The bound that applies to them is therefore that
of Proposition~\ref{prop:overlap}: two steps' overshoot instead of one. Its
condition tests each overshoot at the batch size of the step two after it
rather than the step after it, and it fails on the same \axOverShare of
\system's steps. The slack each request held absorbed the overshoot of every
step that broke these conditions: at $\varepsilon=0.25$, no request under
\system ended over its cap on the trace (Section~\ref{sec:eval-loads}).

\subsection{Context length}\label{app:context}
The profile $L(B,\ell_{\max},K)$ of Appendix~\ref{app:profiling}, tested in
Appendix~\ref{app:profile-accuracy}, has no context-length argument. It is
fitted to measurements with prompts of about 740 tokens and 64 output tokens,
and the evaluation's prompts average about 700 tokens
(Section~\ref{sec:eval-setup}). We measure how much context length changes
verification latency between 512 and 1,856 context tokens, explain how the cap
absorbs the latency that the profile misses, and describe what a context
argument in the profile would change.

\paragraph{Measured effect.} Between 512 and 1,856 context tokens, verification
latency changes by a few percent, and context length leaves the latency cliff
where it is. We timed the target model's verification pass alone in a batch of
32 requests, with every request holding 512, 1,024 or 1,856 context tokens, at
six values of $K$: from $K=32$, where each request verifies only its last
generated token, to $K=249$, where 31 of the 32 requests also verify seven draft
tokens each. These timings used an earlier eager implementation of the packed
verification of Appendix~\ref{app:impl}, which places the verified tokens of all
requests in one FlashAttention-3 launch. The timed runs used no CUDA graphs or
overlap scheduling and were in deterministic-inference mode. At each $K$,
verification latency differs across the three context lengths by 0.9 to 4.8\%.
Going from 512 to 1,856 context tokens per request adds 2.6~ms of verification
latency at $K=32$ and 2.7~ms at $K=249$. In deterministic-inference mode, the
latency cliff sits just past $K=128$ (Section~\ref{sec:runtime}), and at all
three context lengths it falls between $K=123$ and $K=130$. The latency cliff's
height, the verification latency it adds, is 27.4~ms at 512 context tokens and
30.0~ms at 1,856.

\paragraph{Profile error.} Because \algvar{Track} subtracts every step's
measured latency from each request's slack (Equation~\eqref{eq:account}),
latency that context adds beyond what the profile states appears as overshoot.
The cap tolerates overshoot: under the conditions of
Propositions~\ref{prop:cap} and~\ref{prop:overlap}, no capped request's measured
decoding time exceeds its cap by more than one step's overshoot, or two steps'
overshoot under overlap scheduling, which the evaluation uses
(Section~\ref{sec:eval-setup}). The conditions require that no step overshoot by
more than $\varepsilon\,L_{\mathrm{AR}}(B)$ at the batch size $B$ of the step
after it (Proposition~\ref{prop:cap}) or of the step two after it
(Proposition~\ref{prop:overlap}). At $\varepsilon=0.25$ this threshold is at
most 8.2~ms, its value at a full batch of 112 requests, where an AR step takes
\axLAR. Appendix~\ref{app:profile-accuracy} measures overshoot on the trace of
Section~\ref{sec:eval-loads}, and Appendix~\ref{app:bias} runs \system with a
profile off by up to 10\% in either direction.

\paragraph{Long contexts.} For long contexts, the profile can take a context
argument, $L(B,\ell_{\max},K,C)$, with $C$ the mean context length of the
batch's requests, and the AR step's latency then becomes
$L_{\mathrm{AR}}(B,C)=L(B,0,B,C)$. Context enters \system only through the
profile, which sets each plan's latency and the AR latency. \algvar{Track}
credits a request's slack with $1+\varepsilon$ times this AR latency for each
token the request generates. The context argument therefore changes no part of
the algorithm: Equations~\eqref{eq:account} to~\eqref{eq:allowed},
Algorithm~\ref{alg:regulator} and Propositions~\ref{prop:cap}
and~\ref{prop:overlap} keep their form, with $L_{\mathrm{AR}}(B,C)$ in place of
$L_{\mathrm{AR}}(B)$. Because AR steps lengthen with context, each token a
request generates in a batch with longer contexts adds more to the request's AR
time $T^{\mathrm{AR}}_r$. The request's cap $(1+\varepsilon)\,T^{\mathrm{AR}}_r+\beta$
and the allowed step latency $\tau$ therefore grow with context, with no change
to $\varepsilon$ or $\beta$.

\paragraph{Unequal contexts.} When contexts are long and unequal, a draft
token's verification cost depends on its request, because the token attends
over that request's context. \algvar{Fill}, which places $K-B$ draft tokens in
rank order (Appendix~\ref{app:helpers}), extends directly to these per-request
costs: the extension orders draft tokens by expected benefit per unit of their
request's verification cost, read from the profile at that request's context.
The bounds of Propositions~\ref{prop:cap} and~\ref{prop:overlap} need only that
each step's profiled latency be within the allowed step latency
(Lemma~\ref{lem:pace}), and \system still checks every plan against $\tau$
before drafting. We evaluate neither the context argument nor this extension of
\algvar{Fill}.
 
\section{Experimental Setup Details}
\label{app:evaluation}

This appendix adds to the setup of Section~\ref{sec:eval-setup} the details of
the model, the serving engine, the workload, the arrivals and the runs, the
configurations of the baselines and the choice of deadline in classed traffic.

\paragraph{Hardware and model.}
The H200 of Section~\ref{sec:eval-setup} serves Qwen3-32B (revision
\algvar{9216db57}) and its EAGLE-3 drafter
\algvar{AngelSlim/Qwen3-32B\_eagle3} (revision \algvar{74789e1a}). Qwen3-32B
has 64 layers and grouped-query attention with 8 KV heads of dimension 128. One
token's KV cache stores a key and a value for each KV head in each layer, so it
takes \axKVperTok in BF16. A full batch of 112 requests holds \axKVbatchTok
tokens of KV cache (\axKVbatchGB).

\paragraph{Serving engine.}
We use SGLang with the FlashAttention-3 attention backend, and CUDA graphs and
overlap scheduling for decoding. We turn off SGLang's radix cache and its
deterministic-inference mode, which runs batch-invariant matrix multiplication.
Speculative policies verify on SGLang's ragged target-verify path (compact
mode), on which each request verifies its own number of tokens and all $K$
verified tokens of a step run as one FlashAttention-3 launch. SGLang uses this
path for DSpark, and we extend it to EAGLE-3 chains (Appendix~\ref{app:impl}).

\paragraph{Workload.}
Table~\ref{tab:setup-lengths} gives the prompt and output lengths of each
dataset of the evaluation mix. Chat prompts keep the earlier turns of the
conversation, summarization prompts hold the article and a one-line
instruction, math prompts carry eight worked examples before the question, and
code prompts hold the instruction and the code to edit. A request takes its
acceptance from its dataset, which sets the mean acceptance length, in tokens
generated per step, and how widely it varies across the dataset's requests. At
draft depth seven, with all seven draft tokens verified, a request's mean
acceptance length averages 2.78 over the requests of the 600~s trace of
Section~\ref{sec:eval-loads} (Table~\ref{tab:acc-quality}), and in steady-load
runs at saturation it varies across requests with a coefficient of variation of
0.24 (Table~\ref{tab:spread}). Output length, by contrast, does not depend on the
dataset, and each request decodes exactly its drawn number of tokens.

\begin{table}[!ht]
\centering
\footnotesize
\caption{Prompt and output lengths per dataset, in tokens, at the median (p50)
and the 90th percentile (p90). Every dataset shares one output-length
distribution.}
\label{tab:setup-lengths}
\begin{tabular}{@{}lrrrr@{}}
\toprule
& \multicolumn{2}{c}{prompt} & \multicolumn{2}{c}{output} \\
\cmidrule(lr){2-3}\cmidrule(lr){4-5}
dataset & p50 & p90 & p50 & p90 \\
\midrule
ShareGPT (chat) & 640 & 1,780 & 84 & 181 \\
CNN/DailyMail (summarization) & 820 & 1,335 & 84 & 181 \\
GSM8K (math) & 832 & 867 & 84 & 181 \\
InstructCoder (code) & 150 & 324 & 84 & 181 \\
\midrule
All & 759 & 1,169 & 84 & 181 \\
\bottomrule
\end{tabular}
 \end{table}

\paragraph{Arrivals.}
A scaling factor sets the arrival rate of the pattern of
Section~\ref{sec:eval-setup}, and Table~\ref{tab:loads} gives the rates of each
load. The trace of Section~\ref{sec:eval-loads} changes the scaling factor at
200 and 400~s, which gives its three phases. The TPOT columns of
Table~\ref{tab:eval-full} come from steady-load runs at low load and at
near-capacity load, whose rates average $0.3\lambda$ and $0.9\lambda$.

\begin{table}[!ht]
\centering
\footnotesize
\caption{Arrival rates of each load during bursts and quiet periods and on
average, in multiples of $\lambda$ and in requests/s. The unit $\lambda$ is
\axLambda, the capacity of AR steps: the rate at which requests complete when a
full batch of 112 requests of mean output length decodes with AR steps.
Saturation (a steady-load run) and the high-load phase of the trace share one
row of rates.}
\label{tab:loads}
\begin{tabular}{@{}lcccc@{}}
\toprule
& burst / quiet & mean & burst / quiet & mean \\
load & (multiple of $\lambda$) & & (requests/s) & (requests/s) \\
\midrule
low load & 0.6 / 0.06 & 0.3 & 20.3 / 2.03 & 10.2 \\
near-capacity load & 1.8 / 0.18 & 0.9 & 60.9 / 6.09 & 30.5 \\
saturation and high load & 2 / 0.2 & 1 & 67.7 / 6.77 & 33.8 \\
moderate load & 1.2 / 0.12 & 0.6 & 40.6 / 4.06 & 20.3 \\
\bottomrule
\end{tabular}
 \end{table}

\paragraph{Runs and seeds.}
In runs with a slow class (Section~\ref{sec:eval-loads}), a request's class,
which its seed fixes, says whether it is in the slow class, and in classed
traffic, whether it is tight. A steady-load run takes arrivals for 100~s.
After its 10~s warm-up, it measures every step and every arriving request
and follows each measured request until it departs. The trace follows every
request until it departs.

\paragraph{Configurations.}
SGL-SD runs SGLang's EAGLE-3 chain with \algvar{speculative\_\allowbreak num\_\allowbreak steps}~3,
\algvar{speculative\_\allowbreak eagle\_\allowbreak topk}~1 and
\algvar{speculative\_\allowbreak num\_\allowbreak draft\_\allowbreak tokens}~4.
It drafts to depth three, and in a batch of $B$ requests each step verifies all
$4B$ tokens: each request's last generated token and its three draft tokens.
SGL-SD-D7 sets these three parameters to 7, 1 and 8, and each step verifies all
$8B$ tokens: each request's last generated token and its seven draft tokens.
SGL-SD-C$K_{\mathrm{cap}}$ generalizes SGL-SD-C320 to any limit
$K_{\mathrm{cap}}$. It drafts to depth seven but verifies at most
$\min(K_{\mathrm{cap}},8B)$ tokens per step, counting each request's last
generated token, and picks the draft tokens to verify in the same order, breadth
first. The nine limits we tried run from 144 to 448 verified tokens per step
(Table~\ref{tab:setup-caps}). Variants of \system appear in four places only:
with priority weights in Section~\ref{sec:eval-rules} and
Appendix~\ref{app:rules}, in the ablations of Section~\ref{sec:eval-ablation}
and Appendix~\ref{app:ablations}, in the study of token tiers and one-step-late
planning in Appendix~\ref{app:impl-cost}, and in three further studies: the
tolerance sweep (Appendix~\ref{app:slo}), the per-step plans on larger
mixture-of-experts (MoE) batches (Appendix~\ref{app:moe-batch}) and the study of
profile bias and the delay ledger (Appendix~\ref{app:bias}).

\begin{table}[!ht]
\centering
\footnotesize
\caption{Throughput of SGL-SD-C$K_{\mathrm{cap}}$ at saturation, in output
tokens per second, for each limit $K_{\mathrm{cap}}$ on verified tokens per
step, which the first row calls cap $K_{\mathrm{cap}}$.}
\label{tab:setup-caps}
\begin{tabular}{@{}lrrrrrrrrr@{}}
\toprule
cap $K_{\mathrm{cap}}$ & 144 & 160 & 176 & 192 & 224 & 256 & 320 & 384 & 448 \\
\midrule
tokens/s & 3,580 & 3,910 & 4,090 & 4,220 & 4,440 & 4,440 & 4,440 & 4,210 & 3,970 \\
\bottomrule
\end{tabular}
 \end{table}

\paragraph{Deadline.}
Besides the 20~ms deadline of Section~\ref{sec:eval-setup}, we score tight
requests against a deadline $d$ on TPOT measured from admission. We choose the
deadline $d=25$~ms from the baselines alone: of the four deadlines we score, 20,
25, 30 and 35~ms, it is the one at which the best speculative baseline beats
SGL-AR by the most. That baseline, SGL-SD-C320, meets it for 63.2\% of tight
requests and SGL-AR for 14.4\%, \axDeadlineGap apart
(Table~\ref{tab:eval-classed}). The deadline $d$ also lies between the step latency of AR decoding with one request,
\axLoffOne, and with 112 requests, \axLoff. With a full batch, SGL-AR generates
one token per request every \axLoff and so misses the deadline, while a
speculative policy that generates more than one token per request in a step can
meet it. The deadline therefore measures what speculation delivers under load.
By contrast, take a deadline of five times the step latency of AR decoding with
one request (\axFiveX), where five is the multiple Mooncake uses for its
time-between-tokens threshold~\citep{qin2025mooncake}. At least 99\% of tight
requests would meet this deadline under every policy at saturation, so it would
separate none of the policies. Table~\ref{tab:eval-rules}b scores tight requests
at the shortest of the four deadlines, 20~ms, which is also the deadline
AdaServe's rule runs with, and Table~\ref{tab:appx-rules-classed} gives all
four.

\section{Additional Experiments}
\label{app:experiments}

This appendix extends the evaluation of Section~\ref{sec:evaluation}, and every
policy in it runs as Appendix~\ref{app:evaluation} configures it.

\subsection{Full results}
\label{app:eval-main}

The full results behind Section~\ref{sec:eval-loads} follow: every policy in
each phase of the trace, the main comparison in steady-load runs, the slow class
and classed traffic.

\begin{table}[!ht]
\centering
\footnotesize
\caption{Every policy in each phase of the trace of
Section~\ref{sec:eval-loads}, the 600~s run with 200~s each of low, high and
moderate load, as means over ten seeds. Regressed is the regression rate, the
share of requests that regress. Regression-free throughput counts only the
tokens of requests that do not regress. The high-load columns of the first
panel give throughput, regression-free throughput, mean step latency, mean
queue length in requests and the regression rate. Step latency averages every
step of the phase, including those that run with a partly filled batch between
bursts. The second panel gives, under high load, the p99 and worst slowdown, and
the p99 TPOT, from admission, of the quarters of requests with the lowest and
the highest mean acceptance length at draft depth seven.}
\label{tab:trace-phases}
\setlength{\tabcolsep}{6pt}
\begin{tabular}{@{}lccccccc@{}}
\toprule
& low load & \multicolumn{5}{c}{high load} & moderate load \\
\cmidrule(lr){2-2}\cmidrule(lr){3-7}\cmidrule(lr){8-8}
& regressed & throughput & regression-free & step & queue & regressed & regressed \\
policy & (\%) & / SGL-AR & thr. / SGL-AR & (ms) & length & (\%) & (\%) \\
\midrule
SGL-AR & 0.0 & 1.00$\times$ & 1.00$\times$ & 24.9 & 215 & 0.0 & 0.0 \\
SGL-SD & 0.02 & 1.03$\times$ & 0.72$\times$ & 39.5 & 184 & 31.4 & 7.8 \\
SGL-SD-D7 & 2.9 & 0.63$\times$ & 0.03$\times$ & 103.3 & 919 & 94.4 & 93.2 \\
SGL-SD-C320 & 2.0 & 1.14$\times$ & 1.00$\times$ & 38.4 & 128 & 14.7 & 12.1 \\
\system & 0.02 & 1.30$\times$ & 1.29$\times$ & 27.9 & 66 & 0.53 & 0.08 \\
\bottomrule
\end{tabular}

\vspace{4pt}
\begin{tabular}{@{}lcccc@{}}
\toprule
& \multicolumn{4}{c}{high load} \\
\cmidrule(lr){2-5}
& p99 & worst & \multicolumn{2}{c}{p99 TPOT (ms)} \\
\cmidrule(lr){4-5}
policy & slowdown & slowdown & low acceptance & high acceptance \\
\midrule
SGL-AR & 1.00$\times$ & 1.00$\times$ & 29.1 & 29.1 \\
SGL-SD & 1.57$\times$ & 2.08$\times$ & 50.4 & 27.3 \\
SGL-SD-D7 & 2.75$\times$ & 3.61$\times$ & 87.9 & 45.0 \\
SGL-SD-C320 & 1.30$\times$ & 1.71$\times$ & 40.9 & 27.2 \\
\system & 0.96$\times$ & 1.21$\times$ & 29.8 & 22.3 \\
\bottomrule
\end{tabular}
 \end{table}

\paragraph{The trace.}
Table~\ref{tab:trace-phases} gives each policy's results in each phase of the
trace, and its slowdowns and tail latency under high load. Under low load, the
two baselines that draft to depth seven every step regress the most requests,
\axTrLightDsev under SGL-SD-D7 and \axTrLightCap under SGL-SD-C320, against
0.02\% under SGL-SD and under \system. Under moderate load, SGL-SD-D7 still
regresses \axTrModDsev of requests, against \axTrModCad under \system. Over the
whole trace, SGL-SD regresses 18.6\% of requests and \system 0.30\%. Across all
ten trace runs, \system cuts the slowdown of the single slowest request from
2.17 under SGL-SD to 1.25.

\paragraph{Main comparison.}
Table~\ref{tab:eval-full} gives the main comparison in steady-load runs, with
each result's 95\% interval over runs. Every share over the cap printed as 0 is
zero in every run.

\begin{table}[!ht]
\centering
\footnotesize
\caption{Main comparison in steady-load runs at $\varepsilon=0.25$, with 95\%
intervals over runs in brackets. The TPOT columns, measured from arrival, come
from runs at low load (10.2 requests/s on average) and near-capacity load (30.5
requests/s on average). The other columns come from runs at saturation (33.8
requests/s on average). The worst slowdown is each run's largest slowdown,
averaged over runs. Policies without a cap are judged against
the cap at $\varepsilon=0.25$.}
\label{tab:eval-full}
\setlength{\tabcolsep}{2.5pt}
\footnotesize
\begin{tabular}{@{}lcccccc@{}}
\toprule
 & throughput & \multicolumn{2}{c}{TPOT from arrival (ms)} & regressed & worst & over the \\ \cmidrule(lr){3-4}
policy & / SGL-AR & low load & near capacity & (\%) & slowdown & cap (\%) \\
\midrule
SGL-AR & 1.00$\times$ & 20.5\,{\scriptsize [20.1, 20.9]} & 88.5\,{\scriptsize [52.4, 124.6]} & 0 & 1.00$\times$ & 0 \\
SGL-SD & 1.03$\times$\,{\scriptsize [1.02, 1.03]} & 9.1\,{\scriptsize [9.0, 9.2]} & 71.8\,{\scriptsize [39.1, 104.5]} & 29.0\,{\scriptsize [23.4, 34.6]} & 1.96$\times$\,{\scriptsize [1.89, 2.02]} & 2.0 \\
SGL-SD-D7 & 0.63$\times$\,{\scriptsize [0.62, 0.63]} & 11.4\,{\scriptsize [10.9, 11.8]} & 345.5\,{\scriptsize [213.6, 477.3]} & 89.6\,{\scriptsize [83.3, 95.9]} & 3.38$\times$\,{\scriptsize [3.26, 3.51]} & 56.0 \\
SGL-SD-C320 & 1.14$\times$\,{\scriptsize [1.14, 1.15]} & 11.3\,{\scriptsize [10.9, 11.8]} & 52.9\,{\scriptsize [34.0, 71.9]} & 14.2\,{\scriptsize [12.9, 15.5]} & 1.65$\times$\,{\scriptsize [1.58, 1.72]} & 0.2 \\
\textsc{Cadence} & 1.30$\times$\,{\scriptsize [1.30, 1.30]} & 9.1\,{\scriptsize [9.0, 9.2]} & 29.4\,{\scriptsize [19.2, 39.6]} & 0.4\,{\scriptsize [0.3, 0.5]} & 1.14$\times$\,{\scriptsize [1.11, 1.18]} & 0 \\
\bottomrule
\end{tabular}
 \end{table}

\paragraph{Slow class.}
Table~\ref{tab:eval-slow} adds a 10\% or 25\% slow class to runs at saturation.
The other requests follow the narrow workload of Table~\ref{tab:spread}. In the
first column, the tolerance $\varepsilon$ in parentheses sets the cap that
\system enforces and against which every other policy is judged. At
$\varepsilon=0.25$, \system puts no request over the cap with either slow class.
Judged against the cap at the smaller tolerance $\varepsilon=0.1$, SGL-SD puts
9.0\% of all requests over it with the 10\% slow class and 21.9\% with the 25\%
slow class. For the 10\% slow class, the table adds D-cut's and DSpark's rules
at full depth 7, drafting to depth seven every step as published
(Appendix~\ref{app:rules}). Table~\ref{tab:eval-rules}a gives the same runs
with each rule choosing each step's draft depth from \system's depths 1, 3 and
7 instead.

\begin{table}[!ht]
\centering
\footnotesize
\caption{The slow class at saturation, at $\varepsilon=0.25$ and 0.1: 10\% or
25\% of requests have mean acceptance length 1.39 at draft depth seven. The
other requests follow the narrow workload of Table~\ref{tab:spread} (coefficient
of variation of mean acceptance length 0.10), not the evaluation mix (0.24).
The first column gives the slow class's share of requests and, in parentheses,
the tolerance $\varepsilon$.
Shares over the cap are of all requests and of the slow class. D-cut's and
DSpark's rules draft to depth seven every step. Table~\ref{tab:eval-rules}a
gives the same runs with each of these rules choosing each step's draft depth
from \system's depths 1, 3 and 7 instead.}
\label{tab:eval-slow}
\begin{tabular}{@{}llccccc@{}}
\toprule
slow class & & throughput & \multicolumn{2}{c}{over the cap (\%)} & regressed & worst \\
\cmidrule(lr){4-5}
($\varepsilon$) & policy & / SGL-AR & all & slow class & (\%) & slowdown \\
\midrule
10\% (0.25) & SGL-SD & 0.95$\times$ & 7.6 & 76.8 & 34.9 & 2.14$\times$ \\
 & D-cut rule, full depth 7 & 1.12$\times$ & 0.12 & 1.2 & 10.3 & 1.47$\times$ \\
 & DSpark rule, full depth 7 & 1.12$\times$ & 1.3 & 13.4 & 10.6 & 1.63$\times$ \\
 & \textsc{Cadence} & 1.24$\times$ & 0 & 0 & 5.1 & 1.24$\times$ \\
\addlinespace[2pt]
10\% (0.1) & SGL-SD & 0.95$\times$ & 9.0 & 84.7 & 34.9 & 2.14$\times$ \\
 & D-cut rule, full depth 7 & 1.12$\times$ & 3.5 & 35.0 & 10.3 & 1.47$\times$ \\
 & DSpark rule, full depth 7 & 1.12$\times$ & 5.6 & 57.3 & 10.6 & 1.63$\times$ \\
 & \textsc{Cadence} & 1.24$\times$ & 0 & 0 & 5.0 & 1.23$\times$ \\
\addlinespace[2pt]
25\% (0.25) & SGL-SD & 0.86$\times$ & 19.9 & 80.8 & 45.3 & 2.21$\times$ \\
 & \textsc{Cadence} & 1.18$\times$ & 0 & 0 & 13.5 & 1.28$\times$ \\
\bottomrule
\end{tabular}
 \end{table}

\paragraph{Classed traffic.}
Table~\ref{tab:eval-classed} reports runs of classed traffic at saturation and
scores the tight requests at the four deadlines of
Appendix~\ref{app:evaluation}, $d=20$, 25, 30 and 35~ms, on TPOT from
admission. Under low load, every tight request meets $d=25$~ms under \system and SGL-SD
alike.

\begin{table}[!ht]
\centering
\footnotesize
\caption{Classed traffic at saturation, in which 25\% of requests are tight
(capped at $\varepsilon=0.25$ and scored against a TPOT deadline $d$
measured from admission) and 75\% are best effort (no cap, no deadline):
throughput relative to \system, the share of tight requests meeting each
deadline $d$ in milliseconds, and the best-effort TPOT from admission at the
50th and 99th percentiles.}
\label{tab:eval-classed}
\begin{tabular}{@{}lcccccc@{}}
\toprule
 & throughput & \multicolumn{4}{c}{tight requests meeting $d$ (\%)} & best-effort TPOT \\
\cmidrule(lr){3-6}
policy & / \textsc{Cadence} & $d=20$ & $d=25$ & $d=30$ & $d=35$ & p50 / p99 (ms) \\
\midrule
SGL-AR & 0.77$\times$ & 7.1 & 14.4 & 99.9 & 100.0 & 28.5 / 29.1 \\
SGL-SD & 0.79$\times$ & 24.4 & 49.9 & 77.8 & 91.6 & 24.2 / 44.1 \\
SGL-SD-D7 & 0.48$\times$ & 5.5 & 8.0 & 13.3 & 24.0 & 42.7 / 77.3 \\
SGL-SD-C320 & 0.88$\times$ & 20.1 & 63.2 & 91.4 & 98.0 & 23.4 / 36.4 \\
\textsc{Cadence} & 1.00$\times$ & 42.2 & 96.0 & 99.8 & 100.0 & 19.7 / 27.1 \\
\bottomrule
\end{tabular}
 \end{table}

\subsection{Models, hardware and precision}
\label{app:generality}

\begin{table}[!ht]
\centering
\scriptsize
\caption{The eight configurations of Table~\ref{tab:generality}. Parameters
give the total count and the count active for each token. In the type column,
MoE 128/8 means 128 routed experts, of which each token uses 8. DeepSeek-V3 and
Llama-4-Maverick also run one shared expert for every token. Max batch is the
largest number of requests in a batch, the batch size at which each
configuration runs in Table~\ref{tab:generality}. Multi-GPU rows use tensor
parallelism. GQA: grouped-query attention. MLA: multi-head latent attention.
MTP: multi-token prediction.}
\label{tab:configs}
\setlength{\tabcolsep}{4pt}
\begin{tabular}{@{}llllllll@{}}
\toprule
model & total / active & type & attention & drafter & precision & GPUs & max batch \\
\midrule
Qwen3-32B & 32.8B / 32.8B & Dense & GQA & EAGLE-3 & BF16 & 1$\times$H200 & 112 \\
Qwen3-32B & 32.8B / 32.8B & Dense & GQA & EAGLE-3 & FP8 & 1$\times$H200 & 128 \\
Qwen3-32B & 32.8B / 32.8B & Dense & GQA & EAGLE-3 & BF16 & 1$\times$B200 & 160 \\
Llama-3.3-70B & 70.6B / 70.6B & Dense & GQA & EAGLE-3 & INT8 & 2$\times$A100 & 96 \\
Qwen3-235B-A22B & 235B / 22B & MoE 128/8 & GQA & EAGLE-3 & BF16 & 8$\times$H100 & 304 \\
gpt-oss-120b & 116.8B / 5.1B & MoE 128/4 & GQA, sliding window & EAGLE-3 & MXFP4 & 1$\times$H200 & 240 \\
DeepSeek-V3 & 671B / 37B & MoE 256/8 & MLA & MTP & FP8 & 8$\times$H200 & 512 \\
Llama-4-Maverick & 400B / 17B & MoE 128/1 & chunked local + global & EAGLE-3 & FP8 & 8$\times$B200 & 512 \\
\bottomrule
\end{tabular}
 \end{table}

\begin{table}[!ht]
\centering
\scriptsize
\caption{Throughput relative to SGL-AR at saturation, with the regression
rate in percent in parentheses. Each configuration
runs at the largest batch size, a multiple of 16 requests up to its memory limit
and at most 512, at which SGL-SD still gains at least 2\% over SGL-AR.
SGL-SD-C$K^{*}$ verifies at most $K^{*}$ tokens per step, the best such limit
on verified tokens for each configuration. \system puts no request over its cap
in any configuration.}
\label{tab:generality}
\setlength{\tabcolsep}{4pt}
\begin{tabular}{@{}lcccrc@{}}
\toprule
configuration & SGL-SD & SGL-SD-D7 & SGL-SD-C$K^{*}$ & $K^{*}$ & \system \\
\midrule
Qwen3-32B, BF16, 1$\times$H200 & 1.03$\times$ (29.0) & 0.63$\times$ (89.6) & 1.14$\times$ (14.2) & 320 & 1.30$\times$ (0.4) \\
Qwen3-32B, FP8, 1$\times$H200 & 1.03$\times$ (28.7) & 0.66$\times$ (87.0) & 1.08$\times$ (19.1) & 368 & 1.22$\times$ (4.0) \\
Qwen3-32B, BF16, 1$\times$B200 & 1.04$\times$ (27.0) & 0.65$\times$ (87.5) & 1.13$\times$ (13.7) & 464 & 1.26$\times$ (0.6) \\
Llama-3.3-70B, INT8, 2$\times$A100 & 1.03$\times$ (27.1) & 0.64$\times$ (89.2) & 1.09$\times$ (17.6) & 272 & 1.25$\times$ (0.3) \\
Qwen3-235B-A22B, BF16, 8$\times$H100 & 2.19$\times$ (0.0) & 1.40$\times$ (4.5) & 2.09$\times$ (0.0) & 1216 & 2.19$\times$ (0.0) \\
gpt-oss-120b, MXFP4, 1$\times$H200 & 1.02$\times$ (30.9) & 0.63$\times$ (89.5) & 1.13$\times$ (14.6) & 688 & 1.28$\times$ (0.8) \\
DeepSeek-V3, FP8, 8$\times$H200 & 1.56$\times$ (1.4) & 0.98$\times$ (43.1) & 1.50$\times$ (0.3) & 1456 & 1.67$\times$ (0.6) \\
Llama-4-Maverick, FP8, 8$\times$B200 & 1.53$\times$ (2.2) & 1.21$\times$ (14.7) & 1.46$\times$ (3.1) & 2560 & 1.53$\times$ (2.1) \\
\bottomrule
\end{tabular}
 \end{table}

Table~\ref{tab:generality} repeats the saturation comparison of
Table~\ref{tab:eval-full} on seven more configurations (Table~\ref{tab:configs}):
Qwen3-32B in FP8 on the H200 and in BF16 on a B200, the dense
\mbox{Llama-3.3-70B} in INT8 on two A100s, and four mixture-of-experts (MoE)
models with 117B to 671B total parameters. Among the MoE models,
\mbox{gpt-oss-120b} uses sliding-window attention, Llama-4-Maverick chunked
attention and DeepSeek-V3 latent attention, and DeepSeek-V3 uses its built-in
multi-token prediction (MTP) layer as the drafter. For DeepSeek-V3, we raise two
SGLang limits from 48 to 512 requests: the number of running requests and the
largest batch size for which SGLang captures CUDA graphs. Mean acceptance
lengths differ by drafter, so rows are not comparable to each other. Each
configuration runs at the largest batch size at which SGL-SD still gains at
least 2\% over SGL-AR (the caption of Table~\ref{tab:generality} gives the
full rule).

On the three Qwen3-32B rows, \mbox{Llama-3.3-70B} and gpt-oss-120b, this rule
puts SGL-SD where it barely gains in throughput: SGL-SD gains \axGenSDgain over
SGL-AR and regresses \axGenSDslow of requests. On Qwen3-32B in FP8 on the
H200, \system regresses \axFPCadSlow of requests. FP8 lowers the latency that
each verified token adds to a step, relative to an AR step's latency, so
\system chooses verification budgets at greater draft depths. With a full batch
of 128 requests, \system sometimes drafts to depth three but verifies fewer
than all $3B$ draft tokens ($K<4B$). In these longer steps, requests with a low
mean acceptance length lose time to the depth that the other requests get, but
none of them ends over its cap.

The three largest MoE models, Qwen3-235B-A22B, DeepSeek-V3 and
Llama-4-Maverick, tell a different story. Each token uses a small share of
their weights (22B of 235B, 37B of 671B and 17B of 400B parameters), and at
their batch sizes (304, 512 and 512 requests), the latency of SGL-SD's
depth-three step, divided by that of an AR step, is far smaller than on the
other rows. Verification stays cheap, so few requests fail to generate enough
tokens per step to repay it. As the externality argument of
Section~\ref{sec:externality} expects, SGL-SD's disparity then nearly
vanishes, and SGL-SD regresses few requests: none on Qwen3-235B-A22B, 1.4\% on
DeepSeek-V3 and \axMavSDslow on Llama-4-Maverick. The small share alone does
not decide whether SGL-SD regresses requests: gpt-oss-120b also uses a small
share (5.1B of 117B parameters), yet SGL-SD regresses 30.9\% of its requests.
On the three largest models, at the batch sizes of
Table~\ref{tab:generality}, the throughput trap appears only when every
request verifies its whole draft at depth seven. SGL-SD-D7 does so and
regresses \axQMoEDsev of requests on Qwen3-235B-A22B, \axDSDsev on DeepSeek-V3
and \axMavDsev on Llama-4-Maverick. We show the trap at larger batches in
Appendix~\ref{app:moe-batch}.

On Qwen3-235B-A22B, the step latency starts to grow with $K$ only past about
\axQMoEKnee verified tokens, its knee. At its memory-limited batch of 304
requests, SGL-SD's depth-three plan verifies $4B$ tokens, each request's last
generated token and three draft tokens, and so stays below the knee. \system
chooses the same plan, and both reach \axQMoESD times SGL-AR's throughput and
regress no request. On Llama-4-Maverick, SGL-SD and \system also share one plan
and reach \axMavSD times SGL-AR's throughput, and each regresses about 2\% of
requests (\axMavSDslow under SGL-SD and \axMavCadSlow under \system). At its
batch of 512 requests, Llama-4-Maverick's AR step, which runs the drafter's
catch-up pass, takes \axMavPremium times as long as a step of AR decoding, so
$1+\omega=\axMavPremium$ for its warm-drafter premium $\omega$
(Appendix~\ref{app:proofs}). This value is far above the
$1+\omega=\axMainPremium$ of the main configuration at a full batch of 112
requests. Slowdown is measured against AR decoding with the drafter off and the
cap against AR steps, so these regressed requests are still within their caps.

On DeepSeek-V3, with its MTP drafter and a batch of 512 requests, the knee lies
near \axDSKnee verified tokens, between the 1,024 verified tokens of a step in
which every request verifies one draft token and the 2,048 of a step in which
every request verifies three. \system sets each request's speculation length
separately, so its $K$ can fall between these two counts, and here it drafts to
depth three and verifies a number of tokens in that range. It reaches \axDSCad
times SGL-AR's throughput, against 1.56 times for SGL-SD, and regresses 0.6\%
of requests, against SGL-SD's 1.4\%.

\subsection{Batch size}
\label{app:batch-size}

\begin{table}[!ht]
\centering
\footnotesize
\caption{Throughput relative to SGL-AR (thr.)\ and the regression rate
(regressed), by the maximum batch size $B$ in requests. Arrivals
follow saturation's rates scaled to each $B$, with bursts at twice the capacity
of AR steps, the rate at which a full batch of $B$ requests of mean output
length completes under AR steps. Rows end at $B=128$, the largest batch size
the latency profile covers.}
\label{tab:batch-size}
\setlength{\tabcolsep}{4pt}
\begin{tabular}{@{}rcccccc@{}}
\toprule
& \multicolumn{2}{c}{SGL-SD} & \multicolumn{2}{c}{SGL-SD-D7} & \multicolumn{2}{c}{\system} \\
\cmidrule(lr){2-3}\cmidrule(lr){4-5}\cmidrule(lr){6-7}
$B$ & thr. & regressed (\%) & thr. & regressed (\%) & thr. & regressed (\%) \\
\midrule
1 & 2.09$\times$ & 0.0 & 1.89$\times$ & 0.0 & 2.10$\times$ & 0.0 \\
8 & 2.07$\times$ & 0.0 & 1.92$\times$ & 0.0 & 2.09$\times$ & 0.0 \\
16 & 2.06$\times$ & 0.0 & 1.88$\times$ & 0.0 & 2.07$\times$ & 0.0 \\
32 & 2.07$\times$ & 0.0 & 1.36$\times$ & 5.7 & 2.07$\times$ & 0.0 \\
64 & 1.43$\times$ & 2.4 & 0.86$\times$ & 63.1 & 1.75$\times$ & 0.0 \\
96 & 1.12$\times$ & 17.1 & 0.68$\times$ & 85.1 & 1.42$\times$ & 0.0 \\
112 & 1.03$\times$ & 29.0 & 0.63$\times$ & 89.6 & 1.30$\times$ & 0.4 \\
128 & 0.96$\times$ & 40.4 & 0.58$\times$ & 91.2 & 1.21$\times$ & 1.4 \\
\bottomrule
\end{tabular}
 \end{table}

Table~\ref{tab:batch-size} limits the batch to $B$ requests and scales
saturation's arrival rates to each $B$. Up to $B=32$, SGL-SD's $4B$ verified
tokens stay below Qwen3-32B's knee near \axMainKnee verified tokens
(Section~\ref{sec:runtime}), and SGL-SD and \system make the same plan, depth
three with every draft token verified, and reach about \axBsmall times
SGL-AR's throughput without regressing any request. SGL-SD-D7, by contrast,
already regresses \axBtwoDsev of requests at $B=32$, where its $8B=256$
verified tokens pass the knee. At $B=64$, \system drafts to depth three but
verifies between $2B$ and $4B$ tokens, fewer than all $3B$ draft tokens
($K<4B$), and reaches \axBsixfourCad times SGL-AR's throughput, against 1.43
times for SGL-SD. From $B=64$, SGL-SD's steps pass the knee, and its
regression rate rises from \axBsixfourSDslow at $B=64$ to \axBmaxSDslow at
$B=128$, while \system regresses at most \axBmaxCadSlow.

\subsection{Larger batches on MoE models}
\label{app:moe-batch}

\begin{table}[!ht]
\centering
\scriptsize
\caption{MoE configurations as the batch size $B$ grows, on a closed batch of
$B$ requests with no arrivals, at each configuration's mean acceptance length
at draft depth seven. Rows stop where the KV
cache no longer holds $B$ requests of \axxMoeLen tokens, the 90th percentile of
a request's prompt plus output length. SGL-AR's throughput is in tokens per
millisecond. The knee is the number of verified tokens past which each added
verified token lengthens the step, and the column $4B$ / knee divides SGL-SD's
$4B$ verified tokens per step (each request's last generated token and three
draft tokens) by the knee. The column step / SGL-AR's gives SGL-SD's step
latency divided by SGL-AR's, the mean acceptance length (tokens generated per
step) below which a request regresses. Throughput
is relative to SGL-AR at the same $B$, with the regression rate in percent in
parentheses.}
\label{tab:moe-batch}
\setlength{\tabcolsep}{4pt}
\begin{tabular}{@{}rccccc@{}}
\toprule
& SGL-AR & \multicolumn{2}{c}{SGL-SD} & \multicolumn{2}{c}{throughput / SGL-AR (regressed, \%)} \\
\cmidrule(lr){3-4}\cmidrule(lr){5-6}
$B$ & tokens/ms & $4B$ / knee & step / SGL-AR's & SGL-SD & \system \\
\midrule
\multicolumn{6}{@{}l}{\emph{Qwen3-235B-A22B, BF16, 8$\times$H100}: knee 1,246 tokens, cache holds 193 requests} \\
64 & 2.4 & 0.21 & 1.15 & 2.35$\times$ (0.0) & 2.41$\times$ (0.0) \\
128 & 4.6 & 0.41 & 1.16 & 2.32$\times$ (0.0) & 2.40$\times$ (0.0) \\
\addlinespace
\multicolumn{6}{@{}l}{\emph{Qwen3-235B-A22B, FP8, 8$\times$H200}: knee 885 tokens, cache holds 1,507 requests} \\
64 & 5.1 & 0.29 & 1.29 & 2.09$\times$ (0.0) & 2.09$\times$ (0.0) \\
128 & 9.4 & 0.58 & 1.33 & 2.04$\times$ (0.0) & 2.04$\times$ (0.1) \\
256 & 16.5 & 1.16 & 1.49 & 1.82$\times$ (0.3) & 1.87$\times$ (0.3) \\
512 & 26.6 & 2.32 & 2.07 & 1.31$\times$ (8.5) & 1.36$\times$ (9.7) \\
1,024 & 36.5 & 4.63 & 2.63 & 1.03$\times$ (41.6) & 1.08$\times$ (38.8) \\
\addlinespace
\multicolumn{6}{@{}l}{\emph{gpt-oss-120b, MXFP4, 1$\times$H200}: knee 417 tokens, cache holds 646 requests} \\
64 & 3.6 & 0.61 & 1.37 & 1.82$\times$ (0.2) & 1.82$\times$ (0.2) \\
128 & 5.9 & 1.23 & 1.49 & 1.68$\times$ (1.1) & 1.84$\times$ (0.3) \\
256 & 9.8 & 2.46 & 2.35 & 1.06$\times$ (38.8) & 1.24$\times$ (1.6) \\
512 & 13.2 & 4.91 & 3.11 & 0.81$\times$ (89.1) & 0.94$\times$ (55.1) \\
\addlinespace
\multicolumn{6}{@{}l}{\emph{DeepSeek-V3, FP8, 8$\times$H200}: knee 1,271 tokens, cache holds 469 requests} \\
64 & 2.7 & 0.20 & 1.35 & 2.00$\times$ (0.0) & 2.01$\times$ (0.1) \\
128 & 4.7 & 0.40 & 1.25 & 2.17$\times$ (0.0) & 2.17$\times$ (0.0) \\
256 & 8.3 & 0.81 & 1.27 & 2.14$\times$ (0.0) & 2.14$\times$ (0.1) \\
\addlinespace
\multicolumn{6}{@{}l}{\emph{Llama-4-Maverick, FP8, 8$\times$B200}: knee 2,724 tokens, cache holds 3,433 requests} \\
64 & 9.7 & 0.09 & 2.01 & 1.28$\times$ (12.0) & 1.28$\times$ (14.3) \\
128 & 14.8 & 0.19 & 1.75 & 1.46$\times$ (3.9) & 1.46$\times$ (3.9) \\
256 & 23.5 & 0.38 & 1.59 & 1.62$\times$ (1.4) & 1.62$\times$ (1.4) \\
512 & 39.5 & 0.75 & 1.66 & 1.55$\times$ (2.2) & 1.55$\times$ (2.2) \\
1,024 & 66.3 & 1.50 & 2.20 & 1.17$\times$ (22.3) & 1.20$\times$ (20.1) \\
2,048 & 101.3 & 3.01 & 3.14 & 0.82$\times$ (87.5) & 0.85$\times$ (75.5) \\
\bottomrule
\end{tabular}
 \end{table}

Table~\ref{tab:moe-batch} asks whether larger batches bring the throughput trap
to MoE models, on a closed batch of $B$ requests with no arrivals. At any batch
size, every request in a batch waits for the same step, so each one bears the
cost of the tokens the others verify. That cost makes a request regress once
SGL-SD's step latency, divided by SGL-AR's, exceeds the request's mean
acceptance length. On a dense model this happens early: past Qwen3-32B's knee
of \axMainKnee verified tokens, SGL-SD regresses more than 10\% of requests
from $B=96$ (Table~\ref{tab:batch-size}). A sparse MoE model, by contrast,
reads many expert weights per step for little computation per token, so its
knee lies far out, at \axxMoeKneeLo to \axxMoeKneeHi verified tokens on these
models. Setting aside a small-batch effect that we describe below, SGL-SD
regresses more than 10\% of requests once its $4B$ verified tokens reach
\axxMoeOnsetLo to \axxMoeOnsetHi times the knee.

Batches this large fit in memory on gpt-oss-120b, on Llama-4-Maverick and on
Qwen3-235B-A22B in FP8 on eight H200s. They do not fit on Qwen3-235B-A22B in
BF16 on eight H100s, where SGL-SD first regresses more than 10\% of requests
at $B=\axxQBFTen$, past the \axxQBFCap requests its KV cache holds. Nor do they
fit on DeepSeek-V3, whose KV cache holds \axxDSCap requests when every GPU
stores the full latent cache. Again setting aside the small-batch effect,
SGL-SD there first regresses a request at $B=\axxDSFirst$ and more than 10\%
of requests at $B=\axxDSTen$, past that limit. If each request instead holds
the mean prompt plus output length of about \axxMoeLenMean tokens, as in
Table~\ref{tab:generality}, every KV cache holds about \axxMoeLenRatio times as
many requests. That still leaves Qwen3-235B-A22B in BF16 short of
$B=\axxQBFTen$ and brings DeepSeek-V3 to about $B=\axxDSTen$.

On MoE models, speculation also regresses some requests at small batches, under
every speculative policy: \axxGptSmall of requests on gpt-oss-120b and
\axxDSSmall on DeepSeek-V3 at $B=16$, and \axxMavSmallLo to \axxMavSmallHi on
Llama-4-Maverick up to $B=64$. In this small-batch effect, the draft tokens of
the verification pass are routed to experts that one token per request would not
reach. This cost vanishes once the batch is large enough that one token per
request already reaches nearly every expert: $B=\axxTouchGpt$ on gpt-oss-120b
and \axxTouchMav on Llama-4-Maverick.

Larger batches keep raising MoE throughput, but speculation's gain over SGL-AR
shrinks past the knee and turns into a loss. On Llama-4-Maverick, SGL-AR's
throughput grows from \axxMavARlo tokens/ms at $B=64$ to \axxMavARhi tokens/ms
at $B=2{,}048$, where it beats every speculative policy and \system reaches
\axxMavCadTok tokens/ms. In Table~\ref{tab:moe-batch}, \system's column is its
per-step plan computed with each request's acceptance known, not the controller
serving arrivals. Where the loss first appears, this plan drafts to depth one,
one draft token per request. On gpt-oss-120b at $B=256$, drafting to depth one
cuts the regression rate from SGL-SD's 38.8\% to 1.6\%. Past the knee on
Llama-4-Maverick and Qwen3-235B-A22B in FP8, the plan instead drafts to depth
three but verifies fewer than all $3B$ draft tokens ($K<4B$). It gains
\axxPastGainLo to \axxPastGainHi in throughput over SGL-SD and regresses a
similar share of requests. On these two models, the drafter's work per request
makes even one draft token costly, and at $B=1{,}024$ an AR step with the
drafter running takes \axxMoeARstepLo to \axxMoeARstepHi times as long as an
SGL-AR step.

Adding \system's delay cap to this plan changes neither its throughput nor its
regression rate by more than about one percentage point at any batch size in
the table, except on gpt-oss-120b at $B=512$. There speculation already loses
throughput (0.81 times SGL-AR's under SGL-SD and 0.94 times under \system), and
the cap raises \system's regression rate from 55.1\% to \axxGptCapSlow.

\paragraph{Sharded verifiers.} Our multi-GPU MoE runs use tensor parallelism,
and we do not evaluate expert parallelism (Appendix~\ref{app:multi}). We
instead report how many tokens \system verifies per step on the trace of
Section~\ref{sec:eval-loads}. There \system never falls back to verifying only
each request's last generated token: it runs no AR step at any load. It
shortens drafts only when the batch is large, which is when an MoE model's
routing already sees the most tokens per step. Under low load it verifies four
tokens per request, its last generated token and three draft tokens, as SGL-SD
does. With a full batch of 112 requests, it verifies 224 tokens per step, each
request's last generated token and one draft token, against 112 for AR decoding
and 448 for SGL-SD.

\subsection{Tolerance and deadline}
\label{app:slo}

\begin{table}[!ht]
\centering
\footnotesize
\caption{\system at saturation for each tolerance $\varepsilon$: throughput
relative to SGL-AR, the share of steps where the allowed step latency $\tau$
binds, that is, changes the plan (the step's draft depth and every request's
speculation length), the regression rate, the share of requests over the cap,
and the worst slowdown. The $\tau$ entry is blank at $\varepsilon=\infty$, where
no request is capped.}
\label{tab:eps-sweep}
\begin{tabular}{@{}lccccc@{}}
\toprule
tolerance & throughput & $\tau$ binds & regressed & over the & worst \\
$\varepsilon$ & / SGL-AR & (\% of steps) & (\%) & cap (\%) & slowdown \\
\midrule
0 & 1.04$\times$ & 48.0 & 47.2 & 21.7 & 1.15$\times$ \\
0.05 & 1.296$\times$ & 1.1 & 0.4 & 0.0 & 1.13$\times$ \\
0.1 & 1.298$\times$ & 0.3 & 0.4 & 0.0 & 1.14$\times$ \\
0.25 & 1.30$\times$ & 0.0 & 0.4 & 0.0 & 1.14$\times$ \\
0.5 & 1.30$\times$ & 0.0 & 0.4 & 0.0 & 1.14$\times$ \\
$\infty$ & 1.30$\times$ &  & 0.4 & 0.0 & 1.14$\times$ \\
\bottomrule
\end{tabular}
 \end{table}

Table~\ref{tab:eps-sweep} varies the delay tolerance $\varepsilon$. From
$\varepsilon=0.05$ up, the cap costs at most 0.22\% of throughput against the
row without a cap ($\varepsilon=\infty$), the allowed step latency $\tau$
changes the plan on at most 1.1\% of steps, and no request ends over the cap.
At $\varepsilon=0.1$, $\tau$ changes the plan on 0.3\% of steps in this sweep
and on 0.6\% of steps in the runs with the 10\% slow class (workload W3 of
Appendix~\ref{app:ablations}). From $\varepsilon=0.25$ up, $\tau$ never changes
the plan, and \system matches the row without a cap.

At $\varepsilon=0$, by contrast, an AR step earns no slack, so a GPU that runs
slower than its profile drains the requests' slack with nothing to rebuild it.
Propositions~\ref{prop:cap} and~\ref{prop:overlap} exclude this case, because at
$\varepsilon=0$ their condition allows no step to overshoot its profiled latency
at all. The table's mean over runs at this tolerance hides two groups of runs.
Five of the six runs whose GPU is \axEpsZeroSlowLo to \axEpsZeroSlowHi slower
than its profile fall to \axEpsZeroTlo to \axEpsZeroThi times SGL-AR's throughput
and put up to \axEpsZeroMaxOver of requests over the cap. The sixth, on a GPU
0.5\% slower than its profile, keeps 1.05 times SGL-AR's throughput and puts
0.14\% of requests over the cap. The runs whose GPU is faster than its profile
keep \axEpsZeroFastLo to \axEpsZeroFastHi times SGL-AR's throughput. Unless
stated otherwise, the evaluation therefore runs $\varepsilon=0.25$, with the
smaller tolerance $\varepsilon=0.1$ as a second setting. At $\varepsilon=0.25$,
$\tau$ changes no step's plan, so the results on the trace of
Section~\ref{sec:eval-loads} do not depend on the cap.

Classed traffic needs one more setting, the deadline $d$ of tight requests.
Table~\ref{tab:eval-classed} scores them against per-token deadlines of
$d=20$, 25, 30 and 35~ms, of which 20~ms is the deadline of
Section~\ref{sec:eval-setup}. Between $d=25$ and 30~ms, SGL-AR's share of
tight requests meeting the deadline rises from 14.4\% to 99.9\%, because its
step latency with a full batch of 112 requests, \axLoff, lies between these
two deadlines. At 20~ms no policy in this table meets the deadline for half of
the tight requests, and at 35~ms SGL-AR and \system meet it for every tight
request. The rule of Appendix~\ref{app:evaluation} picks as $d$ the deadline
at which the best speculative baseline beats SGL-AR by the most. That deadline
is 25~ms, which SGL-SD-C320 meets for 63.2\% of tight requests against 14.4\%
under SGL-AR. At 25~ms, speculation therefore decides whether tight requests
meet their deadline.

\subsection{Acceptance spread}
\label{app:spread}

\begin{table}[!ht]
\centering
\footnotesize
\caption{Runs at saturation on workloads whose acceptance varies more or less widely
across requests. Columns give throughput relative to SGL-AR (thr.), the
regression rate (regressed) and the share of requests over the cap at
$\varepsilon=0.25$ (over), the last two in percent. The spread is the
coefficient of variation (CV), across requests, of each request's mean
acceptance length at draft depth seven.}
\label{tab:spread}
\setlength{\tabcolsep}{3.5pt}
\begin{tabular}{@{}lccccccc@{}}
\toprule
& spread & \multicolumn{3}{c}{SGL-SD} & \multicolumn{3}{c}{\system} \\
\cmidrule(lr){3-5}\cmidrule(lr){6-8}
workload & (CV) & thr. & regressed & over & thr. & regressed & over \\
\midrule
narrow & 0.10 & 1.02$\times$ & 27.5 & 0.0 & 1.28$\times$ & 0.0 & 0.0 \\
evaluation mix & 0.24 & 1.03$\times$ & 29.0 & 2.0 & 1.30$\times$ & 0.4 & 0.0 \\
10\% slow class & 0.18 & 0.95$\times$ & 34.9 & 7.6 & 1.24$\times$ & 5.1 & 0.0 \\
25\% slow class & 0.26 & 0.86$\times$ & 45.3 & 19.9 & 1.18$\times$ & 13.5 & 0.0 \\
50\% slow class & 0.34 & 0.74$\times$ & 62.6 & 42.0 & 1.09$\times$ & 29.0 & 0.0 \\
\bottomrule
\end{tabular}
 \end{table}

A request regresses when its accepted draft tokens do not repay the step's
extra latency (Section~\ref{sec:externality}), so this study and the two that
follow vary acceptance. Table~\ref{tab:spread} first changes how widely it
differs across requests. In the narrow workload, requests differ little in mean
acceptance length at draft depth seven, with a coefficient of variation (CV) of
0.10, against 0.24 for the evaluation mix of Section~\ref{sec:eval-setup}. The
slow-class workloads give 10, 25 or 50\% of the narrow workload's requests a
mean acceptance length of 1.39 at draft depth seven. \system's throughput
relative to SGL-SD's is lowest on the narrow workload, \axSpreadNarrow times,
and grows with the slow class's share of requests, to \axSpreadHalf times with
a 50\% slow class. With the 10, 25 and 50\% slow classes, SGL-SD puts 7.6, 19.9
and 42.0\% of all requests over the cap at $\varepsilon=0.25$, while \system
puts none. Slow-class requests can still regress under \system: with the same
three slow classes, 5.1, 13.5 and 29.0\% of all requests regress, against
0.0\% on the narrow workload. The cap allows this: it bounds a request's delay,
not whether the request regresses.

\subsection{Share of low-acceptance requests}
\label{app:acc-share}

\begin{table}[!ht]
\centering
\scriptsize
\caption{The trace of Section~\ref{sec:eval-loads} with a share of requests in
the slow class (mean acceptance length 1.39 at draft depth seven) and the
other requests drawn from the evaluation mix. The first column (low-acc.
share) gives the share of requests in the slow class. The second (load) gives
the phase of the trace, and its Aggregate rows cover all three phases together.
In the third and fourth columns, each entry gives throughput relative to
SGL-AR, over steps that start with requests waiting, and in parentheses the
regression rate. Throughput is printed where such steps make up at least 5\% of
the steps of that phase, or of the whole trace for the Aggregate rows, in at
least eight of ten runs, and as a dash elsewhere. The fifth column gives
SGL-SD's share of requests over the cap at $\varepsilon=0.25$. \system puts no
request over this cap at any slow-class share or in any phase. The last two
columns (others regressed) give the regression rate of the other requests.}
\label{tab:acc-share}
\setlength{\tabcolsep}{3.5pt}
\begin{tabular}{@{}llccccc@{}}
\toprule
& & \multicolumn{2}{c}{throughput / SGL-AR (regressed, \%)} & over the cap (\%) & \multicolumn{2}{c}{others regressed (\%)} \\
\cmidrule(lr){3-4}\cmidrule(lr){5-5}\cmidrule(lr){6-7}
low-acc. share & load & SGL-SD & \system & SGL-SD & SGL-SD & \system \\
\midrule
0\% & Low load & -- (0.0) & -- (0.0) & 0.0 & 0.0 & 0.0 \\
 & Moderate load & -- (7.8) & -- (0.1) & 0.4 & 7.8 & 0.1 \\
 & High load & 1.03$\times$ (31.4) & 1.30$\times$ (0.5) & 2.3 & 31.4 & 0.5 \\
 & Aggregate & 1.03$\times$ (18.6) & 1.30$\times$ (0.3) & 1.3 & 18.6 & 0.3 \\
\addlinespace
5\% & Low load & -- (0.1) & -- (0.1) & 0.0 & 0.0 & 0.0 \\
 & Moderate load & -- (14.3) & -- (0.6) & 2.2 & 12.0 & 0.1 \\
 & High load & 0.99$\times$ (35.2) & 1.28$\times$ (3.3) & 6.3 & 32.2 & 0.6 \\
 & Aggregate & 0.99$\times$ (22.7) & 1.27$\times$ (1.9) & 3.9 & 20.4 & 0.3 \\
\addlinespace
10\% & Low load & -- (0.2) & -- (0.1) & 0.0 & 0.0 & 0.0 \\
 & Moderate load & -- (19.8) & -- (1.3) & 4.6 & 14.7 & 0.1 \\
 & High load & 0.95$\times$ (39.1) & 1.25$\times$ (6.2) & 10.6 & 33.1 & 0.6 \\
 & Aggregate & 0.95$\times$ (26.5) & 1.25$\times$ (3.6) & 6.9 & 21.8 & 0.3 \\
\addlinespace
25\% & Low load & -- (0.5) & -- (0.4) & 0.0 & 0.0 & 0.0 \\
 & Moderate load & -- (35.4) & -- (3.7) & 14.7 & 21.0 & 0.1 \\
 & High load & 0.86$\times$ (49.6) & 1.19$\times$ (15.4) & 23.8 & 34.5 & 0.6 \\
 & Aggregate & 0.86$\times$ (37.0) & 1.19$\times$ (9.2) & 17.0 & 24.5 & 0.4 \\
\addlinespace
50\% & Low load & -- (1.2) & -- (0.9) & 0.1 & 0.1 & 0.0 \\
 & Moderate load & -- (61.5) & -- (7.7) & 40.9 & 32.0 & 0.1 \\
 & High load & 0.73$\times$ (67.3) & 1.10$\times$ (31.5) & 47.7 & 37.0 & 0.7 \\
 & Aggregate & 0.73$\times$ (54.7) & 1.10$\times$ (18.8) & 37.8 & 29.4 & 0.4 \\
\addlinespace
75\% & Low load & -- (2.4) & -- (1.6) & 0.1 & 0.1 & 0.0 \\
 & Moderate load & 0.64$\times$ (82.5) & 1.02$\times$ (19.3) & 69.4 & 37.2 & 0.3 \\
 & High load & 0.64$\times$ (83.5) & 1.02$\times$ (48.6) & 71.8 & 38.1 & 0.7 \\
 & Aggregate & 0.64$\times$ (69.9) & 1.02$\times$ (31.6) & 59.3 & 31.6 & 0.4 \\
\bottomrule
\end{tabular}
 \end{table}

The runs of Table~\ref{tab:spread} hold the load steady.
Table~\ref{tab:acc-share} instead replays the trace of
Section~\ref{sec:eval-loads} (200~s each of low, high and then moderate load)
as the slow class grows from 0 to 75\% of requests, a fraction we call the
\emph{slow-class share}. The other requests keep the acceptance they have in
the evaluation mix, and every policy serves the same arrivals. Under low load
no queue forms, and the policies differ little: even at a 75\% slow-class
share, SGL-SD regresses 2.4\% of requests and \system 1.6\%. Under moderate
load, from a slow-class share of 25\% on, SGL-SD falls behind the bursts. Its
mean queue grows from \axxModQueueZero requests at 0\% to \axxModQueueMax at
75\%, against 19.0 requests at every share for SGL-AR, which runs no drafter
(Section~\ref{sec:eval-loads}).

Under high load, the throughput gap between SGL-SD and \system widens with the
slow-class share: \system's throughput is \axxAccGainZero times SGL-SD's at
0\% and \axxAccGainMax times at 75\%. The gap is already open at 0\%, because
the evaluation mix alone spans a wide range of acceptance (a CV of 0.24 in
Table~\ref{tab:spread}). At this share, \system's regression rate under high
load is \axxAccSlowGapZero percentage points below SGL-SD's. Over the range
from 0 to 75\%, SGL-SD's share of requests over the cap at
$\varepsilon=0.25$ under high load grows from \axxAccOverZero to
\axxAccOverMax, while \system puts no request over it. Yet the allowed step
latency $\tau$ changes no step's plan at any slow-class share or in any phase.
\system's zero over the cap therefore comes from the plans it chooses, not
from the cap.

The last two columns show the speculation externality directly. They count only
the requests outside the slow class, whose own acceptance does not change with
the slow-class share. Slow-class requests still lengthen SGL-SD's shared steps,
so the other requests slow down as well. Under high load, their regression rate
under SGL-SD rises from \axxAccOrdZero to \axxAccOrdMax as the slow-class share
grows from 0 to 75\%. Under \system, it stays between \axxAccOrdCadLo and
\axxAccOrdCadHi at every slow-class share.

\subsection{Drafter quality}
\label{app:acc-quality}

\begin{table}[!ht]
\centering
\scriptsize
\caption{The trace of Section~\ref{sec:eval-loads} with every request's
acceptance raised or lowered together. Each row is labeled by the resulting
mean acceptance length at draft depth seven over all requests, and the 2.78
row is the evaluation mix unchanged. The first two data columns give, under
high load, throughput relative to SGL-AR and, in parentheses, the regression
rate. The middle columns (all loads) give the regression rate over all three
phases of the trace. The last two give the p99 TPOT under high load, measured
from admission, against \axxARtpotHigh~ms for SGL-AR. \system puts no request
over the cap at $\varepsilon=0.25$ in any row.}
\label{tab:acc-quality}
\setlength{\tabcolsep}{2.2pt}
\begin{tabular}{@{}lcccccc@{}}
\toprule
& \multicolumn{2}{c}{high load} & \multicolumn{2}{c}{all loads} & \multicolumn{2}{c}{p99 TPOT, high load} \\
mean acc. & \multicolumn{2}{c}{throughput / SGL-AR (regressed, \%)} & \multicolumn{2}{c}{regressed (\%)} & \multicolumn{2}{c}{from admission (ms)} \\
\cmidrule(lr){2-3}\cmidrule(lr){4-5}\cmidrule(lr){6-7}
length & SGL-SD & \system & SGL-SD & \system & SGL-SD & \system \\
\midrule
4.50 & 1.39$\times$ (0.4) & 1.40$\times$ (0.0) & 0.2 & 0.0 & 27.0 & 22.4 \\
3.50 & 1.21$\times$ (7.0) & 1.36$\times$ (0.0) & 3.6 & 0.0 & 34.9 & 24.4 \\
2.78 & 1.03$\times$ (31.4) & 1.30$\times$ (0.5) & 18.6 & 0.3 & 45.2 & 27.6 \\
2.50 & 0.94$\times$ (48.4) & 1.26$\times$ (1.6) & 32.5 & 1.0 & 50.3 & 29.6 \\
2.00 & 0.77$\times$ (79.4) & 1.15$\times$ (10.4) & 63.2 & 6.6 & 60.8 & 34.6 \\
1.50 & 0.59$\times$ (96.6) & 0.98$\times$ (47.2) & 84.5 & 37.7 & 69.1 & 39.3 \\
\bottomrule
\end{tabular}
 \end{table}

The slow class lowers the acceptance of only some requests.
Table~\ref{tab:acc-quality} instead moves the acceptance of every request
together, as a stronger or weaker drafter would. Each request's acceptance
probability for each of its draft tokens is raised to one common power, chosen
so that the mean acceptance length at draft depth seven over all requests
reaches the row's value. Every request thus keeps its place among the requests
of the evaluation mix. \system's throughput lead over SGL-SD under high load is
nearly absent when acceptance is high and widens as acceptance falls. At a mean
acceptance length of 4.50, SGL-SD's fixed draft depth of three is close to the
best plan, and \system's throughput is \axxQualGainHigh times SGL-SD's. At a
mean of 1.50, \system's throughput is \axxQualGainLow times SGL-SD's, yet no
speculative policy beats AR decoding: SGL-SD reaches 0.59 and \system 0.98
times SGL-AR's throughput. At this mean, \system never takes an AR step,
because its AR step still runs the drafter's catch-up pass
(Appendix~\ref{app:proofs}), so a step with one draft token per request costs
little more than that AR step. With a batch of 112 requests, \system's AR step
takes 1.14 times as long as an SGL-AR step (Section~\ref{sec:eval-setup}).

\subsection{Profile bias and the delay ledger}
\label{app:bias}

\begin{table}[!ht]
\centering
\footnotesize
\caption{\system at saturation, at pace $\rho=0.8$, with a biased latency profile
that states every latency, the AR step's included, as $1+b$ times the true
one. The workloads are the evaluation mix and the 25\% slow class of
Table~\ref{tab:spread}, and delay is tracked on measured latency, as in
\system, or on profiled latency. Each entry gives throughput relative to
SGL-AR and, in parentheses, how many of the \axBiasRequests{} requests measured
across ten seeds end over the cap, counted first against the profiled AR step
and then against the true one.}
\label{tab:bias}
\setlength{\tabcolsep}{3pt}
\begin{tabular}{@{}llccccccc@{}}
\toprule
& & delay & \multicolumn{5}{c}{profile bias $b$} \\
\cmidrule(lr){4-8}
workload & $\varepsilon$ & tracked on & $-10\%$ & $-5\%$ & $0$ & $+5\%$ & $+10\%$ \\
\midrule
evaluation mix & 0.25 & measured & 1.30 (0/0) & 1.30 (0/0) & 1.30 (0/0) & 1.30 (0/0) & 1.30 (0/0) \\
evaluation mix & 0.1 & measured & 1.00 (10,455/0) & 1.30 (0/0) & 1.30 (0/0) & 1.30 (0/0) & 1.30 (0/0) \\
evaluation mix & 0.1 & profiled & 1.30 (4/0) & 1.30 (1/0) & 1.30 (0/0) & 1.30 (0/0) & 1.30 (0/0) \\
evaluation mix & 0.05 & measured & 0.88 (24,981/0) & 1.01 (7,227/0) & 1.30 (0/0) & 1.30 (0/1) & 1.30 (0/1) \\
evaluation mix & 0.05 & profiled & 1.30 (27/0) & 1.30 (4/0) & 1.30 (0/0) & 1.30 (0/0) & 1.30 (0/0) \\
25\% slow class & 0.1 & measured & 0.96 (11,348/0) & 1.17 (6/0) & 1.18 (0/0) & 1.18 (0/3) & 1.18 (0/3) \\
25\% slow class & 0.1 & profiled & 1.18 (325/2) & 1.18 (45/2) & 1.18 (2/2) & 1.18 (0/3) & 1.18 (0/2) \\
\bottomrule
\end{tabular}
 \end{table}

The previous three studies vary acceptance. Table~\ref{tab:bias} instead
biases the latency profile on which \system plans: the profile is off by a
factor $1+b$, so $b<0$ means that steps run slower than the profile says. The
table compares two versions of the delay ledger of
Equation~\eqref{eq:account} (Section~\ref{sec:bound}). One charges each step
at its measured latency, as \system does. The other charges it at its profiled
latency, as in the profiled-ledger row of Table~\ref{tab:ablations}. Requests
over the cap are counted in two ways. The \emph{profiled cap}, which the
operator writes down, takes AR time from the profiled AR step. The
\emph{true cap} takes AR time from the AR step's true latency.

Whether the bias matters depends on the tolerance. At $\varepsilon=0.25$, on
the evaluation mix, every bias within $\pm10\%$ leaves throughput at
\axBiasQuarterT times SGL-AR's and no request over either cap. At
$\varepsilon=0.1$ and $b=-10\%$ on the evaluation mix, by contrast, an AR
step's credit is $(1+\varepsilon)(1+b)=\axBiasCredit$ times its true cost.
With delay tracked on measured latency, even an AR step then takes more slack
than it returns, so slack only drains, which keeps \system at AR steps.
Throughput falls to SGL-AR's. No request passes the true cap, but more than a
third of requests pass the profiled cap (10,455 of the \axBiasRequests{}),
which even AR steps cannot meet on a GPU slower than its profile. Delay
tracked on profiled latency never sees the error, so it keeps throughput (1.30
times SGL-AR's on the evaluation mix) and puts fewer requests over the
profiled cap (4 instead of 10,455). An operator should pick $\varepsilon$ above
the profile's optimism, the fraction by which the profile understates step
latency. With delay tracked on measured latency, $(1+\varepsilon)(1+b)$ must
exceed one, so that an AR step returns more slack than it takes.

With a pessimistic profile ($b>0$), the error runs the other way. Tracking
delay on measured latency then credits each generated token with more than
$1+\varepsilon$ times the AR step's true latency, and up to three of the
\axBiasRequests{} requests pass the true cap, by at most \axBiasTrueMax.

The pace matters little in this experiment. Setting $\rho$ to 0.5 or 1 instead
of 0.8 changes throughput by at most \axBiasPace times SGL-AR's, for every
workload, tolerance, way of tracking delay and bias in the table.

\subsection{Co-located prefill}
\label{app:prefill}

\begin{table}[!ht]
\centering
\footnotesize
\caption{One server that also prefills arriving prompts, with Qwen3-32B on one
H200. The trace keeps its three phases, at rates relative to this server's
capacity. Throughput is relative to SGL-AR and is taken over the steps of the
whole trace that start with requests waiting, prefill time included. The time
to first token (TTFT) is measured from arrival.}
\label{tab:ttft}
\begin{tabular}{@{}lccccc@{}}
\toprule
& throughput & \multicolumn{2}{c}{TTFT, low load (ms)} & \multicolumn{2}{c}{TTFT, high load (s)} \\
\cmidrule(lr){3-4}\cmidrule(lr){5-6}
policy & / SGL-AR & p50 & p99 & p50 & p99 \\
\midrule
SGL-AR & 1.00$\times$ & 100 & 516 & 24.6 & 80.1 \\
SGL-SD & 1.01$\times$ & 104 & 556 & 24.0 & 78.2 \\
SGL-SD-D7 & 0.87$\times$ & 105 & 561 & 41.4 & 115.4 \\
SGL-SD-C320 & 1.02$\times$ & 105 & 561 & 23.0 & 75.6 \\
\system & 1.04$\times$ & 105 & 552 & 21.5 & 71.1 \\
\bottomrule
\end{tabular}
 \end{table}

Our other runs time decode steps only. Here one server also prefills arriving
prompts (Table~\ref{tab:ttft}). In our configuration, SGLang does not mix
prefill chunks into a speculative step but runs prefill as its own iteration
between decode steps. \system's delay ledger (Equation~\eqref{eq:account})
charges decode steps only, so a prefill iteration takes nothing from any
request's slack, and AR decoding would wait through the same iteration. A
prompt of 690 tokens, the mean prompt length, takes \axPrefillSix to prefill.
Under SGL-AR with batches of 112 requests, each request costs the GPU its
prefill plus its share of the decode steps, and prefill makes up
\axPrefillShare of this GPU time over all requests. SGL-AR on this server then
completes \axPrefillCap requests/s, which we call the server's capacity, and
the trace keeps its three phases at rates that are multiples of this capacity.

Because prefill takes most of the GPU's time, SD's throughput gain over SGL-AR
shrinks. Over the steps of the whole trace that start with requests waiting,
prefill included, \system reaches \axPrefillCad times SGL-AR's throughput and
SGL-SD \axPrefillSD times, against 1.30 and 1.03 on the trace without prefill
(Section~\ref{sec:eval-loads}). By the same measure, SGL-SD-D7 falls to
\axPrefillDsev times SGL-AR's throughput.

Under low load no queue forms, and the time to first token (TTFT) is set by
prefill: a median of \axPrefillARlight~ms under SGL-AR and up to
\axPrefillCadlight~ms under the speculative policies, whose drafter also
prefills each prompt. Under high load, TTFT is set by queueing and follows
throughput: a median of \axPrefillCadpf~s under \system, against
\axPrefillARpf~s under SGL-AR and \axPrefillDsevpf~s under SGL-SD-D7.

\subsection{Per-step overhead}
\label{app:overhead}

\system itself spends time in every step choosing the plan
(Appendix~\ref{app:helpers}). This decision time grows with the batch size and
with the number of candidate budgets \system scores, not with the GPU
(Table~\ref{tab:overhead}, which covers the eight configurations of
Appendix~\ref{app:generality}). With batches of 512 requests, on DeepSeek-V3
and Llama-4-Maverick, it reaches \axDSmedian~ms at the median and \axDSpnn~ms at
p99. As a share of the AR step, it is largest on Llama-4-Maverick, \axMavPnn at
p99, because its AR step with 512 requests takes only \axMavLAR~ms.

\begin{table}[!ht]
\centering
\footnotesize
\caption{\system's decision time per step, and its share of the AR step's
latency at each configuration's largest batch (max batch, in requests).}
\label{tab:overhead}
\setlength{\tabcolsep}{4pt}
\begin{tabular}{@{}lrccccc@{}}
\toprule
& max & \multicolumn{2}{c}{decision time (ms)} & AR step & \multicolumn{2}{c}{share of an AR step (\%)} \\
\cmidrule(lr){3-4}\cmidrule(lr){6-7}
configuration & batch & median & p99 & (ms) & median & p99 \\
\midrule
Qwen3-32B, BF16, 1$\times$H200 & 112 & 0.4 & 1.2 & 32.9 & 1.2 & 3.6 \\
Qwen3-32B, FP8, 1$\times$H200 & 128 & 0.4 & 1.2 & 23.8 & 1.7 & 5.0 \\
Qwen3-32B, BF16, 1$\times$B200 & 160 & 0.5 & 1.3 & 23.1 & 2.2 & 5.6 \\
Llama-3.3-70B, INT8, 2$\times$A100 & 96 & 0.4 & 1.3 & 45.3 & 0.9 & 2.9 \\
Qwen3-235B-A22B, BF16, 8$\times$H100 & 304 & 0.6 & 1.5 & 37.2 & 1.6 & 4.0 \\
gpt-oss-120b, MXFP4, 1$\times$H200 & 240 & 0.5 & 1.3 & 32.6 & 1.5 & 4.0 \\
DeepSeek-V3, FP8, 8$\times$H200 & 512 & 0.7 & 1.6 & 45.5 & 1.5 & 3.5 \\
Llama-4-Maverick, FP8, 8$\times$B200 & 512 & 0.7 & 1.6 & 19.5 & 3.6 & 8.2 \\
\bottomrule
\end{tabular}
 \end{table}

\subsection{Adaptive allocation rules}\label{app:rules}
This subsection describes how we run the adaptive allocation rules of D-cut~\citep{liu2026dcut}, DSpark~\citep{cheng2026dspark} and AdaServe~\citep{li2025adaserve} and gives the full results on three workloads. Table~\ref{tab:appx-rules-trace} covers the first two: the trace of Section~\ref{sec:eval-loads}, which serves the evaluation mix, and the runs at saturation with the 10\% slow class of Table~\ref{tab:eval-slow}. Table~\ref{tab:appx-rules-classed} covers the third, classed traffic at saturation. Each rule reads each step's latency from the latency profile $L(B,\ell_{\max},K)$ and, like \system, drafts greedy chains: one chain of the drafter's likeliest tokens per request. No rule has a delay cap or \system's all-or-none floor, so we run each rule without a cap and afterwards judge its requests against the cap, as we judge the uncapped baselines.

\paragraph{The signal each rule reads.} D-cut's and DSpark's rules rank draft tokens by the drafter's confidence. They score the $j$-th draft token of request $r$ by $c_{r,j}$, the product of the drafter's confidences in the request's first $j$ draft tokens, with $c_{r,0}=1$. This score stands in for the survival $s_{r,j}$ of Section~\ref{sec:utility}, the probability that the request's first $j$ draft tokens are all accepted. AdaServe's rule reads the same score. \system, by contrast, reads no confidence and fills each budget from one acceptance curve shared by every request. Decoding is greedy in these runs (Section~\ref{sec:eval-setup}), so whichever draft tokens a rule verifies, each generated token is the target model's greedy choice in that step's verification pass (Appendix~\ref{app:proofs}).

\paragraph{D-cut's rule.} D-cut drafts first and then chooses how many draft tokens to verify. It ranks the draft tokens of the whole batch by $c_{r,j}$, so a budget filled in rank order gives each request a prefix of its draft, its first $\ell_r$ draft tokens, where $\ell_r$ may be zero. It tries four budgets of verified tokens, $K_f=\max\bigl(B,\lceil fB(1+\ell_{\max})\rceil\bigr)$, one for each fraction $f\in\{0.25,0.5,0.75,1\}$ of the full draft, the $B(1+\ell_{\max})$ tokens a step verifies when every request verifies all its draft tokens. Of these, it keeps the budget with the most expected generated tokens per unit of step latency, $\bigl(B+\sum c_{r,j}\bigr)/L(B,\ell_{\max},K_f)$, where the sum runs over the $K_f-B$ top-ranked draft tokens. D-cut limits $K$ to these four fractions so that each has a captured CUDA graph. \system's token tiers play the same role (Appendix~\ref{app:impl}). The rule keeps no state between steps and has no deadline, and it may leave a request with no draft token to verify. D-cut was designed for drafters that emit a whole block of draft tokens in about one drafter pass, and as published it drafts the whole block every step. On EAGLE-3, which runs one drafter pass per draft token after the first, this block becomes a chain of seven draft tokens per request, \system's deepest draft depth, so the rule runs at full depth 7.

\paragraph{DSpark's rule.} Where D-cut tries four budgets, DSpark searches every budget of $K$ verified tokens for the most expected generated tokens per unit of step latency, $\bigl(B+\sum c_{r,j}\bigr)/L(B,\ell_{\max},K)$, with the sum over the $K-B$ top-ranked draft tokens. Its production scheduler runs this search on the scores from two steps earlier. It then fills the current step with the $K-B$ draft tokens that rank highest by their current scores, with $K$ clipped to between $B$ and $B(1+\ell_{\max})$. Like D-cut's rule, it has no deadline, and it may leave a request with no draft token to verify. As published, it also runs at full depth 7.

\paragraph{With \system's depth choice.} In the rows with \system's depth choice, D-cut's and DSpark's rules choose among the same draft depths as \system, so the comparison isolates the allocation rule, including its objective. At depth one, D-cut's fractions $f\le0.5$ give $K=B$, which verifies no draft token, so D-cut's search includes the AR step.

\begin{table}[!ht]
\centering
\scriptsize
\caption{Adaptive allocation rules on the trace and the slow class, with the rows of Table~\ref{tab:eval-rules}a and SGL-AR. Rows with a depth choice pick each step's draft depth from \system's depths 1, 3 and 7, and rows at full depth 7 draft seven tokens per request every step. (a)~The trace of Section~\ref{sec:eval-loads} under its high load, from 200 to 400~s. The share over the cap is at $\varepsilon=0.25$. Low and high acceptance are the quarters of requests with the lowest and highest mean acceptance lengths at draft depth seven. (b)~The change against \system under the trace's high load, paired by seed, with 95\% intervals. The change in the regression rate is in percentage points. (c, d)~Steady-load runs at saturation with the 10\% slow class of Table~\ref{tab:eval-slow}, judged at $\varepsilon=0.25$ and 0.1. Each rule runs without a cap, so (c) and (d) share the rules' runs, while \system runs separately at each tolerance. Throughput is paired by seed against \system in the same panel, with 95\% intervals. The shares over the cap and the regression rates are each given for all requests and for the slow class.}
\label{tab:appx-rules-trace}
\setlength{\tabcolsep}{2.5pt}
\par\vspace{1pt}(a)~Trace, high load\par\vspace{3pt}
\begin{tabular}{@{}lccccccccccc@{}}
\toprule
 & \multicolumn{2}{c}{throughput} & regression-free & regressed & over & step & queue & \multicolumn{2}{c}{slowdown} & \multicolumn{2}{c}{p99 TPOT (ms)} \\
\cmidrule(lr){2-3}\cmidrule(lr){9-10}\cmidrule(lr){11-12}
  & / SGL-AR & / \textsc{Cadence} & thr.\ / \textsc{Cadence} & (\%) & the cap & (ms) & length & p99 & worst & low & high \\
policy & & & & & (\%) & & & & & acc. & acc. \\
\midrule
SGL-AR & 1.00$\times$ & 0.77$\times$ & 0.77$\times$ & 0 & 0 & 24.9 & 214.6 & 1.00$\times$ & 1.00$\times$ & 29.1 & 29.07 \\
SGL-SD & 1.03$\times$ & 0.79$\times$ & 0.56$\times$ & 31.4 & 2.25 & 39.5 & 183.6 & 1.57$\times$ & 2.08$\times$ & 50.4 & 27.30 \\
D-cut rule, full depth 7 & 1.16$\times$ & 0.89$\times$ & 0.83$\times$ & 8.7 & 0.02 & 33.5 & 115.5 & 1.18$\times$ & 1.45$\times$ & 36.7 & 24.44 \\
DSpark rule, full depth 7 & 1.18$\times$ & 0.91$\times$ & 0.82$\times$ & 10.7 & 0.13 & 34.8 & 107.7 & 1.26$\times$ & 1.61$\times$ & 39.8 & 23.66 \\
D-cut rule + depth choice & 1.30$\times$ & 1.00$\times$ & 1.00$\times$ & 0.53 & 0 & 27.8 & 65.7 & 0.96$\times$ & 1.21$\times$ & 29.8 & 22.27 \\
DSpark rule + depth choice & 1.31$\times$ & 1.01$\times$ & 1.01$\times$ & 0.75 & 0 & 27.4 & 62.6 & 0.98$\times$ & 1.20$\times$ & 30.4 & 21.89 \\
\quad ranked by true survival & 1.30$\times$ & 1.00$\times$ & 0.97$\times$ & 3.5 & 0 & 27.6 & 65.4 & 1.27$\times$ & 1.35$\times$ & 38.6 & 21.73 \\
\system & 1.30$\times$ & 1.00$\times$ & 1.00$\times$ & 0.53 & 0 & 27.9 & 65.8 & 0.96$\times$ & 1.21$\times$ & 29.8 & 22.27 \\
\bottomrule
\end{tabular}

\vspace{6pt}
\par\vspace{1pt}(b)~Trace, high load, against \system\par\vspace{3pt}
\begin{tabular}{@{}lccc@{}}
\toprule
 & throughput & regression-free & regression \\
policy & (\%) & thr.\ (\%) & rate (points) \\
\midrule
SGL-AR & $-$22.96 [$-$23.00, $-$22.92] & $-$22.60 [$-$22.68, $-$22.51] & $-$0.53 [$-$0.60, $-$0.46] \\
SGL-SD & $-$20.94 [$-$21.03, $-$20.85] & $-$44.45 [$-$46.19, $-$42.71] & $+$30.83 [$+$28.90, $+$32.76] \\
D-cut rule, full depth 7 & $-$10.51 [$-$10.56, $-$10.46] & $-$17.30 [$-$17.84, $-$16.76] & $+$8.16 [$+$7.61, $+$8.70] \\
DSpark rule, full depth 7 & $-$9.37 [$-$9.42, $-$9.31] & $-$18.07 [$-$18.78, $-$17.36] & $+$10.19 [$+$9.54, $+$10.85] \\
D-cut rule + depth choice & 0.00 [$-$0.01, $+$0.01] & 0.00 [$-$0.01, $+$0.01] & 0.00 [0.00, 0.00] \\
DSpark rule + depth choice & $+$0.85 [$+$0.82, $+$0.88] & $+$0.65 [$+$0.60, $+$0.71] & $+$0.22 [$+$0.20, $+$0.24] \\
\quad ranked by true survival & $+$0.01 [$-$0.01, $+$0.03] & $-$2.82 [$-$3.02, $-$2.62] & $+$2.92 [$+$2.72, $+$3.12] \\
\bottomrule
\end{tabular}

\vspace{6pt}
\par\vspace{1pt}(c)~Slow class, $\varepsilon=0.25$\par\vspace{3pt}
\begin{tabular}{@{}lccccccc@{}}
\toprule
 & throughput & throughput against & \multicolumn{2}{c}{over the cap (\%)} & \multicolumn{2}{c}{regression rate (\%)} & worst \\
\cmidrule(lr){4-5}\cmidrule(lr){6-7}
policy & / SGL-AR & \textsc{Cadence} (\%) & all & slow class & all & slow class & slowdown \\
\midrule
SGL-AR & 1.00$\times$ & $-$19.35 [$-$19.59, $-$19.11] & 0 & 0 & 0 & 0 & 1.00$\times$ \\
SGL-SD & 0.95$\times$ & $-$23.20 [$-$23.44, $-$22.96] & 7.6 & 76.8 & 34.9 & 89.7 & 2.14$\times$ \\
D-cut rule, full depth 7 & 1.12$\times$ & $-$9.89 [$-$10.02, $-$9.76] & 0.12 & 1.2 & 10.3 & 91.4 & 1.47$\times$ \\
DSpark rule, full depth 7 & 1.12$\times$ & $-$9.82 [$-$9.96, $-$9.67] & 1.3 & 13.4 & 10.6 & 89.9 & 1.63$\times$ \\
D-cut rule + depth choice & 1.24$\times$ & $+$0.02 [$-$0.01, $+$0.05] & 0 & 0 & 5.1 & 51.5 & 1.24$\times$ \\
DSpark rule + depth choice & 1.26$\times$ & $+$1.84 [$+$1.77, $+$1.91] & 0 & 0 & 5.2 & 53.1 & 1.23$\times$ \\
\quad ranked by true survival & 1.26$\times$ & $+$1.24 [$+$1.15, $+$1.33] & 0 & 0 & 7.9 & 80.1 & 1.32$\times$ \\
\system & 1.24$\times$ & 0 & 0 & 0 & 5.1 & 51.6 & 1.24$\times$ \\
\bottomrule
\end{tabular}

\vspace{6pt}
\par\vspace{1pt}(d)~Slow class, $\varepsilon=0.1$\par\vspace{3pt}
\begin{tabular}{@{}lccccccc@{}}
\toprule
 & throughput & throughput against & \multicolumn{2}{c}{over the cap (\%)} & \multicolumn{2}{c}{regression rate (\%)} & worst \\
\cmidrule(lr){4-5}\cmidrule(lr){6-7}
policy & / SGL-AR & \textsc{Cadence} (\%) & all & slow class & all & slow class & slowdown \\
\midrule
SGL-AR & 1.00$\times$ & $-$19.28 [$-$19.54, $-$19.02] & 0 & 0 & 0 & 0 & 1.00$\times$ \\
SGL-SD & 0.95$\times$ & $-$23.13 [$-$23.36, $-$22.90] & 9.0 & 84.7 & 34.9 & 89.7 & 2.14$\times$ \\
D-cut rule, full depth 7 & 1.12$\times$ & $-$9.81 [$-$9.96, $-$9.67] & 3.5 & 35.0 & 10.3 & 91.4 & 1.47$\times$ \\
DSpark rule, full depth 7 & 1.12$\times$ & $-$9.74 [$-$9.90, $-$9.58] & 5.6 & 57.3 & 10.6 & 89.9 & 1.63$\times$ \\
D-cut rule + depth choice & 1.24$\times$ & $+$0.10 [$+$0.05, $+$0.16] & 0.003 & 0.03 & 5.1 & 51.5 & 1.24$\times$ \\
DSpark rule + depth choice & 1.26$\times$ & $+$1.92 [$+$1.82, $+$2.02] & 0 & 0 & 5.2 & 53.1 & 1.23$\times$ \\
\quad ranked by true survival & 1.26$\times$ & $+$1.32 [$+$1.20, $+$1.45] & 4.0 & 40.4 & 7.9 & 80.1 & 1.32$\times$ \\
\system & 1.24$\times$ & 0 & 0 & 0 & 5.0 & 51.1 & 1.23$\times$ \\
\bottomrule
\end{tabular}
\end{table}

\paragraph{Ranked by true survival.} The row ranked by true survival runs DSpark's rule with \system's depth choice, but it scores the $j$-th draft token of request $r$ by the request's true survival $s_{r,j}$ at the current point in its output, in place of the confidence score $c_{r,j}$. This survival is a probability, not the outcome of verification, and no drafter observes it.

\paragraph{AdaServe's rule.} AdaServe fills each step deadline-first under a budget of verified tokens per step that it sets from hardware profiling. We run its rule at four fixed budgets of 162, 224, 320 and 448 verified tokens per step, so a step's $K$, which counts each request's last generated token, is at most the budget. In our runs, AdaServe's depth formula picks the deepest of \system's depths 1, 3 and 7 whose full draft, $B(1+\ell_{\max})$ tokens, fits within the budget, or depth one when none fits. The step then verifies as many tokens as the budget allows, at least the $B$ last generated tokens of its requests and at most the full draft. On EAGLE-3 the rule's draft tree becomes one chain per request. Under AdaServe's rule, a tight request $r$ of classed traffic carries a per-token deadline $d_r$, 20~ms per output token in our runs, counted from admission, and a best-effort request carries none. A tight request that has generated $n_r$ tokens in decoding time $T_r$ needs $(T_r+L)/d_r-n_r$ generated tokens in this step to stay on its deadline, where $L=L(B,\ell_{\max},K)$ is the step's profiled latency. The rule limits this need to at most $\ell_{\max}+1$ tokens, the most one step can generate for a request. It serves tight requests in decreasing order of need, and each receives its top-ranked draft tokens until its expected generated tokens, one plus the sum of their scores, reach its need. The rest of the budget then goes to the remaining draft tokens by score, including those of best-effort requests.

\paragraph{The trace.} Table~\ref{tab:appx-rules-trace}a and~b give the results under the high load of the trace, from 200 to 400~s. At full depth 7, on steps with a full batch of 112 requests, D-cut's rule picks $f=0.25$ every time, so it verifies 224 tokens, 112 of them draft tokens, as many as \system verifies. Yet it drafts seven tokens per request to do so, where \system drafts one. DSpark's rule verifies 1.55 draft tokens per request on average on these full-batch steps. Steps under the two rules average 33.5 and 34.8~ms, against 27.9~ms under \system. Paired by seed, the two rules lose 10.51\% and 9.37\% of \system's throughput and 17.30\% and 18.07\% of its regression-free throughput. They also regress 8.7\% and 10.7\% of requests, against 0.53\% under \system.

With \system's depth choice, both rules draft to depth one on every full-batch step. D-cut's rule then picks $f=1$, which verifies every request's first draft token with its last generated token, 224 verified tokens in all. This is also \system's plan on every full-batch step. D-cut's rule matches \system's throughput and regression-free throughput within 0.01\% and regresses the same 0.53\% of requests. DSpark's rule instead verifies 0.90 draft tokens per request on average on full-batch steps and gives no draft token to the requests with the lowest scores. This shortens its mean step to 27.4~ms, against 27.9~ms under \system, and it leads \system by 0.85\% in throughput and 0.65\% in regression-free throughput. But it regresses 0.75\% of requests, against 0.53\%, and gives the lowest-acceptance quarter of requests a p99 TPOT of 30.4~ms, against 29.8~ms under \system. Ranked by true survival, the same rule ties \system's throughput but loses 2.82\% of its regression-free throughput and regresses 3.5\% of requests. Judged against the cap at $\varepsilon=0.25$, SGL-SD puts 2.25\% of requests over it under the trace's high load, D-cut's and DSpark's rules at full depth 7 put 0.02\% and 0.13\%, and no other policy puts any.

\begin{table}[!ht]
\centering
\scriptsize
\caption{Adaptive allocation rules on classed traffic at saturation. A quarter of the requests are tight, capped at $\varepsilon=0.25$ under \system and given a 20~ms TPOT deadline under AdaServe's rule, and the rest are best effort, with neither a cap nor a deadline. An AdaServe row's budget is the most tokens a step may verify, counting each request's last generated token. The DSpark row picks each step's draft depth from \system's depths 1, 3 and 7. \system's priority weight multiplies the utility of each tight request. (a)~The share of tight requests whose TPOT from admission meets each deadline $d$ in milliseconds, throughput relative to \system with equal weights, and the best-effort requests' p99 TPOT from admission and regression rate. (b)~The change against \system with equal weights, paired by seed, with 95\% intervals, in percentage points for the shares of tight requests.}
\label{tab:appx-rules-classed}
\setlength{\tabcolsep}{3pt}
\par\vspace{1pt}(a)~Classed traffic\par\vspace{3pt}
\begin{tabular}{@{}lccccccc@{}}
\toprule
 & \multicolumn{4}{c}{tight requests meeting $d$ (\%)} & throughput & \multicolumn{2}{c}{best-effort requests} \\
\cmidrule(lr){2-5}\cmidrule(lr){7-8}
policy & $d=20$ & $d=25$ & $d=30$ & $d=35$ & / \textsc{Cadence} & p99 TPOT (ms) & regression rate (\%) \\
\midrule
AdaServe rule, budget 448 & 19.9 & 47.9 & 76.4 & 91.2 & 0.79$\times$ & 44.5 & 31.3 \\
AdaServe rule, budget 320 & 36.7 & 95.3 & 99.8 & 100.0 & 1.00$\times$ & 27.3 & 0.81 \\
AdaServe rule, budget 224 & 41.3 & 95.9 & 99.8 & 100.0 & 1.00$\times$ & 27.0 & 0.40 \\
AdaServe rule, budget 162 & 72.2 & 99.8 & 100.0 & 100.0 & 0.94$\times$ & 30.8 & 5.4 \\
DSpark rule + depth choice & 47.4 & 95.2 & 99.7 & 100.0 & 1.01$\times$ & 27.6 & 0.55 \\
\system, equal weights & 42.2 & 96.0 & 99.8 & 100.0 & 1.00$\times$ & 27.1 & 0.37 \\
\system, priority weight 2 & 42.2 & 96.0 & 99.8 & 100.0 & 1.00$\times$ & 27.1 & 0.37 \\
\system, priority weight 4 & 83.7 & 99.5 & 100.0 & 100.0 & 0.94$\times$ & 34.1 & 19.7 \\
\bottomrule
\end{tabular}

\vspace{6pt}
\par\vspace{1pt}(b)~Against \system with equal weights\par\vspace{3pt}
\begin{tabular}{@{}lccc@{}}
\toprule
 & tight requests meeting & tight requests meeting & throughput \\
policy & $d=20$ (points) & $d=25$ (points) & (\%) \\
\midrule
AdaServe rule, budget 448 & $-$22.27 [$-$26.25, $-$18.28] & $-$48.11 [$-$55.74, $-$40.48] & $-$20.93 [$-$21.13, $-$20.74] \\
AdaServe rule, budget 320 & $-$5.44 [$-$7.26, $-$3.62] & $-$0.69 [$-$0.98, $-$0.40] & 0.00 [$-$0.05, $+$0.05] \\
AdaServe rule, budget 224 & $-$0.82 [$-$1.36, $-$0.29] & $-$0.08 [$-$0.18, $+$0.02] & $+$0.01 [$-$0.04, $+$0.05] \\
AdaServe rule, budget 162 & $+$30.02 [$+$23.26, $+$36.78] & $+$3.80 [$+$2.75, $+$4.86] & $-$6.01 [$-$6.17, $-$5.86] \\
DSpark rule + depth choice & $+$5.22 [$+$3.26, $+$7.18] & $-$0.75 [$-$1.07, $-$0.44] & $+$0.82 [$+$0.76, $+$0.88] \\
\system, priority weight 2 & $+$0.09 [$-$0.08, $+$0.27] & $-$0.02 [$-$0.06, $+$0.02] & 0.00 [$-$0.01, $+$0.01] \\
\system, priority weight 4 & $+$41.56 [$+$32.83, $+$50.30] & $+$3.50 [$+$2.50, $+$4.49] & $-$6.12 [$-$6.41, $-$5.83] \\
\bottomrule
\end{tabular}
\end{table}

\paragraph{The slow class.} Table~\ref{tab:appx-rules-trace}c and~d give the runs with the 10\% slow class of Table~\ref{tab:eval-slow}, judged at $\varepsilon=0.25$ and 0.1. Each rule's runs are uncapped, so the same runs are judged at both tolerances, while \system runs separately at each tolerance. At full depth 7, D-cut's and DSpark's rules regress 91.4\% and 89.9\% of the slow class. With \system's depth choice, DSpark's rule leads \system in throughput by 1.84\% at $\varepsilon=0.25$ and by 1.92\% at $\varepsilon=0.1$, while D-cut's rule ties it at $\varepsilon=0.25$ and leads by 0.10\% at $\varepsilon=0.1$. Ranked by true survival, DSpark's rule regresses 80.1\% of the slow class, against 51.1\% under \system at $\varepsilon=0.1$, and puts 40.4\% of it over the $\varepsilon=0.1$ cap, which is 4.0\% of all requests.

\paragraph{Classed traffic.} Table~\ref{tab:appx-rules-classed} gives the runs on classed traffic. At budgets of 224 and 320 verified tokens, a step with a full batch of 112 requests drafts to depth one, because depth three's full draft for 112 requests, 448 tokens, does not fit. Such a step verifies every request's first draft token with its last generated token, 224 verified tokens in all, as \system does, and AdaServe's rule then matches \system's throughput. Paired by seed, at budgets 224 and 320 the rule meets the 20~ms deadline for 0.82 and 5.44 percentage points fewer tight requests than \system. It also regresses 0.40\% and 0.81\% of best-effort requests, against 0.37\% under \system. At a budget of 448 verified tokens, by contrast, depth three's full draft fits, so a full-batch step drafts three tokens per request and verifies four per request, its last generated token and its three draft tokens, as SGL-SD does. Only 19.9\% of tight requests then meet the 20~ms deadline, throughput falls to 0.79$\times$ \system's, and 2.4\% of tight requests end over the $\varepsilon=0.25$ cap they carry under \system.

A budget of 162 verified tokens gives up throughput so that more tight requests meet their deadline. At this budget, a step with a full batch of 112 requests verifies 162 tokens, 50 of them draft tokens, which go first to the tight requests furthest behind their deadlines. AdaServe's rule then meets the 20~ms deadline for 72.2\% of tight requests, 30.02 percentage points more than \system's 42.2\%, and the 25~ms deadline for 99.8\% against 96.0\%. It does so at 0.94$\times$ \system's throughput, 6.01\% less when paired by seed, and regresses 5.4\% of best-effort requests, against 0.37\% under \system.

\system makes this trade through priority weights. With a weight $w_r=4$ on tight requests, which multiplies their utility by four, it meets the 20~ms deadline for 83.7\% of them and the 25~ms deadline for 99.5\%, at the same 0.94$\times$ throughput, 6.12\% less when paired by seed. AdaServe's rule at budget 162 meets the 25~ms deadline for slightly more tight requests, 99.8\% against 99.5\%. With $w_r=4$, \system regresses 19.7\% of best-effort requests, and no tight request ends over its cap. A smaller weight, $w_r=2$, changes \system's plans but not its results: it meets the 20~ms deadline for the same 42.2\% of tight requests as with equal weights, at 1.00$\times$ throughput.

DSpark's rule reads no deadline, yet with \system's depth choice it meets the 20~ms deadline for 47.4\% of tight requests, 5.22 percentage points more than \system, at 1.01$\times$ \system's throughput. It meets the 25~ms deadline for 95.2\% of them, though, 0.75 percentage points fewer than \system.
 \subsection{Component ablations}\label{app:ablations}

Table~\ref{tab:ablations} gives the full ablations of Section~\ref{sec:eval-ablation} on W1, W2 and W3 and pairs each difference by seed against \system on the same workload. Each workload has a low-acceptance group. On W1 it is the lowest-acceptance quarter, as in Figure~\ref{fig:eval}. On W2 it is the 10\% minority, and the other requests have their mean acceptance length raised to 4.50, as in Table~\ref{tab:acc-quality}. On W3 it is the slow class, and the other requests follow the narrow workload of Appendix~\ref{app:spread}. As in Section~\ref{sec:eval-setup}, throughput averages nine of the ten runs on W1 and W3, which run at saturation, and all ten on W2.

Each row of Table~\ref{tab:ablations} changes one thing, except the row that both fixes the depth at three and removes the cap. Fixing the draft depth at one, or at three as SGL-SD does, still lets \system choose an AR step and choose $K$ in each step. On every run, the plans of the row without the budget choice verify every draft token at the chosen depth. Without the floor, the fill may leave some requests with no draft token even when there is headroom under the allowed step latency $\tau$ for one draft token per request. With $\rho=1$ instead of 0.8, one step may spend all of the critical request's slack.

\begin{table}[!ht]
\centering
\footnotesize
\caption{Removing one component of \system at a time. Throughput is relative to \system on the same workload. The low-acceptance (low-acc.)\ group is the lowest-acceptance quarter on W1, the 10\% minority with mean acceptance length 1.39 at draft depth seven on W2 and the slow class on W3. Rows without the cap are judged against the workload's cap, and their $\tau$ entry is blank. The latest past the cap is the largest amount by which a request's measured decoding time exceeds its cap, over all requests and seeds. $\tau$ binds on a step when the allowed step latency $\tau$ changes the step's plan, its draft depth or any request's speculation length.}
\label{tab:ablations}
\setlength{\tabcolsep}{4pt}
\begin{tabular}{@{}lcccccc@{}}
\toprule
& throughput & \multicolumn{2}{c}{regression rate (\%)} & low-acc.\ over & latest past & $\tau$ binds \\
\cmidrule(lr){3-4}
row & / \system & all & low-acc. & the cap (\%) & the cap (ms) & (\% of steps) \\
\midrule
\multicolumn{7}{@{}l}{\emph{W1: evaluation mix at saturation, $\varepsilon=0.25$}} \\
\system & 1.000 & 0.38 & 1.5 & 0 & 0 & 0 \\
depth fixed at 1 & 1.000 & 0.38 & 1.5 & 0 & 0 & 0 \\
depth fixed at 3 & 0.874 & 7.32 & 28.0 & 0.016 & 0.4 & 15.6 \\
no budget choice & 1.000 & 0.40 & 1.6 & 0 & 0 & 0 \\
no cap & 1.000 & 0.38 & 1.5 & 0 & 0 & \\
depth fixed at 3, no cap & 0.884 & 10.42 & 38.6 & 0.654 & 1,196 & \\
no floor & 1.000 & 0.38 & 1.5 & 0 & 0 & 0 \\
pace $\rho=1$ & 1.000 & 0.38 & 1.5 & 0 & 0 & 0 \\
profiled ledger & 1.000 & 0.38 & 1.5 & 0 & 0 & 0 \\
\addlinespace[2pt]
\multicolumn{7}{@{}l}{\emph{W2: trace under high load, 10\% low-acceptance minority, $\varepsilon=0.25$}} \\
\system & 1.000 & 5.06 & 50.5 & 0 & 0 & 0 \\
depth fixed at 1 & 1.000 & 5.11 & 51.0 & 0 & 0 & 0 \\
depth fixed at 3 & 0.893 & 8.26 & 81.8 & 0.125 & 12.9 & 18.2 \\
no budget choice & 1.000 & 5.17 & 51.6 & 0 & 0 & 0.01 \\
no cap & 1.000 & 5.06 & 50.5 & 0 & 0 & \\
depth fixed at 3, no cap & 0.938 & 8.30 & 81.9 & 27.2 & 1,566 & \\
no floor & 1.000 & 5.06 & 50.5 & 0 & 0 & 0 \\
pace $\rho=1$ & 1.000 & 5.06 & 50.5 & 0 & 0 & 0 \\
profiled ledger & 1.000 & 5.06 & 50.5 & 0 & 0 & 0 \\
\addlinespace[2pt]
\multicolumn{7}{@{}l}{\emph{W3: 10\% slow class at saturation, $\varepsilon=0.1$}} \\
\system & 1.000 & 5.04 & 51.1 & 0 & 0 & 0.64 \\
depth fixed at 1 & 1.000\rlap{6} & 4.86 & 49.3 & 0 & 0 & 0.59 \\
depth fixed at 3 & 0.805 & 23.33 & 84.1 & 0.122 & 0.3 & 43.9 \\
no budget choice & 0.994 & 5.30 & 53.6 & 0 & 0 & 0.83 \\
no cap & 1.000\rlap{8} & 5.09 & 51.6 & 0.031 & 5.8 & \\
depth fixed at 3, no cap & 0.863 & 12.93 & 85.4 & 64.7 & 3,483 & \\
no floor & 1.000 & 5.04 & 51.1 & 0 & 0 & 0.64 \\
pace $\rho=1$ & 1.000 & 5.05 & 51.2 & 0 & 0 & 0.59 \\
profiled ledger & 1.000 & 5.04 & 51.1 & 0 & 0 & 0.69 \\
\bottomrule
\end{tabular}
\end{table}

\paragraph{Depth.} Fixing the depth at three costs 12.6\% of throughput on W1, 10.7\% on W2 and 19.5\% on W3, and raises the regression rate by 6.9, 3.2 and 18.3 percentage points. With a full batch of 112 requests, depth one is the right choice, and \system makes it: it drafts to depth one on every full-batch step of W1 and on 99.98\% of the full-batch steps of W3. Fixing the depth at one therefore matches \system on all three workloads, within 0.06\% of throughput, and on W3 it lowers the slow class's regression rate by 1.7 percentage points (49.32\% against 51.06\%). Under low and moderate load, though, deeper drafts pay off. On the trace of Section~\ref{sec:eval-loads}, fixing the depth at one raises median TPOT from 8.6 to 11.0~ms under low load and from 10.4 to 13.5~ms under moderate load. Fixing it at three instead matches \system's 8.6~ms under low load but costs 12.6\% of throughput under high load.

\paragraph{The cap.} At $\varepsilon=0.25$, even without the cap no request on W1 or W2 ends over it. On W3 at $\varepsilon=0.1$, $\tau$ changes the plan on 0.6\% of steps, against 0.3\% on the evaluation mix at the same tolerance (Table~\ref{tab:eps-sweep}). Removing the cap on W3 raises throughput by 0.08\% and puts 0.031\% of the slow class over the cap, by at most 5.8~ms.

With the depth fixed at three and no cap, 64.7\% of W3's slow class ends over the $\varepsilon=0.1$ cap, 27.2\% of W2's 10\% minority over the $\varepsilon=0.25$ cap and 0.654\% of W1's lowest-acceptance quarter over the same cap. On each workload, the latest request, the one furthest past its cap, ends 1.2 to 3.5~s past it. Bounding delay with the cap costs throughput: with the depth fixed at three, throughput is 0.874, 0.893 and 0.805 times \system's on W1, W2 and W3 with the cap, against 0.884, 0.938 and 0.863 without it. On W3 the cap also turns 13.2\% of steps into AR steps, which run the drafter's catch-up pass and so take 1.14 times as long as SGL-AR's steps with a batch of 112 requests. With the cap, 23.33\% of W3's requests also regress, against 12.93\% without it.

With the cap in place and the depth fixed at three, the requests that still end over the cap do so only after steps that overshoot. If no step overshoots, the conditions of Propositions~\ref{prop:cap} and~\ref{prop:overlap} hold and the overshoot each bound allows is zero, so no request passes its cap. The condition of Proposition~\ref{prop:cap} is that no step overshoots by more than $\varepsilon\,L_{\mathrm{AR}}(B)$ at the batch size $B$ of the step after it. Under it, a request ends at most one step's overshoot past its cap, so at most $\varepsilon\,L_{\mathrm{AR}}(B)$ past it, which is largest at the full batch of 112 requests. Every run here uses overlap scheduling, under which the condition of Proposition~\ref{prop:overlap} tests each overshoot against $\varepsilon\,L_{\mathrm{AR}}(B)$ at the batch size of the step two after it. If that condition holds, a request ends at most two such overshoots past its cap. On W3 the latest request ends 0.3~ms past its cap, less than the one-overshoot bound of 3.3~ms at $\varepsilon=0.1$. On W2 the latest request ends 12.9~ms past its cap, more than 8.2~ms and less than twice 8.2~ms, so it lies beyond one overshoot's bound but within two. Proposition~\ref{prop:overlap} covers such a request only if its condition held on the steps the request ran, and host stalls break that condition on \axOverShare of \system's steps on the trace (Appendix~\ref{app:profile-accuracy}). These stalls cause the largest overshoots, about \axOverMax~ms.

\paragraph{Budget, floor, pace and ledger.} The per-step choice of $K$ adds little on these workloads: it moves throughput by 0.01\% on W1. On W3 it adds 0.6\% of throughput and lowers the slow class's regression rate by 2.5 percentage points (51.1\% against 53.6\%), and on W2 it lowers the 10\% minority's regression rate by 1.1 percentage points (50.5\% against 51.6\%). With $\rho=1$, the plans equal \system's plans at $\rho=0.8$ on every seed of W1 and W2 and on one seed of W3, and over W3 throughput moves by 0.007\%. Charging delay at profiled latency, the profiled-ledger row, never gives the same plans as charging it at measured latency, but throughput stays within 0.03\% of \system's.

Which latency the delay ledger charges matters, though, when the profile is wrong. A fourth workload, W4, not in Table~\ref{tab:ablations}, is W1 at $\varepsilon=0.1$ with a profile that states every latency 10\% below the true one (bias $b=-10\%$), so steps run slower than the profile says (Appendix~\ref{app:bias}). An AR step then adds $(1+\varepsilon)(1+b)=\axBiasCredit$ times its true latency to each request's slack, less than the step takes. With delay charged at measured latency, as in \system, slack therefore only drains, \system is held at AR steps and throughput falls to SGL-AR's. With delay charged at profiled latency, \system never sees the error and keeps 1.30$\times$ SGL-AR's throughput on W4 (Table~\ref{tab:bias}).
 \subsection{Goodput under other bars}\label{app:goodput}

Regression-free throughput in Section~\ref{sec:eval-setup} counts only the
tokens of requests that clear one bar: not regressing, that is, not running
slower than they would under AR decoding (SGL-AR, with the drafter off).
\system's lead does not depend on this bar. To show this,
Table~\ref{tab:goodput-bars} sets the bar at a fixed TPOT target instead and
reports goodput (Section~\ref{sec:eval-loads}): throughput counting only the
tokens of requests whose TPOT is at most the target. Each entry divides
\system's goodput by a baseline's, with each goodput averaged over ten seeds.
The table covers high load on the trace of Section~\ref{sec:eval-loads}, from
200 to 400~s, when requests arrive at 67.7 per second during bursts and 6.77
per second during quiet periods (Table~\ref{tab:loads}).

\begin{table}[!ht]
\centering
\footnotesize
\caption{\system's mean goodput over ten seeds divided by each baseline's, at
absolute targets for the time per output token (TPOT), under high load (200 to
400~s) on the trace of Section~\ref{sec:eval-loads}. A token counts if its request's TPOT is at
most the target. TPOT runs either from admission (when a request leaves the
queue and joins the running batch), as in Section~\ref{sec:eval-setup}, or
from arrival, which includes the time in the queue.}
\label{tab:goodput-bars}
\begin{tabular}{@{}llcccc@{}}
\toprule
& & \multicolumn{4}{c}{goodput of \system over} \\
\cmidrule(lr){3-6}
TPOT clock & target & SGL-SD & SGL-SD-D7 & SGL-SD-C320 & SGL-AR \\
\midrule
from admission & 25~ms & 2.50$\times$ & 75.6$\times$ & 1.65$\times$ & 10.6$\times$ \\
 & 30~ms & 1.65$\times$ & 27.7$\times$ & 1.23$\times$ & 1.30$\times$ \\
 & 40~ms & 1.30$\times$ & 6.17$\times$ & 1.14$\times$ & 1.30$\times$ \\
 & 50~ms & 1.27$\times$ & 3.03$\times$ & 1.14$\times$ & 1.30$\times$ \\
\midrule
from arrival & 25~ms & 2.66$\times$ & 55.8$\times$ & 2.11$\times$ & 6.33$\times$ \\
 & 30~ms & 2.54$\times$ & 56.1$\times$ & 1.90$\times$ & 3.47$\times$ \\
 & 40~ms & 2.25$\times$ & 43.1$\times$ & 1.64$\times$ & 2.87$\times$ \\
 & 50~ms & 2.04$\times$ & 31.9$\times$ & 1.50$\times$ & 2.46$\times$ \\
\bottomrule
\end{tabular}
\end{table}

\paragraph{From admission.}
With TPOT measured from admission, as in Section~\ref{sec:eval-setup},
\system's goodput exceeds every SGLang baseline's at every target. The lead is
largest over SGL-SD-D7 at every target, from 75.6$\times$ at 25~ms to
3.03$\times$ at 50~ms. Over SGL-AR, the lead is 10.6$\times$ at 25~ms, a large
ratio that reflects where the target falls: SGL-AR's median TPOT from
admission under high load is 28.8~ms, just above 25~ms. Requests that meet the
25~ms target carry 11.8\% of SGL-AR's output tokens and 95.9\% of \system's. At
30~ms and above, nearly every request meets the target under both policies, so
the goodput ratio is close to the ratio of their throughputs, 1.30$\times$.

\paragraph{From arrival.}
Measured from arrival, TPOT also includes the wait in the queue, and under high
load \system's queue is the shortest of the five policies. It averages 65.8
requests, against 128 under SGL-SD-C320, 183.6 under SGL-SD, 214.6 under
SGL-AR and 919 under SGL-SD-D7 (Section~\ref{sec:eval-loads} and
Table~\ref{tab:trace-phases}). With the wait counted, \system's lead over
SGL-SD grows to 2.66, 2.54, 2.25 and 2.04$\times$ at targets of 25, 30, 40 and
50~ms. At 30~ms and above, its lead over each baseline is larger than from
admission. At 25~ms, by contrast, queueing makes many of \system's requests
miss the target too. \system's lead over SGL-AR falls from 10.6$\times$ to
6.33$\times$, and its lead over SGL-SD-D7 from 75.6$\times$ to 55.8$\times$.

\paragraph{Under the delay cap.}
The last bar counts only the tokens of requests that end within the delay cap
of Equation~\eqref{eq:harm} at $\varepsilon=0.25$. Under this bar, again under
high load on the trace, \system's lead is 1.29$\times$ over SGL-SD and
1.30$\times$ over SGL-AR. No request ends over the cap under \system or
SGL-AR, so every token of both policies counts and the ratio over SGL-AR equals
their throughput ratio.
 \subsection{Graph tiers and one-step-late planning}\label{app:impl-cost}
The serving engine of Appendix~\ref{app:impl} runs \system with CUDA graphs and with overlap scheduling. Each of the two needs one change to how \system plans a step, and here we measure what each change costs. A captured CUDA graph fixes the number of tokens it verifies, and SGLang captures one verification graph per token tier (Section~\ref{sec:eval-setup}). For CUDA graphs, \system therefore uses \emph{graph tiers}: \algvar{CandidateK}, the helper that lists the values of $K$ worth trying (Appendix~\ref{app:helpers}), keeps only the values of $K$ that are token tiers.

Under overlap scheduling, \system uses the \emph{late plan}: it plans step $t+1$ while step $t$ is still running, from the slack each request in step $t$ had after step $t-1$. In that plan, it charges each of these requests step $t$'s profiled latency and credits it with one generated token, which adds $(1+\varepsilon)\,L_{\mathrm{AR}}(B)$ to its slack, where $B$ is step $t$'s batch size. \system credits step $t$'s accepted draft tokens one step later: once the engine reads step $t$, \algvar{Track} applies the step's generated tokens and measured latency, and these updates enter the plan of step $t+2$.

Table~\ref{tab:impl-cost} compares \system with each change alone, with both and with neither, on the trace of Section~\ref{sec:eval-loads}. The reference is \system with neither change, which considers every value of $K$ that \algvar{CandidateK} lists and plans each step after reading the step before it. The configuration with both changes is the one Appendix~\ref{app:impl} describes and Section~\ref{sec:evaluation} evaluates. \emph{Step-time noise} makes each step's measured latency depart from its profiled latency in three ways. Each run has an offset from its profile, and each step has its own random jitter. Some steps also hit a host stall. The runs use either the trace's own step-time noise or that noise tripled.

\begin{table}[!ht]
\centering
\footnotesize
\caption{\system with and without graph tiers (candidate budgets restricted to captured token tiers) and the late plan (step $t+1$ planned before step $t$ is read) on the trace of Section~\ref{sec:eval-loads}, ten seeds. The loss column uses the trace's own step-time noise. It is the drop in high-load regression-free throughput against \system with neither change on the same seed, and the table gives the largest drop over the ten seeds. The other columns come from runs with tripled step-time noise. They count the requests whose measured decoding time exceeds the cap $(1+\varepsilon)\,T^{\mathrm{AR}}_r+\beta$, summed over the ten seeds. For each such request they give its seed, its lateness (how far past the cap it ends) and the share of its seed's steps on which the conditions of Propositions~\ref{prop:cap} and~\ref{prop:overlap} fail. A step breaks the first condition when its overshoot exceeds $\varepsilon\,L_{\mathrm{AR}}(B)$ at the batch size $B$ of the next step, and the second when it does so at the batch size of the step two after it. For each such request, both conditions fail on the same share of its seed's steps.}
\label{tab:impl-cost}
\setlength{\tabcolsep}{4pt}
\begin{tabular}{@{}lccccc@{}}
\toprule
& trace noise & \multicolumn{4}{c}{tripled step-time noise} \\
\cmidrule(lr){2-2}\cmidrule(lr){3-6}
& loss on & $\varepsilon=0.25$ & \multicolumn{3}{c}{$\varepsilon=0.1$} \\
\cmidrule(lr){3-3}\cmidrule(lr){4-6}
configuration & worst seed (\%) & over the cap & over the cap & lateness (ms) & condition fails (\%) \\
\midrule
neither & reference & 0 & 2 (seeds 8, 10) & 14.1, 1.1 & 42, 1.4 \\
graph tiers & 0.03 & 0 & 1 (seed 8) & 15.9 & 42 \\
late plan & 0.002 & 0 & 1 (seed 8) & 17.0 & 42 \\
graph tiers and late plan & 0.03 & 0 & 1 (seed 8) & 19.2 & 42 \\
\bottomrule
\end{tabular}
\end{table}

\paragraph{Cost on the trace.} With the trace's own step-time noise and $\varepsilon=0.25$, restricting $K$ to the token tiers costs at most 0.03\% of regression-free throughput under high load (200 to 400~s) on any of the ten seeds, the late plan costs at most 0.002\%, and the two together cost at most 0.03\%. Compared with a plan that waits for step $t$'s outcome, the late plan counts only one generated token per request in step $t$, so it sees less slack by the credit that step $t$'s accepted draft tokens earn. Because it charges step $t$ at its profiled latency, it sees more slack only when step $t$ overshoots, and then by the overshoot. The late plan cannot yet see this overshoot, which is why Proposition~\ref{prop:overlap}, under its condition (Section~\ref{sec:bound}), lets a capped request end up to two steps' overshoot past its cap instead of one.

\paragraph{Tripled step-time noise.} To test the bounds of Propositions~\ref{prop:cap} and~\ref{prop:overlap} with noisier steps, we triple the step-time noise of the trace runs: the range of each run's offset, the spread of each step's jitter and the rate of host stalls all grow threefold, while each stall keeps its length. At $\varepsilon=0.25$, no request ends over its cap in any of the four configurations. At $\varepsilon=0.1$, each of the three configurations with the graph tiers, the late plan or both has one request across the ten seeds that ends over its cap, at most 19.2~ms past it. With neither change, two requests end over their caps, at most 14.1~ms past them.

\paragraph{Where the bound does not apply.} Under tripled noise at $\varepsilon=0.1$, the requests over the cap come from seeds 8 and 10. In seed 8, 42\% of steps overshoot by more than $\varepsilon\,L_{\mathrm{AR}}(B)$ at the batch size of the next step, so the condition of Proposition~\ref{prop:cap} fails and the proposition does not cover that seed. The condition of Proposition~\ref{prop:overlap} fails on 42\% of seed 8's steps as well. Seed 8's one request over the cap ends 14.1~ms past it with neither change, 15.9~ms with the graph tiers alone, 17.0~ms with the late plan alone and 19.2~ms with both. In seed 10, by contrast, each condition fails on 1.4\% of steps. Its one request over the cap ends 1.1~ms past it with neither change, and with either change or both, no request of seed 10 ends over its cap. For comparison, under the trace's own noise at $\varepsilon=0.25$, each condition fails on \axOverShare of \system's steps (Table~\ref{tab:profile-error}).
 
\section{Extended Related Work}
\label{app:related}

The paragraphs below extend Section~\ref{sec:related} by topic. Where the
difference is clear, each paragraph ends with how \system differs.

\paragraph{SD methods and drafters.}
SD drafts several tokens cheaply and verifies them in one target-model pass,
and rejection sampling keeps the target model's output
distribution~\citep{leviathan2023fast,chen2023accelerating}. One line of work
designs the drafter. Medusa adds decoding heads to the target
model~\citep{cai2024medusa}. EAGLE drafts at the feature
level~\citep{li2024eagle}, EAGLE-2 grows context-dependent draft trees from the
drafter's confidence~\citep{li2024eagle2}, and EAGLE-3 drafts tokens from fused
features of several target layers~\citep{li2025eagle3}. Several methods focus on
the draft tree itself. SpecInfer verifies a token tree in one
pass~\citep{miao2024specinfer}, Sequoia sizes the tree for a token budget and a
hardware platform~\citep{chen2024sequoia}, and BASTION grows each request's
draft tree while the marginal gain, which it estimates from path confidence,
covers the added verification cost~\citep{oh2026bastion}. Online speculative
decoding updates the drafter from verification feedback~\citep{liu2024online},
and HedgeSpec chooses among drafters online, scoring each on the tokens the target
model generated~\citep{liu2026hedgespec}. Measurements show that SD's speedup varies.
\citet{yan2025decoding} find that it depends heavily on the drafter's latency.
It also differs across tasks~\citep{sandler2025disparate}. It shrinks as the
batch grows, and acceptance varies within requests, across requests and across
datasets~\citep{liu2026illusion}. SPEED-Bench finds that the best speculation
length depends on the batch size~\citep{abramovich2026speedbench}. \system takes
the drafter as given. For each shared step, it sets the draft depth and how many
draft tokens each request verifies, so it is orthogonal to how drafts are
produced. Mirror-SD, for example, drafts on a neural processing unit (NPU) in
parallel with verification on the GPU~\citep{mirrorsd2025}, which changes what
a step costs, and \system would read that cost from its latency profile.

\paragraph{Adaptive speculation length for one request.}
Other methods adapt each request's speculation length. SpecDec++ treats
stopping the draft as a Markov decision process, shows that it is optimal to
stop once the probability that some draft token is rejected passes a threshold,
and estimates that probability with a trained acceptance
head~\citep{huang2025specdecpp}. AdaEDL stops drafting when an entropy-based
lower bound on the probability that a draft token is accepted falls below a
threshold~\citep{agrawal2024adaedl}. EESD decides whether to keep drafting by
sampling from a Beta posterior, which it updates only with the draft tokens up
to and including the first rejected one, because verification stops
there~\citep{liu2024eesd}. ASPIRE runs drafting and verifying requests in one
forward pass, and each request chooses when to verify from a batch-aware cost
model and a moving average of its verified acceptance, which starts from a
prior~\citep{ziashahabi2026aspire}. FASER gives each request the speculation
length that minimizes the step latency per token that request generates,
searching online with a Gaussian-process lower confidence bound, and notes that
each trial affects serving latency~\citep{chen2026faser}. \system instead reads
one shared offline acceptance curve and chooses every request's speculation
length within one allowed step latency that the whole batch shares.

\paragraph{Adaptive speculation for the batch.}
Some batch-level methods set one speculation length that every request shares,
and others rank draft tokens across the batch. \citet{su2023synergy} find that
the best speculation length depends on the batch size and choose it by batch
size. Nightjar learns one length at each batch size, and notes that once
speculation is off, it receives no new observations of how speculation
performs~\citep{li2025nightjar}. Among the allocators that rank draft tokens,
TETRIS verifies a fixed number of draft tokens across the batch in each step and
chooses those with the highest cumulative acceptance. It proves this choice
optimal for one step, given the true acceptance rates and no drafting time, and
over a whole run when all tokens of a request share one acceptance
rate~\citep{wu2025tetris}. D-cut and DSpark instead choose the budget of
verified tokens, weighing the drafter's confidence against a step cost profiled
at startup, and fill it in order of confidence~\citep{liu2026dcut,cheng2026dspark}.
They target drafters that emit a whole block of draft tokens in about one
drafter pass, so their rules draft the full depth every step. For CUDA graphs,
D-cut limits $K$ to four fractions of the full draft, as \system limits $K$ to
its token tiers (Appendix~\ref{app:impl}). ECHO~\citep{hu2026echo} keeps a
fixed global budget of verified tokens, set near hardware saturation, and
treats the batch as one draft tree. At high load it moves budget from
low-confidence to high-confidence requests, as the DSpark rows of
Table~\ref{tab:eval-rules}a do, and it reads no per-request delay. The policies
in our evaluation closest to ECHO are those DSpark rows and SGL-SD-C320, the
best of nine fixed budgets. Under the trace's high load, SGL-SD-C320 reaches
1.14$\times$ SGL-AR's throughput and regresses 14.7\% of requests, against
1.30$\times$ and 0.53\% for \system. ECHO's tree shaping is complementary: its
trees can fill \system's verification budgets, because \system's bound on each
request's delay needs only that each step's profiled latency be within the
allowed step latency, whatever draft tokens fill the step
(Lemma~\ref{lem:pace}). We evaluate chains only. Like D-cut and DSpark,
\system fills a budget in order of expected benefit, but it admits only budgets
whose profiled latency is within the allowed step latency, which the critical
request sets.

\paragraph{Deadline-aware speculation.}
AdaSpec rejects any plan whose step time exceeds the per-token latency target,
because some requests may generate only one token in a
step~\citep{huang2025adaspec}. AdaServe first serves the requests furthest
behind their per-token deadlines, then fills the rest of a profiled token budget
by path probability~\citep{li2025adaserve}. SLOs-Serve sets one speculation
length per service tier and counts expected accepted tokens against each tier's
target latency per token~\citep{chen2025slosserve}. GoodSpeed splits one
verifier's capacity among draft servers by the gradient of a concave utility of
smoothed goodput~\citep{tran2026goodspeed}. \system admits each step's plan by
counting only the one token that every request is sure to generate, and it
carries each request's delay across steps, so slack that accepted draft tokens
earn can lengthen later steps.

\paragraph{Batched SD mechanics and correctness.}
Batching SD raises questions of speed and correctness. BASS handles the ragged
tensors that variable acceptance creates with custom attention kernels and
adjusts the speculation length each step~\citep{qian2024bass}.
\citet{kong2026latency} model SD latency in serving and explain why speedups
often shrink as load rises. On correctness, \citet{zhang2025batch} find that
several batched SD implementations silently corrupt outputs because variable
acceptance desynchronizes position IDs, attention masks and KV caches, and they
state the invariants that batched inference must keep. The rule that sets
speculation matters too. D-cut and DSpark each show that a rule reading the
sampled draft token's own confidence can change the output distribution, and
each avoids this with a rule that does not read that confidence, a condition
DSpark calls the non-anticipating property~\citep{liu2026dcut,cheng2026dspark}.
BanditSpec proves that any rule choosing speculation settings from the history
of past steps keeps the output distribution~\citep{hou2025banditspec}. \system
chooses every speculation length before drafting and claims output preservation
in distribution only (Appendix~\ref{app:proofs}).

\paragraph{Serving with latency targets, fairness and slack.}
Serving systems without SD also schedule against latency targets. Under
continuous batching~\citep{yu2022orca,kwon2023vllm,zheng2024sglang}, all running
requests advance together in each decode step. Sarathi-Serve chunks prefills and
profiles once to set a per-iteration token budget that keeps decode steps within
a time-between-tokens target~\citep{agrawal2024sarathiserve}, and DistServe
places prefill and decoding on different GPUs to meet both its time to first
token (TTFT) and TPOT targets~\citep{zhong2024distserve}. Several schedulers
budget each step from deadline slack. FairBatching sets each iteration's time
budget from its decode requests' next-token deadlines and gives prefill the time
they do not need~\citep{lyu2025fairbatching}. QoServe picks the largest prefill
chunk that misses no deadline~\citep{goel2025niyama}, and Kairos packs a request
into the batch only when the resulting step time is within the least cumulative
slack in the batch~\citep{wang2026kairos}. SlidingServe plans two iterations at
once and keeps slack for the second, reporting that spending all the slack in
one iteration severely limits the next~\citep{chen2026slidingserve}.
PACE~\citep{gandhi2026pacing} serves requests that decode several branches in
parallel and admits a request's extra branches while a fixed fraction of the
least deadline slack in the batch absorbs their estimated latency. Andes counts
tokens delivered ahead of a user's reading speed as slack~\citep{liu2024andes},
and VTC divides service fairly among clients by counting the tokens each has
received~\citep{sheng2024vtc}. \system's slack is instead the delay each capped
request may still take relative to AR steps at the batch sizes it saw, and
accepted draft tokens refill it.

\paragraph{Online learning and utility-driven allocation.}
\system's per-step choice also relates to online allocation. Cilantro learns
each job's performance online and allocates resources to maximize a
user-defined welfare of per-job utilities, using optimism under
uncertainty~\citep{bhardwaj2023cilantro}. \system's utilities follow this form:
the operator gives a utility of each request's decoding speed and a batch
objective that combines them (Section~\ref{sec:utility}). Several bandit models
add a budget. Bandits with knapsacks stop when a budget runs
out~\citep{badanidiyuru2018bwk}, and replenishable knapsacks allow negative
costs and a void action that consumes no budget~\citep{bernasconi2024replenishable}.
Anytime knapsacks require the budget constraint to hold at every round, and SUAK
slightly under-uses the budget so that it skips fewer
rounds~\citep{elumar2025suak}. Other models constrain how a learner explores.
Conservative bandits keep cumulative reward above a fraction of a known
baseline's reward~\citep{wu2016conservative,kazerouni2017conservative}, the
stage-wise version applies that constraint at every
round~\citep{moradipari2020stagewise}, and a shield blocks unsafe actions while
a reinforcement learner explores~\citep{alshiekh2018shielding}. Some bandits
observe only part of each outcome. Cascading bandits observe a ranked list up to
the first click~\citep{kveton2015cascading}, the conjunctive variant observes a
chosen tuple up to its first failed item~\citep{kveton2015combinatorial}, and
bandits with probabilistically triggered arms observe a base arm only when the
round's outcomes trigger it~\citep{chen2016cmab,wang2017tpm}. Verification
likewise reveals acceptance only up to a request's first rejected draft token,
and speculation's reward counts the accepted prefix. \system itself does not
learn acceptance online. It reads one shared offline acceptance curve, and its
allowed step latency depends on the latency profile and on slack, never on the
curve, so a poor curve can waste speculation but cannot break a cap.

\paragraph{Shared-resource interference in systems.}
The speculation externality has counterparts outside LLM serving. SD
generalizes speculative execution~\citep{leviathan2023fast}, and processors that
execute speculatively face a similar problem and throttle work that crowds out
other threads. ICOUNT gives fetch priority to the simultaneous-multithreading
threads with the fewest instructions in decode, rename and the instruction
queues~\citep{tullsen1996exploiting}. Pipeline gating stops fetch while too many
low-confidence branches are unresolved~\citep{manne1998pipeline}, and prefetcher
control throttles prefetchers that harm other
cores~\citep{ebrahimi2009coordinated}. Source throttling estimates each
application's slowdown relative to running alone and throttles the cores that
cause unfairness~\citep{ebrahimi2010fst}. In software, Heracles grows best-effort
tasks only while a latency-critical service keeps slack against its tail-latency
target~\citep{lo2015heracles}, and Retro throttles tenants whose use of a shared
resource slows others~\citep{mace2015retro}. In networks, a token-bucket envelope
bounds a flow's traffic in any interval~\citep{cruz1991calculus}, and
Transmission Control Protocol (TCP) pacing can lower throughput because it
delays congestion signals~\citep{aggarwal2000pacing}. In SD serving, batched
requests are coupled more directly than threads: they advance in lockstep, so
each waits through the whole step whether or not its draft tokens are accepted.
\system therefore measures each request's delay against AR steps at the load it
saw, rather than against running alone.

\section{Serving-Engine Implementation}\label{app:impl}
A step on SGLang's ragged target-verify path (Section~\ref{sec:eval-setup})
packs the tokens that every request verifies into one launch and replays the
CUDA graph captured for its token tier. We describe the packing, the graphs and
the budgets they allow, then how a step runs on the host (the CPU) and the
device (the GPU), how KV cache is reserved, and how \system plans a step under
overlap scheduling.

\paragraph{Packing and acceptance.} Each request $r$ verifies $1+\ell_r$ tokens:
its last generated token and its first $\ell_r$ draft tokens. \system packs
them into one variable-length FlashAttention-3 launch of $K=B+\sum_r\ell_r$
tokens and rewrites the query offsets (\algvar{cu\_seqlens\_q}), cache lengths,
page table and KV slots to match. The acceptance check walks each request's
draft chain in order, with a mask that stops the walk after its first $\ell_r$
draft tokens. With deterministic inference on, an earlier eager implementation
of this packed verification, without CUDA graphs or overlap scheduling, gave
identical outputs in all 656 comparisons (Appendix~\ref{app:proofs}).

\paragraph{Graph shapes and token tiers.} The ragged target-verify path's CUDA
graphs are indexed by the number of tokens they verify. SGLang captures one
target-verify graph per token tier, $b(1+\ell_{\max})$ tokens, for each captured
batch size $b$ and each of \system's draft depths $\ell_{\max}$. Before replay,
the live per-request lengths and query offsets are copied into the tier's
captured buffers. FlashAttention-3 reads these lengths and offsets from device
buffers, so a captured graph fixes only the token count, the number of request
slots and the largest query length.

\paragraph{Budgets on the tiers.} \system restricts $K$ to these tiers.
\algvar{Fill} places exactly $K$ tokens, so every budget that verifies only part
of the draft replays a captured graph with no dummy tokens, and unused request
slots are zero-length rows. A full draft at a batch size with no captured graph
rounds up to the next tier, as SGLang pads it. Appendix~\ref{app:impl-cost}
gives the cost of the tiers.

\paragraph{Draft depths and the step.} Each draft depth
$\ell_{\max}\in\{0,1,3,7\}$, where depth 0 is the AR step, has its own runtime
state and CUDA graphs. SGLang's adaptive mode keeps them so that the server can
switch the draft depth between steps, and \system picks the depth as part of
each step's plan (Appendix~\ref{app:helpers}), not from a moving average of
acceptance. In each step the host computes the plan and copies the draft depth,
$K$ and the speculation lengths $\ell_r$ to the device asynchronously. The
device builds position IDs and KV slots from its own sequence lengths, replays
the graph captured for $K$'s token tier, scatters the logits and hidden states
back to each request and stops each request's chain walk after $\ell_r$ draft
tokens.

\paragraph{KV cache.} SGLang's speculative-decoding runtime, Spec~v2, reserves
KV cache for each request's generated length plus twice the largest draft
depth, so the KV-cache reservation never depends on $K$ or $\ell_r$. The next
step's writes overwrite the KV-cache slots of rejected draft tokens, and no slot
is reclaimed.

\paragraph{Overlap scheduling.} SGLang launches step $t+1$ before it reads step
$t$'s acceptance. Because \system's plan needs only slack, the shared acceptance
curve and $K$, \system still plans step $t+1$: it charges step $t$ as one
generated token per request at its profiled latency, and the draft tokens step
$t$ accepts earn their credit one step later. Under the condition of
Proposition~\ref{prop:cap} shifted by one step, each capped request's measured
decoding time then exceeds its cap by at most two steps' overshoot instead of
one (Proposition~\ref{prop:overlap}). Appendix~\ref{app:impl-cost} measures what
planning one step late costs.
 
\end{document}